\documentclass[%
reprint,
superscriptaddress,
preprintnumbers,
nofootinbib,
amsmath,amssymb,
aps,
prd,
]{revtex4-2}

\usepackage[utf8]{inputenc}
\usepackage{comment}

\usepackage{mathtools}
\usepackage{amsfonts}
\usepackage{mathrsfs}
\usepackage{bm}
\usepackage{bbold}
\usepackage{slashed}
\usepackage{dsfont}
\usepackage{float}
\usepackage{dcolumn}% Align table columns on decimal point
\usepackage{amssymb,amsmath}
\allowdisplaybreaks[4]

\usepackage{graphicx}
\usepackage[table]{xcolor}
\usepackage{color}
\usepackage{array}

\usepackage{placeins}
\usepackage{booktabs}
\usepackage{xspace}
\usepackage{hyperref}
\usepackage[nameinlink]{cleveref}
\usepackage{bookmark}
\usepackage{units}

\def\Eq#1{Eq.~\labelcref{#1}}
\def\Eqs#1{Eq.~\labelcref{#1}}

\def\Fig#1{Fig.~\labelcref{#1}}

\def\sec#1{Sec.~\labelcref{#1}}
\def\app#1{App.~\labelcref{#1}}

\setkeys{Gin}{width=0.48\textwidth}
\usepackage{booktabs}
\usepackage{multirow}

\newcolumntype{C}{>{$}c<{$}}
\AtBeginDocument{
	\heavyrulewidth=.08em
	\lightrulewidth=.05em
	\cmidrulewidth=.03em
	\belowrulesep=.65ex
	\belowbottomsep=0pt
	\aboverulesep=.4ex
	\abovetopsep=0pt
	\cmidrulesep=\doublerulesep
	\cmidrulekern=.5em
	\defaultaddspace=.5em
}

\graphicspath{{./figures/}}
\usepackage{xifthen}
\usepackage{xcolor}

\newcommand{\gettitle}{\boldmath Critical dynamics of pseudo-Goldstone modes in the $O(N)$ model}

\hypersetup{
	colorlinks,
	linkcolor={red!75!black},
	citecolor={blue!75!black},
	urlcolor={blue!75!black}, 
	pdftitle={\gettitle},
	pdfauthor={},
	pdfkeywords={}
	{} 
	bookmarksopen=true,
	bookmarksopenlevel=2,
	bookmarksnumbered=true
}

\newcommand{\getGiessenAffiliation}{\affiliation{Institut f\"ur Theoretische Physik, Justus-Liebig-Universit\"at Gie\ss en, 35392 Gie\ss en, Germany}}

\newcommand{\getBielefeldAffiliation}{\affiliation{Fakult\"at f\"ur Physik, Universit\"at Bielefeld, D-33615 Bielefeld, Germany}}

\newcommand{\getHelmholtzAffiliation}{\affiliation{Helmholtz Research Academy Hesse for FAIR (HFHF), Campus Gie\ss en, 35392 Gie\ss en, Germany}}

\begin{document}
\title{\gettitle}

\author{Yong-rui Chen}
\email{yong-rui.chen@uni-giessen.de}
\getGiessenAffiliation

\author{Johannes V. Roth}
\email{johannes.roth@uni-bielefeld.de}
\getBielefeldAffiliation	

\author{Lorenz von Smekal}
\email{lorenz.smekal@physik.uni-giessen.de}
\getGiessenAffiliation	
\getHelmholtzAffiliation

\begin{abstract}
We study the critical dynamics of $O(N)$ Model G within the real-time functional renormalization group (rFRG). For $N=4$, Model G is the conjectured dynamic universality class of the chiral phase transition in two-flavor QCD. In addition to the symmetric phase in the chiral limit, we also consider the broken phase, and the crossover region at finite explicit symmetry breaking, for $N=2$, $3$ and $4$ in the local potential approximation (LPA) and beyond (LPA$'$). We compute the flows of the kinetic coefficients dominated by the reversible mode couplings. 
In both phases and truncations, the dynamic anomalous dimensions satisfy the strong-scaling relation, yielding the dynamic critical exponent $z=3/2$ (in $3$ spatial dimensions). In the symmetric phase at large $N$, the dynamic anomalous dimension of the charge densities approaches its strong-scaling value only at a characteristic scale of the order of $N^{-2}$, while that of the order parameter remains approximately independent of $N$. We further obtain the universal scaling functions of the kinetic coefficients and of the relaxation time of the $\sigma$ mode. Compared with the purely relaxational Model A, the mode couplings considerably weaken the critical slowing down. In the broken phase, the mixing between pions and axial-vector charges turns the overdamped (pseudo-)Goldstone modes into propagating spin waves. We also determine the critical behavior of the pion velocity.
\end{abstract}

\maketitle

%%%%%%%%%%%%%%%%%%%%%%%%%%%%%%%%%%%%%%%%%%%%%%%%%%%%%%%%%%%%%%%%%%%%%%%%%%%%%%%%%%%%%%%%%%%%%%%%%%%%%%%%%%%%%%%%%%%%%%%
\section{Introduction}
\label{sec:intro}
Understanding the phase structure of quantum chromodynamics (QCD) at finite temperature and baryon chemical potential $\mu_B$ is one of the central goals in the study of strongly interacting matter, see, e.g., Refs. \cite{Stephanov:2006zvm,Luo:2017faz,Friman:2011zz,Bzdak:2019pkr,Fu:2022gou,Arslandok:2023utm,Fischer:2026uni,Fischer:2026vkc} for reviews. 
The phase structure of QCD is intimately connected with chiral symmetry. In the limit of two massless quark flavors, QCD possesses an $SU(2)_L\times SU(2)_R$ chiral symmetry,  which in the vacuum is spontaneously broken to the isospin symmetry $SU(2)_V$, with the pions as the associated Goldstone bosons. Provided that the axial $U(1)_A$ symmetry is sufficiently broken by the anomaly, the chiral phase transition is expected to be of second order and to belong to the universality class of the three-dimensional $O(4)$ symmetry \cite{Pisarski:1983ms}. 

At vanishing and small $\mu_B$, lattice QCD simulations have established that the chiral transition is a smooth crossover \cite{Aoki:2006we} with a pseudo-critical temperature $T_{\rm pc}\approx156$\,MeV \cite{HotQCD:2018pds,Borsanyi:2020fev}. Lattice simulations at smaller than physical light-quark masses provide evidence for a second-order chiral transition with a critical temperature $T_c^0\approx132$\,MeV in the chiral limit, and indicate that the quark-mass and temperature dependence of the chiral condensate is consistent with $O(4)$ scaling \cite{HotQCD:2019xnw,Kaczmarek:2020sif}. 
How far the $O(4)$ scaling region extends towards the physical point is still under debate. Studies from functional approaches indicate that the critical region is restricted to much smaller pion masses \cite{Braun:2020ada,Chen:2021iuo,Gao:2021vsf}, with the most recent estimate limiting it to pion masses below a few MeV \cite{Braun:2023qak}. 

Experimentally, the phase structure of QCD is probed in relativistic heavy-ion collisions \cite{Busza:2018rrf}. At top RHIC and LHC energies, 
the rapidly cooling fireball passes through the chiral crossover at small $\mu_B$. Owing to critical slowing down near a second-order chiral phase transition, the critical fluctuations cannot follow this evolution adiabatically and fall out of equilibrium, so that their interpretation requires an understanding of the real-time dynamics near the chiral phase transition. 
A possible signature is the excess of pions at transverse momenta $p_T\lesssim0.5$\,GeV over state-of-the-art hydrodynamic calculations \cite{Devetak:2019lsk,Lu:2024shm}. It has been suggested that this excess originates from the critical dynamics of soft pions near the $O(4)$ chiral transition \cite{Grossi:2021gqi,Florio:2023kmy,Florio:2025zqv,Florio:2025lvu}.

According to the review of Hohenberg and Halperin \cite{Hohenberg:1977ym}, dynamic critical phenomena fall into dynamic universality classes. These are determined not only by the static universality class, but also by the conservation laws and by the reversible mode couplings between the order parameter and the conserved densities, which are fixed by their Poisson brackets. In this classification, the chiral phase transition of two-flavor QCD is expected to belong to $O(4)$ Model G \cite{Rajagopal:1992qz}, in which the non-conserved order parameter $(\sigma,\vec\pi)$ is coupled reversibly to the conserved iso-vector and iso-axial-vector charge densities. Since the mode coupling of Model G is protected from renormalization, the order parameter and the charge densities relax with the common dynamic critical exponent $z=d/2$ at the infrared-stable strong-scaling fixed point \cite{Halperin:1976zza,Hohenberg:1977ym,PhysRevLett.38.505,DeDominicis:1977fw,Rajagopal:1992qz,Tauber:1996iaf}. In the broken phase,
the reversible mode couplings cause the Goldstone modes to be propagating, 
and the long-wavelength dynamics below $T_c$ is described by the hydrodynamics of soft pions \cite{Son:1999pa,Grossi:2020ezz}, in which the pion velocity vanishes as the transition is approached \cite{Son:2001ff,Son:2002ci}.

The fixed-point structure and the dynamic critical exponents of Model G were first studied within the $\epsilon$-expansion \cite{Halperin:1976zza,DeDominicis:1977fw,Tauber:1996iaf}. In three dimensions, however, critical dynamics is a genuinely nonperturbative problem, which calls for nonperturbative real-time methods. Classical-statistical simulations have been used to study the dynamic critical behavior of the relaxational and diffusive Models A, B and C \cite{Berges:2009jz,Nahrgang:2018afz,Schweitzer:2020noq,Schweitzer:2021iqk,Schaefer:2022bfm,Chattopadhyay:2023jfm,Tan:2025bsv,Sieke:2024dns,Sieke:2026ozy}, of $O(4)$ Model G \cite{Schlichting:2019tbr,Florio:2021jlx,Florio:2023kmy}, and, more recently, of Model H \cite{Chattopadhyay:2024jlh} and Model F \cite{Chattopadhyay:2026dyd}. Stochastic simulations of $O(4)$ Model G have yielded a dynamic critical exponent compatible with $d/2$ \cite{Florio:2021jlx} and have been used to study the dispersion relation of critical pions and the diffusion of the charges \cite{Florio:2023kmy}, as well as the non-equilibrium dynamics after quenches into the broken phase \cite{Florio:2025zqv,Florio:2025lvu}. A complementary approach is provided by real-time formulations of the FRG \cite{Berges:2012ty,Tan:2021zid,Roth:2021nrd}, which have been employed to compute spectral functions \cite{Tan:2021zid,Roth:2021nrd,Roth:2023wbp} and the dynamic critical behavior of Models A, B and C \cite{Canet:2006xu,Canet:2011wf,Mesterhazy:2013naa,Roth:2023wbp,Chen:2023tqc}, as well as the damping of pseudo-Goldstone modes near critical points \cite{Tan:2024fuq}. More recently, the real-time FRG has been extended to systems with reversible mode couplings, such as Models G and H \cite{Roth:2024rbi,Roth:2024hcu,Chen:2024lzz}. For Model G, the strong-scaling result $z=d/2$ has been recovered, and the universal scaling function of the charge diffusion coefficient has been extracted \cite{Roth:2024rbi}. For Model H, the dynamic critical exponents have been computed \cite{Chen:2024lzz,Roth:2024hcu}, and more recently also the universal scaling functions of the transport coefficients \cite{Roth:2026zrs}. Moreover, the transition from $O(4)$ Model G to Model H at the conjectured tricritical point of QCD and the similarities to tricritical dynamics in $\mathrm{^3He}$--$\mathrm{^4He}$ mixtures has been studied and pointed out in Ref.~\cite{Pradeep:2026qfs}. 

Previous real-time FRG studies of Model G, however, were restricted to the symmetric phase in the chiral limit \cite{Roth:2024rbi,Roth:2024hcu}. For the chiral crossover at physical quark masses and for the dynamics of soft pions, the broken phase and the explicit symmetry breaking are essential. While the explicit symmetry breaking gives the pions a finite mass gap, the condensate mixes the pions with the axial-vector charges and turns them into propagating spin waves. In this work, we study the critical dynamics of $O(N)$ Model~G, also known as the S\'asv\'ari--Schwabl--Sz\'epfalusy (SSS) model \cite{SASVARI1975108,Täuber_2014}, within the real-time FRG approach in the symmetric phase, in the broken phase and in the crossover region at finite explicit symmetry breaking. We consider $N=2$, 3 and 4, which correspond to Model E, to the original Model G and to the case relevant for two-flavor QCD, respectively, and employ the local potential approximation (LPA) and its extension to a field-independent wave function renormalization factor (LPA$'$). Within an approximation in which the statics is unaffected by the reversible mode couplings, we determine the static critical exponents as well as the scaling functions of the magnetic equation of state and of the wave function renormalization. In the dynamic sector, we show that the flows of the kinetic coefficients are dominated by the reversible mode couplings given by the Poisson brackets, and that the strong-scaling relation is satisfied in both phases and truncations. We further compute the universal scaling functions of the kinetic coefficients and of the relaxation time of the $\sigma$ mode, as well as the critical behavior of the pion velocity.

This paper is organized as follows. In \sec{sec:dynamic_model}, we introduce $O(N)$ Model G and its MSR formulation. In \sec{sec:flow}, we briefly review the real-time FRG, present our truncation in \sec{sec:truncation}, and derive the flow equations of the effective potential and the kinetic coefficients in \sec{sec:flowEffPot} and \sec{sec:flowkinetic}, respectively. Our numerical results are presented in \sec{sec:numerical}. After describing the numerical setup and parameter fixing in \sec{sec:initial}, we discuss the static critical behavior and scaling functions in \sec{sec:static_critical}. In \sec{sec:dynamic_critical}, we turn to the dynamic critical behavior, i.e., the flows of the dynamic anomalous dimensions in both phases, including larger $N$ in the symmetric phase, the critical behavior and scaling functions of the kinetic coefficients and of the relaxation time of the $\sigma$ mode, and the propagation and damping of the pseudo-Goldstone modes together with the critical behavior of the pion velocity. We summarize our results and give an outlook in \sec{sec:summary}. The two-point functions including the regulator, the three-point vertices and the projection operators are given in \app{app:Prop}, the results for $\gamma_{n,k}$ from the projection onto the vector charges in \app{app:vector_proj}, the corrections to scaling of the kinetic coefficients in \app{app:corrections}, and details of the numerical implementation in \app{app:numerical_imp}.

%%%%%%%%%%%%%%%%%%%%%%%%%%%%%%%%%%%%%%%%%%%%%%%%%%%%%%%%%%%%%%%%%%%%%%%%%%%%%%%%%%%%%%%%%%%%%%%%%%%%%%%%%%%%%%%%%%%%%%%
\section{Model G}
\label{sec:dynamic_model}
Following the classification of Hohenberg and Halperin \cite{Hohenberg:1977ym}, Model G originally describes the critical dynamics of an isotropic Heisenberg antiferromagnet, where the non-conserved order parameter, the staggered magnetization, is reversibly coupled to the conserved magnetization. In the generalization to $O(N)$ \cite{SASVARI1975108,Täuber_2014}, the order parameter $\phi_a$ carries $N$ components and is coupled to the $N(N-1)/2$ independent components of an antisymmetric charge density tensor $n_{ab}=-n_{ba}$. The corresponding conserved charges generate the $O(N)$ transformation of the order parameter, as reflected by the non-vanishing Poisson brackets between $\phi_a$ and $n_{bc}$. For $N=4$, the corresponding model is conjectured to be in the same dynamic universality class as the chiral phase transition of two-flavor QCD \cite{Rajagopal:1992qz}, where the four-component order parameter can be identified with the $(\sigma, \vec\pi)$ fields and the conserved charge densities are associated with the generators of the $O(4)$ symmetry. The coupled dynamics of the order parameter and the conserved charges is therefore described by the following stochastic equations \cite{Täuber_2014,SASVARI1975108},
\begin{subequations}\label{eq:langevin}
\begin{align}
    \frac{\partial \phi_a}{\partial t}&=-\Gamma_{\phi}\frac{\delta F}{\delta \phi_a}+\frac{g}{2}\{\phi_a,n_{bc}\}\frac{\delta F}{\delta n_{bc}}+\theta_a\,, \label{eq:langevin_phi} \\  %\nonumber
    %&=-\Gamma_{\phi}(m^2 -\vec{\nabla}^2  + \frac{\lambda}{6N} \phi_b \phi_b ) \phi_a  - \frac{g}{\chi_n} n_{ab} \phi_b  +\theta_a\,,  \\
    \frac{\partial n_{ab}}{\partial t} &= \gamma_n \boldsymbol{\nabla}^2\frac{\delta F}{\delta n_{ab}}+g\{n_{ab},\phi_c\}\frac{\delta F}{\delta \phi_c}\; + \label{eq:langevin_n} \\ \nonumber
    &\hspace{3.0cm} \frac{g}{2}\{n_{ab},n_{cd}\}\frac{\delta F}{\delta n_{cd}}+ \nabla \cdot \boldsymbol{\zeta}_{ab} %\\ \nonumber 
    %&= \frac{\gamma_{n}}{\chi_n} \vec{\nabla}^2 n_{ab} +g \vec{\nabla}\cdot (\phi_a \vec{\nabla}\phi_b - \phi_b \vec{\nabla}\phi_a)  + \nabla \cdot \boldsymbol{\zeta}_{ab}
\end{align}
\end{subequations}
where $\Gamma_\phi$ and $-\gamma_n\boldsymbol{\nabla}^2$ are the kinetic coefficients associated with the relaxational dynamics of the order parameter and the diffusive dynamics of the charge densities, respectively. 
Here, $F$ denotes the usual Landau-Ginzburg-Wilson (LGW) free energy, which encodes the static properties of the system and is given by
\begin{align}
F = \int_{\boldsymbol{x}} \bigg\{ \frac{1}{2} (\partial^i \phi_a)(\partial^i \phi_a) + \frac{m^2}{2} \phi_a \phi_a + \frac{\lambda}{4!N} (\phi_a \phi_a)^2 \nonumber\\
+ \frac{1}{4\chi_n} n_{ab} n_{ab} \bigg\} \label{eq:free_energy}
\end{align}
where $\int_{\boldsymbol{x}}\equiv\int\mathrm{d}^dx$ denotes the integration over space, and
where we have included the quadratic term of the conserved charge densities, with $\chi_n$ characterizing their static susceptibility. 

The last term in \Eq{eq:langevin} accounts for the thermal fluctuations. They are chosen as Gaussian white noise with vanishing expectation values and variances
\begin{align}
\big\langle \theta_a(t,\boldsymbol{x})\theta_b(t',\boldsymbol{x}')\big\rangle
=&\,2\Gamma_\phi T\,\delta_{ab}\,\delta(t-t')\delta(\boldsymbol{x}-\boldsymbol{x}')\,,
\nonumber\\[1ex]
\big\langle \zeta^i_{ab}(t,\boldsymbol{x})\zeta^j_{cd}(t',\boldsymbol{x}')\big\rangle
=&\,2\gamma_n T\big(\delta_{ac}\delta_{bd}-\delta_{ad}\delta_{bc}\big)\delta^{ij}
\nonumber\\[1ex]
&\times\delta(t-t')\delta(\boldsymbol{x}-\boldsymbol{x}')\,.
\label{eq:noise}
\end{align}
Their strengths are not free parameters: they are connected to the corresponding kinetic coefficients and the temperature $T$ by the Einstein relation, which is how the fluctuation-dissipation relation (FDR) manifests itself at the level of the Langevin equation. Note that the noise of the charge densities is a vector $\zeta^i_{ab}$ which enters \Eq{eq:langevin} through its divergence, so that the conservation law is respected by fluctuations. Taken together, the dissipative terms and the noises do not leave $F$ invariant; instead they relax the system towards thermal equilibrium, in which the stationary Boltzmann distribution function satisfied,
\begin{align}
P_{\mathrm{eq}}[\phi,n]=\frac{1}{Z_{\mathrm{eq}}}\,e^{-F[\phi,n]/T}\,,
\label{eq:Peq}
\end{align}
with $Z_{\mathrm{eq}}$ the associated equilibrium partition function. This is the precise sense in which \Eq{eq:free_energy} encodes the statics of the system.

The essential feature of Model G are the Poisson brackets in \Eq{eq:langevin}. They are the off-diagonal elements in the Langevin equation and come from the conservative dynamics so called "reversible mode couplings". Their form is fixed entirely by the equal-time Poisson brackets
\begin{align}
    &\{\phi_a, n_{bc}\}=\delta_{ac}\phi_b-\delta_{ab}\phi_c\,,\nonumber\\
    &\{n_{ab},n_{cd}\}=\delta_{ac}n_{bd}+\delta_{bd}n_{ac}
    -\delta_{ad}n_{bc}-\delta_{bc}n_{ad}\,, \label{eq:Poisson_bracket}
\end{align}
which realize the $\mathfrak{so}(N)$ Lie algebra of the $O(N)$ symmetry group. The bracket $\{\phi,n\}$ expresses that the charge densities generate $O(N)$ rotations of the order parameter, i.e., the Larmor precession. For $N>2$ the second bracket $\{n,n\}$ no longer vanishes, reflecting the non-Abelian nature of $O(N)$ and generating self-interactions among the conserved charges. With these Poisson brackets, the equations of motion in \Eq{eq:langevin} become
\begin{subequations}\label{eq:langevin2}
\begin{align}
    \frac{\partial \phi_a}{\partial t}&=-\Gamma_{\phi}(m^2 -\boldsymbol{\nabla}^2  + \frac{\lambda}{6N} \phi_b \phi_b ) \phi_a  - \frac{g}{\chi_n} n_{ab} \phi_b  +\theta_a\,, \label{eq:langevin2_phi} \\
    \frac{\partial n_{ab}}{\partial t} &= \frac{\gamma_{n}}{\chi_n} \boldsymbol{\nabla}^2 n_{ab} +g \boldsymbol{\nabla}\cdot (\phi_a \boldsymbol{\nabla}\phi_b - \phi_b \boldsymbol{\nabla}\phi_a)  + \boldsymbol{\nabla} \cdot \boldsymbol{\zeta}_{ab} \label{eq:langevin2_n}
\end{align}
\end{subequations}

To study the critical dynamics of \Eq{eq:langevin} with field-theoretic methods, we employ the Martin-Siggia-Rose-Janssen-de~Dominicis (MSRJD or often simply MSR) formalism \cite{Martin:1973zz,Janssen:1976qag,deDominicis1976} in which real-time correlation functions are obtained from the generating functional\footnote{In principle, the formalism also gives rise to a Jacobian in the path integral that depends on the time-discretization of the equations of motion. Here, we use the retarded (It\^o) discretization, in which the Jacobian is a field-independent constant and thus can be safely ignored \cite{Kamenev_2011,Täuber_2014}.} \cite{Täuber_2014,Tauber:1996iaf} 
\begin{align}
    Z[j,\tilde{j},h,\tilde{h}] &= \int \mathcal{D}\phi\mathcal{D}\tilde{\phi}\mathcal{D}n\mathcal{D}\tilde{n}\,\exp\{iS[\phi,\tilde{\phi},n,\tilde{n}] \;+  \\ \nonumber
    i\int_x [ &j_a(x)\tilde{\phi}_a(x) + \tilde{j}_a(x)\phi_a(x) \;+ \\ \nonumber
    \frac{1}{2}&h_{ab}(x)\tilde{n}_{ab}(x) + \frac{1}{2}\tilde{h}_{ab}(x)n_{ab}(x) ] \}
\end{align}
with the MSR action
\begin{align}
    S[\phi,&\tilde{\phi},n,\tilde{n}] =\label{eq_MSRaction} \\ \nonumber
    \int_{x}\bigg[ &-\tilde{\phi}_a \biggl(\frac{\partial }{\partial t} +\Gamma_\phi(m^2 -\boldsymbol{\nabla}^2)  \biggr) \phi_a + iT\tilde{\phi}_a\Gamma_\phi\tilde{\phi}_a \\ \nonumber
    &-\; \frac{1}{2}\tilde{n}_{ab} \biggl( \frac{\partial}{\partial t} - \frac{\gamma_n}{\chi_n} \boldsymbol{\nabla}^2  \biggr) n_{ab}  -\frac{1}{2}iT\tilde{n}_{ab}\gamma_n\boldsymbol{\nabla}^2\tilde{n}_{ab} \\ \nonumber
    & -\; \frac{g}{\chi_n} \tilde{\phi}_a n_{ab} \phi_b  + \frac{g}{2} \tilde{n}_{ab} (\phi_a \boldsymbol{\nabla}^2\phi_b - \phi_b \boldsymbol{\nabla}^2\phi_a) \\ \nonumber 
    &-\; \frac{\Gamma_\phi \lambda }{6N} \tilde{\phi}_a \phi_a \phi_b \phi_b \bigg]\,,
\end{align}
where $\int_x\equiv\int\mathrm{d}t\int\mathrm{d}^dx$ denotes the integration over space and time, and $\tilde{\phi}_a,\tilde{n}_{ab}$ are the
``response'' fields associated with the physical fields $\phi_a, n_{ab}$. The response fields correspond to the ``quantum'' fields of the Keldysh formalism  \cite{Schwinger:1960qe, Keldysh:1964ud}.

To simplify the notation in the following, we collect the fields in superfields $\Phi=(\phi,n)$ and $\tilde{\Phi}=(\tilde{\phi},\tilde{n})$ and the sources in supersources $J=(H,\mathcal{H})$ and $\tilde{J}=(\tilde{H},\tilde{\mathcal{H}})$.
The generating functional of connected correlation functions is given by
\begin{align}
    W[J,\tilde{J}] = -i\ln Z[J,\tilde{J}]\,,
\end{align}
and the one-particle irreducible (1PI) effective action is obtained from its Legendre transform,
\begin{align}
    \Gamma[\Phi,\tilde{\Phi}] = W[J,\tilde{J}] - \int_{x} \left( J(x)\tilde{\Phi}(x) + \tilde{J}(x)\Phi(x) \right)\,,
\end{align}
where $J,\tilde{J}$ on the right-hand side are implicitly determined by the inversion of
\begin{align}
    \frac{\delta W[J,\tilde{J}]}{\delta J(x)} = \tilde{\Phi}(x) \,, \quad \frac{\delta W[J,\tilde{J}]}{\delta \tilde{J}(x)} = \Phi(x) \,.
\end{align}

The terms in \Eq{eq_MSRaction} that are quadratic in the response fields $\tilde{\phi}_a$ and $\tilde{n}_{ab}$ encode the thermal noise from \Eq{eq:noise}. In particular, in thermal equilibrium their coefficients are tied to the corresponding kinetic coefficients by the fluctuation-dissipation relation (FDR), which is reflected by the following (discrete) symmetry of the MSR action \cite{Janssen1979},
\begin{align}
    \mathcal{T}
    \begin{pmatrix}
    \phi_{a}(t,\boldsymbol{x}) \\ \tilde{\phi}_{a}(t,\boldsymbol{x})
    \end{pmatrix} &=
    \begin{pmatrix*}[l]
        \phantom{-}\phi_{a}(-t,\boldsymbol{x}) \phantom{ - \dfrac{i}{T}\left.\dfrac{\delta F[\phi,n]}{\delta \phi_{a}(\boldsymbol{x})} \right\rvert_{-t} } \\
        -\tilde{\phi}_{a}(-t,\boldsymbol{x}) - \dfrac{i}{T}\left.\dfrac{\delta F[\phi,n]}{\delta \phi_{a}(\boldsymbol{x})} \right\rvert_{-t}
    \end{pmatrix*} \,, \nonumber \\
    \mathcal{T}
    \begin{pmatrix}
    n_{ab}(t,\boldsymbol{x}) \\ \tilde{n}_{ab}(t,\boldsymbol{x})
    \end{pmatrix} &=
    \begin{pmatrix*}[l]
        -n_{ab}(-t,\boldsymbol{x}) \phantom{ - \dfrac{i}{T}\left.\dfrac{\delta F[\phi,n]}{\delta n_{ab}(\boldsymbol{x})} \right\rvert_{-t} } \\
        \phantom{-}\tilde{n}_{ab}(-t,\boldsymbol{x}) + \dfrac{i}{T}\left.\dfrac{\delta F[\phi,n]}{\delta n_{ab}(\boldsymbol{x})} \right\rvert_{-t}
    \end{pmatrix*} \,. \label{eq:thEqSymm}
\end{align}
The FDR guarantees that the stochastic dynamics relaxes towards the correct thermal equilibrium distribution. 

%%%%%%%%%%%%%%%%%%%%%%%%%%%%%%%%%%%%%%%%%%%%%%%%%%%%%%%%%%%%%%%%%%%%%%%%%%%%%%%%%%%%%%%%%%%%%%%%%%%%%%%%%%%%%%%%%%%%%%%
\section{Real-time functional renormalization group}
\label{sec:flow}

To study the dynamic critical phenomena of this model, we employ the real-time FRG approach, which has been successfully applied to a number of dynamic models, including Model A \cite{Canet:2006xu,Canet:2011wf,Roth:2023wbp,Chen:2023tqc,Tan:2024fuq}, Model C \cite{Mesterhazy:2013naa}, Model G \cite{Roth:2024rbi,Roth:2024hcu} and Model H \cite{Chen:2024lzz,Roth:2024hcu,Roth:2026zrs}. These studies have provided insight into the fixed-point structure \cite{Chen:2023tqc,Roth:2024hcu}, the dynamic critical exponents \cite{Chen:2023tqc, Chen:2024lzz,Roth:2024rbi,Roth:2024hcu} and the universal scaling functions \cite{Roth:2026zrs} of the corresponding (dynamic) universality classes.

In the FRG approach, fluctuations are taken into account successively by evolving the FRG scale $k$ from an ultraviolet cutoff $\Lambda$ towards the infrared \cite{Wetterich:1992yh,Berges:2000ew}. To this end, an infrared regulator $R_k$ is added to the action, which suppresses fluctuations of modes with momenta less than $k$, while leaving those above $k$ essentially unaffected. The scale-dependent effective action $\Gamma_k$ in \Eq{eq:action} thus interpolates between the bare action at $k=\Lambda$, where no fluctuations are included yet, and the full effective action $\Gamma\equiv\Gamma_{k=0}$ in the infrared, where all fluctuations have been integrated out. The scale dependence of $\Gamma_k$ is governed by the flow equation \cite{Wetterich:1992yh},
\begin{align}
    \partial_t \Gamma_k=-\frac{i}{2}\int \mathrm{Tr}\, \left(G_k\,\partial_t R_k\right) \,,\label{eq:wetterichequ}
\end{align}
with the RG time $t=\ln(k/\Lambda)$. Here $\int$ denotes the integration over frequencies and spatial momenta, $\mathrm{Tr}$ the trace over all field and internal indices, and $G_k$ is the regularized propagator,
\begin{align}
    G_k=-\big(\Gamma_k^{(2)}+R_k\big)^{-1}\,,\label{eq:Gk}
\end{align}
where $\Gamma_k^{(2)}$ denotes the second functional derivative of $\Gamma_k$ with respect to the fields. In the basis of the physical fields $\Phi=(\phi,n)$ and the response fields $\tilde\Phi=(\tilde\phi,\tilde n)$, the propagator and the regulator have the block structure 
\begin{align}
  G_{k}=&\begin{pmatrix} G^{K}_{k} &G^R_k\\[1ex] G^{A}_{k}  &  \widetilde{G}^{K}_{k}  \end{pmatrix} \,, \quad R_{k}=\begin{pmatrix} \widetilde{R}^{K}_{k} &R^A_k\\[1ex] R^{R}_{k}  &  R^{K}_{k}  \end{pmatrix} \,,\label{eq:prop}
\end{align}
where $K, R$ and $A$ denote the Keldysh, retarded and advanced components, respectively. Note that each block is itself a matrix in the $(\phi,n)$ field space, e.g.,
\begin{align}
G^R_k=\begin{pmatrix}G^R_{\phi\phi,k}&G^R_{\phi n,k}\\ G^R_{n\phi,k}&G^R_{nn,k}\end{pmatrix} \,, \quad R^R_k=\begin{pmatrix}R^R_{\phi\phi,k}&R^R_{\phi n,k}\\ R^R_{n\phi,k}&R^R_{nn,k}\end{pmatrix} \,.
\end{align}
The components are explicitly given by \cite{Berges:2012ty}
\begin{widetext}
\begin{align}
    G_k^R &= -\left\{ \left(\Gamma^{\tilde{\Phi}\Phi}_k+R_k^R \right) - \left(\Gamma^{\tilde{\Phi}\tilde{\Phi}}_k + R_k^K \right)  \left(\Gamma^{\Phi\tilde{\Phi}}_k+R_k^A \right)^{-1} \left( \Gamma^{\Phi\Phi}_k  + \widetilde{R}_k^K \right) \right\}^{-1} \!\! \,, \label{eq:G_k^R} \\
    G_k^A &= -\left\{ \left(\Gamma^{\Phi\tilde{\Phi}}_k+R_k^A\right) - \left( \Gamma^{\Phi\Phi}_k  + \widetilde{R}_k^K \right)  \left(\Gamma^{\tilde{\Phi}\Phi}_k+R_k^R\right)^{-1} \left(\Gamma^{\tilde{\Phi}\tilde{\Phi}}_k + R_k^K \right) \right\}^{-1} \!\! \,, \label{eq:G_k^A} \\
    G_k^K &= -\left\{ \left( \Gamma^{\Phi\Phi}_k  + \widetilde{R}_k^K \right) - \left(\Gamma^{\Phi\tilde{\Phi}}_k+R_k^A\right)   \left(\Gamma^{\tilde{\Phi}\tilde{\Phi}}_k + R_k^K \right)^{-1}  \left(\Gamma^{\tilde{\Phi}\Phi}_k+R_k^R\right) \right\}^{-1} \!\! \,, \label{eq:G_k^K} \\
    \widetilde{G}_k^K &= -\left\{ \left(\Gamma^{\tilde{\Phi}\tilde{\Phi}}_k + R_k^K \right) - \left(\Gamma^{\tilde{\Phi}\Phi}_k+R_k^R \right)   \left( \Gamma^{\Phi\Phi}_k  + \widetilde{R}_k^K \right)^{-1}  \left(\Gamma^{\Phi\tilde{\Phi}}_k+R_k^A\right) \right\}^{-1} \!\! \, . \label{eq:widetilde G_k^K}
\end{align} 
\end{widetext}

\begin{figure}[t]
\includegraphics[width=0.48\textwidth]{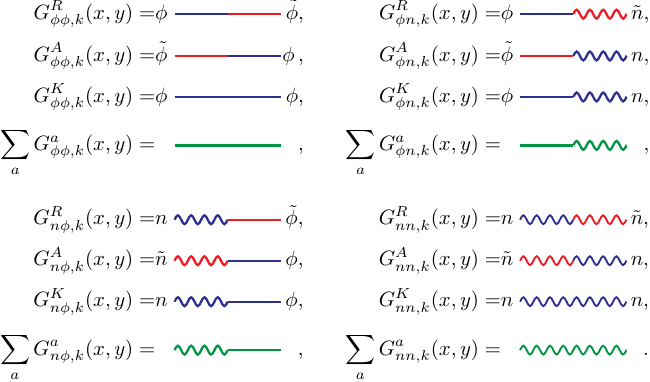}
\caption{Diagrammatic representation of the retarded ($R$), advanced ($A$) and Keldysh ($K$) propagators. Straight and wavy lines denote the order parameter and the charge densities, respectively, and the color at each end of a line indicates a physical field $(\phi,n)$ (blue) or a response field $(\tilde\phi,\tilde n)$ (red). Green lines denote the sum over the three types of propagators, $\sum_a G^a_k$ with $a=R,A,K$, which is used to simplify the diagrammatic representation of the flow equations in \Fig{fig:Gam2-phiqphic-equ}. The mixed propagators $G_{\phi n,k}$ and $G_{n\phi,k}$ originate from the mixing between the Goldstone modes and the axial-vector charge densities, and are non-vanishing in the broken phase.}
\label{fig:propagators}
\end{figure}

Compared to the standard (Euclidean) FRG, an additional subtlety of the real-time FRG is that the regulator needs to comply with the causal structure of the MSR/Keldysh action \cite{Roth:2023wbp}. In particular, the FRG flow needs to preserve the property that the effective average action vanishes for vanishing response fields, $\Gamma_k[\Phi,\tilde{\Phi}=0]=0$, which requires $\widetilde{R}_k^K = 0$.\footnote{The condition $\widetilde{R}_k^K = 0$ is, however, not yet sufficient: as shown in Ref.~\cite{Roth:2023wbp}, a frequency dependent regulator needs its retarded and advanced components to admit spectral representations. If one additionally requires Lorentz invariance and UV finiteness (which together make frequency dependence unavoidable), the regulator spectral density cannot be positive everywhere, which leads to the appearance of Faddeev--Popov ghosts (see also Ref.~\cite{Gao:2018bxz}).}
As a consequence, $\Gamma^{\Phi\Phi}_k[\tilde{\Phi}=0] = 0$ vanishes for all FRG scales $k$,
and the expressions in \Eqs{eq:G_k^R,eq:G_k^A,eq:G_k^K,eq:widetilde G_k^K} simplify to
\begin{alignat}{2}
    G_k^K &= G_k^R   \left(\Gamma^{\tilde{\Phi}\tilde{\Phi}}_k + R_k^K \right)  G_k^A \,, \quad &&G_k^R = -\left(\Gamma^{\tilde{\Phi}\Phi}_k+R_k^R \right)^{-1} \,, \nonumber \\
    G_k^A &= -\left(\Gamma^{\Phi\tilde{\Phi}}_k+R_k^A\right)^{-1}\,, \quad 
    &&\widetilde{G}_k^K = 0 \, .
\end{alignat} 
Provided that the regulator preserves the causal structure \cite{Roth:2023wbp}, the retarded and advanced propagators $G^R_k$ and $G^A_k$ correspond to the connected correlation functions of a physical and a response field and describe the linear response of $\Phi$. The Keldysh propagator $G^K_k$ corresponds to the connected correlation function of two physical fields and describes their statistical fluctuations. The diagrammatic representations of the propagators are shown in \Fig{fig:propagators}. In addition to the retarded, advanced and Keldysh propagators, we introduce for each pair of fields the sum over the three types of propagators, denoted by green lines, which allows for a compact representation of the flow equations below.

%%%%%%%%%%%%%%%%%%%%%%%%%%%%%
%%%%%%%%%%%%%%%%%%%%%%%%%%%%%

In this work, we choose the following frequency-independent regulator for the order parameter,
\begin{align}
R^{R}_{\phi_a\phi_b,k}(\omega,\boldsymbol{p}) = R^A_{\phi_a\phi_b,k}(\omega,\boldsymbol{p})&= \Gamma_{\phi,k} Z_{\phi,k} r_k(\boldsymbol{p}) \delta_{ab}\,, \label{eq:regulator}
\end{align}
and all other components set to zero.
Since such a regulator is local in time, the causal structure is trivially maintained. In particular, we choose the optimized form $r_k(\boldsymbol{p}) = (k^2-\boldsymbol{p}^2) \theta(k^2-\boldsymbol{p}^2)$ \cite{Litim:2001up}.

\subsection{Truncation}
\label{sec:truncation}

Promoting the couplings of the MSR action in \Eq{eq_MSRaction} to scale ($k$) dependent quantities, the effective average action of $O(N)$ Model~G at the scale $k$ takes the form
\begin{align}
\Gamma_k &= \int_x \bigg[ - \tilde{\phi}_{a} \left(  \frac{\partial \phi_a}{\partial t} + \Gamma_{\phi,k} \frac{\delta F_k}{\delta \phi_a} - \frac{g}{2} \{\phi_a, n_{bc}\} \frac{\delta F_k}{\delta n_{bc}} \right) \nonumber\\
&- \frac{1}{2} \tilde{n}_{ab} \Big( \frac{\partial n_{ab}}{\partial t} - \gamma_{n,k}\boldsymbol{\nabla}^2 \frac{\delta F_k}{\delta n_{ab}} - g \{n_{ab}, \phi_c\} \frac{\delta F_k}{\delta \phi_c} \nonumber\\
&- \frac{g}{2} \{n_{ab}, n_{cd}\} \frac{\delta F_k}{\delta n_{cd}} \Big) 
+  iT \, \Gamma_{\phi,k}\tilde{\phi}^2_{a} - \frac{1}{2} iT \, \tilde{n}_{ab} \gamma_{n,k}\boldsymbol{\nabla}^2 \tilde{n}_{ab} \bigg] ,  \label{eq:action} 
\end{align}
The static sector is carried by the scale-dependent free energy $F_k$, for which we adopt the generalized form
\begin{align}
    F_k=\int_{\boldsymbol{x}} \bigg[\frac{1}{2}Z_{\phi,k} \partial_i \phi_a \partial_i \phi_a +U_k(\rho)+\frac{1}{4} Z_{n,k} n^2_{ab}-c\sigma\bigg]\,,
\end{align}
with the wave function renormalization $Z_{\phi,k}$ of the order parameter and the coefficient $Z_{n,k}=\chi_n^{-1}$, which is the inverse of the static susceptibility $\chi_n$ of the charge densities in \Eq{eq:free_energy}. 

The mass term and the self-interactions of the order parameter
are contained in the effective potential $U_k(\rho)$, which depends only on the $O(N)$ invariant $\rho=\frac{1}{2}\phi_a\phi_a$, while the last term, linear in $\sigma\equiv\phi_0$, breaks the $O(N)$ symmetry explicitly with a constant strength $c$. In contrast to previous real-time FRG studies of Model G \cite{Roth:2024rbi, Roth:2024hcu}, which were restricted to the symmetric phase in the chiral limit, we investigate Model G not only in the symmetric phase with $\rho_0=0$, but also in the broken phase and at finite explicit symmetry breaking, where the expectation value $\rho_0=\sigma_0^2/2$, determined by the minimum of $U_k(\rho)-c\sigma$, is non-vanishing. As a consequence, since the charge densities enter the free energy only quadratically and do not couple to $\phi$, their static susceptibility is not renormalized, and we keep $Z_{n,k}$ scale independent, $\partial_t Z_{n,k}=0$.

The dynamics is governed by the kinetic coefficients $\Gamma_{\phi,k}$ and $\gamma_{n,k}$, which acquire a scale dependence in our truncation. Their scaling behavior near the critical point is conveniently characterized by the anomalous dimensions
\begin{align}
x_{\Gamma_\phi}=-\frac{\partial_t\Gamma_{\phi,k}}{\Gamma_{\phi,k}}\,,\qquad
x_{\gamma_n}=-\frac{\partial_t\gamma_{n,k}}{\gamma_{n,k}}\,,
\label{eq:x_Gamma_phi_n}
\end{align}
with the RG time $t=\ln(k/\Lambda)$, so that $\Gamma_{\phi,k}\sim k^{-x_{\Gamma_\phi}}$
and $\gamma_{n,k}\sim k^{-x_{\gamma_n}}$ in the scaling regime. Since $\Gamma_{\phi,k}$ sets the characteristic frequency of the order parameter and $\gamma_{n,k}$ that of the charge densities, the infrared behavior of these two quantities determines the dynamic critical exponents. Together with the static anomalous dimension $\eta_\phi$ of the order parameter, one has
\begin{align}
z_\phi=2-\eta_\phi-x_{\Gamma_\phi}\,,\qquad z_n=2-x_{\gamma_n}\,,
\label{eq:zphizn}
\end{align}
which coincide at the strong-scaling fixed point, i.e. $z=z_\phi=z_n$.

The mode-coupling constant $g$, on the other hand, carries no index $k$ in \Eq{eq:action}. This means that we do not take the running of $g$ into account in our current framework. The motivation is an exact property of the theory: $g$ is protected from renormalization by the Ward identity associated with the extended, time-dependent $O(N)$ symmetry of the action if composite response fields are used \cite{Roth:2024rbi}. With the standard response fields employed here, the symmetry is not manifest along the flow, and we keep it scale independent by hand. It is this property that
elevates the dynamic scaling relations from truncation-dependent statements to exact ones: the entire scale dependence of the dimensionless mode coupling then originates from the explicit powers of $k$ and from the running of $\Gamma_{\phi,k}$, $\gamma_{n,k}$ and $Z_{\phi,k}$, and demanding that it reach the strong-scaling fixed point fixes $x_{\Gamma_\phi}+\eta_\phi$ and $x_{\gamma_n}$ uniquely to $2-d/2$, leading to $z=d/2$.

The non-renormalization of $g$ and the FDR, as well as the decoupling of the static flow, are consequences of the symmetries of the MSR action. In Ref.~\cite{Roth:2024rbi} these symmetries are maintained manifestly along the flow by introducing the classical sources and the regulator at the level of the free energy, such that they couple to composite response fields. The latter are related to the standard response fields $\tilde\phi_a$ and $\tilde n_{ab}$ by a field-dependent Jacobian $J_k[\phi,n]$ arising from the Poisson brackets. Its inverse enters the effective action and has to be expanded in the fluctuations about the background. For a vanishing background, as in the symmetric phase in the chiral limit considered in Refs.~\cite{Roth:2024rbi, Roth:2024hcu}, $J_k[\phi,n]$ is diagonal in field space. In the broken phase, in contrast, the bracket $\{\phi_a,n_{bc}\}$ evaluated at $\sigma_0\neq0$ mixes the response fields of the pions and of the axial-vector charges already at the level of the background, which in addition depends on the FRG scale. The expansion of $J_k^{-1}[\phi,n]$ then generates a large number of additional field-dependent vertices and renders the flow equations considerably more involved. Since the broken phase is the main focus of this work, we use the standard response fields, in which the mode-coupling vertices are independent of the background. As the symmetries are then no-longer manifest along the flow, we ensure their relevant consequences by hand: the noise terms are tied to the kinetic coefficients by the FDR, $g$ is kept scale independent, and we assume the decoupling of the static flow from the dynamic part.

Consequently, once the static sector $F_k$ is specified, the nontrivial dynamical information contained in \Eq{eq:action} is carried entirely by the scale dependence of kinetic coefficients $\Gamma_{\phi,k}$ and $\gamma_{n,k}$, from whose infrared flow the dynamic critical behavior can be extracted. Based on \Eq{eq:action}, the propagators, vertices and flow equations are derived in the following section. The explicit expressions of the two-point functions $\Gamma^{(2)}_k$ are given in \app{app:Prop}. In the symmetric phase, $\Gamma^{(2)}_k$ is diagonal in the $(\phi,n)$ field space, and the order parameter and the charge densities relax and diffuse, respectively, independently of each other. In the broken phase, with $\sigma_0\neq0$, the reversible terms in \Eq{eq:action} generate mode couplings proportional to $g\sigma_0$ between the Goldstone (pion) components $\pi_i\equiv\phi_i$, $i=1,\dots,N-1$, and the axial-vector charge densities $n_A\equiv n_{0i}$. The $\sigma$ component and the vector charge densities $n_V\equiv n_{ij}$ of the unbroken generators remain unmixed. As a consequence, the mixed propagators $G_{\phi n,k}$ and $G_{n\phi,k}$ in \Fig{fig:propagators} become non-vanishing. It is this mixing that turns the Goldstone modes into propagating spin waves, whose velocity is discussed in \sec{sec:dynamic_critical}.

\subsection{Flow of effective potential}
\label{sec:flowEffPot}

\begin{figure*}[t]
\includegraphics[width=0.97\textwidth]{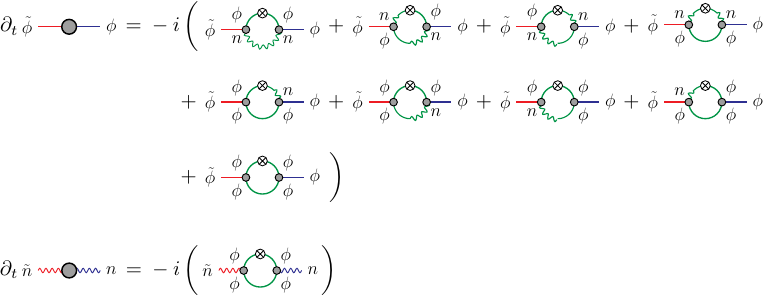}
\caption{Diagrammatic representation of the flow equations for the two-point functions $\Gamma^{(2)}_{\tilde\phi\phi,k}$ and $\Gamma^{(2)}_{\tilde n n,k}$, from which the flows of the kinetic coefficients are extracted through \Eq{eq:dtkinetic}. Crossed circles denote the insertion of $\partial_t R_k$ between two such lines, and gray dots the three-point vertices. In the flow of $\Gamma^{(2)}_{\tilde\phi\phi,k}$, both vertices of the four diagrams in the first line come from the reversible mode couplings. The four diagrams in the second line contain one mode-coupling vertex and one vertex from the effective potential. Both vertices of the diagram in the last line come from the effective potential, as in Model A. In the symmetric phase ($\sigma_0=0$), only the first diagram, with one $\phi$ line and one $n$ line in the loop, contributes. All other diagrams contain mixed propagators or vertices from the effective potential, which are proportional to $\sigma_0$, and thus arise only in the broken phase. The flow of $\Gamma^{(2)}_{\tilde n n,k}$ is given by a single diagram with two $\phi$ lines in the loop, which is present in both phases. The corresponding diagrams with explicitly specified propagator types are shown in \Fig{fig:Gam2-phiqphic-full}.}
\label{fig:Gam2-phiqphic-equ}
\end{figure*}
%%%%%%%%%%%%%%%%%%%%%%%%%%%%%

In this work we employ two truncation schemes. In the local potential approximation (LPA), the wave function renormalization is neglected, $Z_{\phi,k}=1$. In the LPA$'$, we take into account a field-independent but scale-dependent $Z_{\phi,k}$, whose running defines the static anomalous dimension $\eta_\phi=-\partial_t\ln Z_{\phi,k}$. We introduce the renormalized variables $\bar\rho=Z_{\phi,k}\rho$ and $\bar U_k(\bar\rho)=U_k(\rho)$. For $d=3$ and the flat regulator \cite{Litim:2000ci, Litim:2001up}, the flow of the effective potential under LPA$'$ yields
%\begin{widetext}
\begin{align}
\frac{\mathrm{d}\bar{U}_k'(\bar\rho)}{\mathrm{d}t} &= \eta_\phi \,\bar{U}_k'(\bar\rho) + \eta_\phi \, \bar\rho \, \bar{U}_k''(\bar\rho) 
 - \frac{5 - \eta_\phi}{30\pi^2}\, k^5 \times  \label{eq:flowU} \\  \nonumber
&\hspace{-1.0cm} \Bigg( \frac{\big(3 \bar{U}_k''(\bar\rho) + 2\bar\rho \, \bar{U}^{(3)}_k(\bar\rho)\big) \, T}{\big(k^2 + \bar{U}_k'(\bar\rho) + 2\bar\rho \, \bar{U}_k''(\bar\rho)\big)^2}  + \frac{(N-1) \, \bar{U}_k''(\bar\rho) \, T}{\big(k^2 + \bar{U}_k'(\bar\rho)\big)^2} \Bigg) 
\end{align}
%\end{widetext}
where the contribution from the fluctuations of the sigma and of the $N-1$ pions loops, respectively. The LPA is recovered from \Eq{eq:flowU} with $\eta_\phi=0$ and $\bar\rho=\rho$. The static anomalous dimension reads
\begin{align}
\eta_\phi=\frac{2k^5T\,\bar{\rho}_0\,\bar{U}_k''(\bar\rho_0)^2}{3\pi^2\big(k^2+\bar{U}_k'(\bar\rho_0)\big)^2\big(k^2+\bar{U}_k'(\bar\rho_0)+2\bar\rho_0\, \bar{U}_k''(\bar\rho_0)\big)^2}\,, \label{eq:etaphi}
\end{align}
evaluated at the minimum $\bar\rho_0$ of the effective potential in the presence of the explicit symmetry breaking. The $\bar m^2_{\sigma,k}$ and $\bar m^2_{\pi,k}$ denote the renormalized sigma and pion screening masses squared,
\begin{align}
\bar m^2_{\sigma,k}=\bar U'_k(\bar\rho_0)+2\bar\rho_0\,\bar U''_k(\bar\rho_0)\,, \qquad
\bar m^2_{\pi,k}=\bar U'_k(\bar\rho_0)\,, \label{eq:masses}
\end{align}
which are the combinations appearing in the denominators of \Eq{eq:flowU} and \Eq{eq:etaphi}. In the broken phase at $c=0$ one has $\bar U'_k(\bar\rho_0)=0$, so that the pions are the massless Goldstone modes, whereas for $c\neq0$ they acquire a finite mass and become pseudo-Goldstone modes.

\subsection{Flow of kinetic coefficients}
\label{sec:flowkinetic}

The kinetic coefficients are extracted from the flow of the retarded two-point functions $\Gamma^{(2)}_{\tilde\phi\phi,k}$ and $\Gamma^{(2)}_{\tilde nn,k}$, shown in \Fig{fig:Gam2-phiqphic-equ}. According to \Eq{eq:action}, they are the coefficients in front of the spatial momentum, which can be obtained from the projections
\begin{widetext}
\begin{align}
  \partial_t \Gamma_{\phi,k}=&\frac{1}{N-1}\lim_{\substack{p_0\rightarrow 0\\ \bm{p}\rightarrow 0}}(-i)\frac{\partial}{\partial\bm{p}^2} P^T \frac{\delta^2 \partial_t\Gamma_{k}[\Phi]}{\delta \tilde{\phi}_i(-p)\delta \phi_j(p)}\bigg\vert_{\Phi_{\mathrm{EoM}}}-\Gamma_{\phi,k}\partial_t Z_{\phi,k}\,,\nonumber\\
  \partial_t \gamma_{n,k}=&\frac{1}{N-1} \lim_{\substack{p_0\rightarrow 0\\ \bm{p}\rightarrow 0}} (-i)\frac{\partial}{\partial \bm{p}^2} P^A \frac{\delta^2 \partial_t \Gamma_k[\Phi]}{\delta \tilde{n}_{ab}(-p) 
  \delta n_{cd}(p)} \bigg\vert_{\Phi_{\mathrm{EoM}}}\,.
  \label{eq:dtkinetic}
\end{align}
\end{widetext}
Here the projectors $P^T$ and $P^A$ project onto the $N-1$ Goldstone components $\pi_i$ of the order parameter and onto the $N-1$ axial-vector charge densities $n_{0i}$, respectively, and the factor $1/(N-1)$ normalizes the corresponding traces. Within the LPA$'$, the projection in the first line of \Eq{eq:dtkinetic} captures the running of the full $\bm p^2$ coefficient of $\Gamma^{(2)}_{\tilde\phi\phi,k}$, which scales with the combination $x_{\Gamma_\phi}+\eta_\phi$. This is precisely the combination that enters $z_\phi$ in \Eq{eq:zphizn}. The last term removes the contribution from the running of $Z_{\phi,k}$, such that $\Gamma_{\phi,k}$, and hence $x_{\Gamma_\phi}$, follows with $\eta_\phi$ taken from the static sector. Since the charge densities have no wave function renormalization $Z_{n,k}$, the second line of \Eq{eq:dtkinetic} directly determines $\gamma_{n,k}$ and thus $x_{\gamma_n}$.

The choice of the projection deserves a comment. In the symmetric phase at $c=0$, the $O(N)$ symmetry is restored and all components are equivalent, so that the flows do not depend on the projection. In the broken phase, in contrast, the order parameter splits into the $\sigma$ mode and the pions, and the charge densities split into the axial-vector charges $n_{0i}$ and the vector charges $n_{ij}$. The kinetic coefficients extracted from different channels then differ in general. For the order parameter we project onto the pions. As we are interested in the modes that mix with each other, we project onto the axial-vector charges. Hence, in the broken phase, $\Gamma_{\phi,k}$ and $\gamma_{n,k}$ are the kinetic coefficients of the pions and of the axial-vector charges, respectively. All results for $\gamma_{n,k}$ presented in the main text are obtained with this projection. In \app{app:vector_proj}, we compare them with the results obtained from the projection onto the vector charges.

The diagrammatic representation of the flow equations is shown in \Fig{fig:Gam2-phiqphic-equ}. Using the summed propagators introduced above, denoted by the green lines in \Fig{fig:Gam2-phiqphic-equ}, diagrams that differ only in the types of the internal propagators are combined into a single diagram. Since the $\tilde\Phi\tilde\Phi$ component of the propagator vanishes and each vertex contains exactly one response field, each diagram in \Fig{fig:Gam2-phiqphic-equ} represents the sum of three diagrams with explicitly specified propagator types. The full set of these diagrams, twenty-seven for $\Gamma^{(2)}_{\tilde\phi\phi,k}$ and three for $\Gamma^{(2)}_{\tilde nn,k}$, is shown in \Fig{fig:Gam2-phiqphic-full} in \app{app:Prop}, where the three possible assignments of propagator types are also discussed. Both vertices of the four diagrams in the first line come from the reversible mode couplings. The four diagrams in the second line contain one mode-coupling vertex and one vertex from the effective potential. Both vertices of the diagram in the last line come from the effective potential, as in Model A \cite{Chen:2023tqc}. In the symmetric phase, only the first diagram contributes, which contains one $\phi$ line and one $n$ line in the loop. All other diagrams contain either mixed propagators or three-point vertices from the effective potential, which are proportional to $\sigma_0$, and thus arise only in the broken phase. To assess the relative importance of the reversible mode couplings and of the relaxational contributions known from Model A, we compare in \sec{sec:dynamic_critical} the results obtained from the four diagrams in the first line alone with those obtained from all diagrams.

The flow of $\Gamma^{(2)}_{\tilde nn,k}$ is given by a single diagram with two $\phi$ lines in the loop, both in the symmetric and in the broken phase. This is because vertices among the charge densities are absent, i.e., the Poisson bracket between the charge densities does not contribute, so that an external charge leg couples only to the order parameter. Moreover, no regulator is introduced for the charge densities, since their static fluctuations are non-critical. The explicit expressions for the two-point functions, three-point vertices and the projection operators are collected in \app{app:Prop}.

%%%%%%%%%%%%%%%%%%%%%%%%%%%%%%%%%%%%%%%%%%%%%%%%%%%%%%%%%%%%%%%%%%%%%%%%%%%%%%%%%%%%%%%%%%%%%%%%%%%%%%%%%%%%%%%%%%%%%%%
\section{Numerical results}
\label{sec:numerical}
%%%%%%%%%%%%%%%%%%%%%%%%%%%%%
\begin{figure*}[t]
\includegraphics[width=0.45\textwidth]{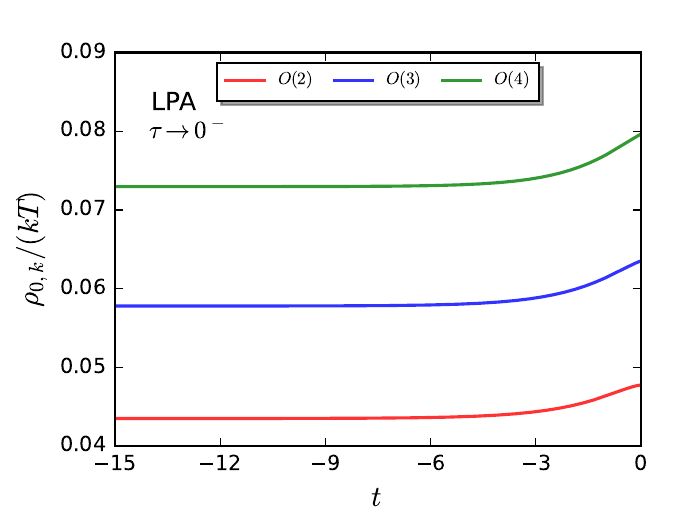}\hspace{0.3cm}
\includegraphics[width=0.45\textwidth]{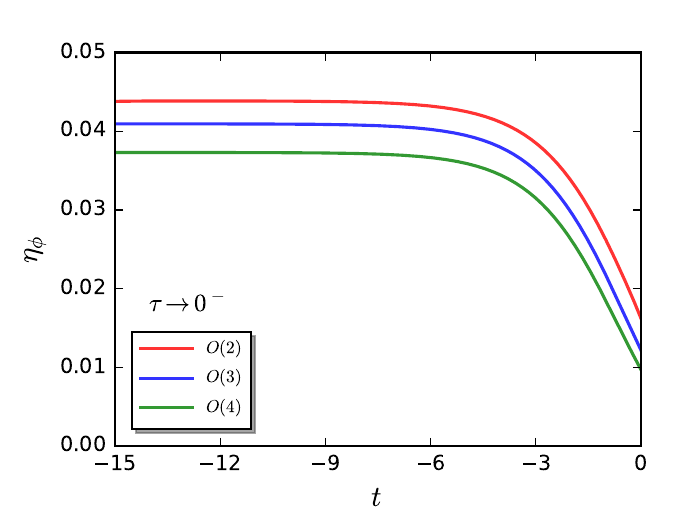}
\caption{Left panel: Dimensionless minimum of the effective potential, $\rho_{0,k}/(kT)$, as a function of the RG time $t=\ln(k/\Lambda)$ in the LPA. Right panel: Anomalous dimension $\eta_{\phi}$ as a function of $t$ in the LPA$'$. Both are obtained in the chiral limit $c=0$ at $\tau\to0^-$ for $N=2$, 3 and 4. The plateaus in the infrared signal that the flows are attracted to the Wilson--Fisher fixed point; their extent down to $t=-15$ is used to determine $T_c$.}\label{fig:rho0_LPA_k}
\end{figure*}
%%%%%%%%%%%%%%%%%%%%%%%%%%%%%
%%%%%%%%%%%%%%%%%%%%%%%%%%%%%%%%%%%%%%%%%%%%%%%%%%%
\subsection{Numerical setup and parameter fixing}
\label{sec:initial}
We solve the flow equation of the effective potential, \Eq{eq:flowU}, with a Taylor expansion in $\rho=\phi^2/2$, whose expansion point is chosen differently in the symmetric and in the broken phase. In the symmetric phase, which exists only in the chiral limit $c=0$ for $T>T_c$, the order parameter vanishes, and we expand the potential about $\rho=0$,
\begin{align}
U_k(\rho)=\sum_{n=0}^{N_v}\frac{\lambda_{n,k}}{n!}\,\rho^n\,,
\label{eq:expansion_U_sym}
\end{align}
such that the flows of the couplings are simply given by $\partial_t\lambda_{n,k}=\partial_\rho^n\big(\partial_t U_k(\rho)\big)\big|_{\rho=0}$. Within the present truncation, the anomalous dimension is proportional to $\rho_0$, cf. \Eq{eq:etaphi}. It therefore vanishes in the symmetric phase, where the LPA and the LPA$'$ coincide. Moreover, for $\rho_0=0$ the order parameter and the charges do not mix, which simplifies the flows of the kinetic coefficients considerably.

In the broken phase, as well as with the symmetry breaking term for $c\neq0$, the minimum $\rho_{0,k}$ runs with the FRG scale $k$ and, close to $T_c$, changes by orders of magnitude between the UV and the IR. We therefore expand the potential about the running physical point $\kappa_k=\rho_{0,k}$, i.e., the solution of the equation of motion (EoM) at each scale $k$ \cite{Fu:2015naa}. In terms of renormalized quantities, the expansion reads
\begin{align}
\bar{U}_k(\bar\rho) = \sum_{n=0}^{N_v} \frac{\bar{\lambda}_{n,k}}{n!} (\bar\rho - \bar{\kappa}_k)^n \,,
\label{eq:expansion_U}
\end{align}
with $\bar\rho = Z_{\phi,k}\, \rho$, $\bar{U}_k(\bar\rho) = U_k(\rho)$, $\bar{\lambda}_{n,k} = \lambda_{n,k}/Z_{\phi,k}^n$, and $\bar{\kappa}_k = Z_{\phi,k}\, \kappa_k$. In the LPA, $Z_{\phi,k}=1$, and renormalized and bare quantities coincide. Inserting \Eq{eq:expansion_U} into \Eq{eq:flowU}, one obtains
\begin{align}
&\partial_{\bar\rho}^n \Big( \partial_t \big|_\rho \bar{U}_k(\bar\rho) \Big) \Big|_{\bar\rho = \bar\kappa_k}\nonumber\\
&= (\partial_t - n \eta_{\phi,k}) \bar{\lambda}_{n,k} - (\partial_t \bar\kappa_k + \eta_{\phi,k} \bar\kappa_k) \bar{\lambda}_{n+1,k} \,,
\label{eq:flow_lambda}
\end{align}
where the left-hand side is the $n$th derivative of the right-hand side of \Eq{eq:flowU} at fixed $\bar\rho$, and $\bar\lambda_{N_v+1,k}\equiv0$. The expansion point is determined by the equation of motion in the presence of the explicit symmetry breaking,
\begin{align}
\frac{\partial}{\partial \bar\rho} \Big[ \bar{U}_k(\bar\rho) - \bar{c}_k (2\bar\rho)^{1/2} \Big] \bigg|_{\bar\rho = \bar\kappa_k} = 0 \,,\quad
\bar c_k=\frac{c}{Z_{\phi,k}^{1/2}}\,,
\label{eq:EoM_kappa}
\end{align}
i.e., $\bar\lambda_{1,k}=\bar c_k/(2\bar\kappa_k)^{1/2}$. Since $c$ itself does not flow, one has $\partial_t\bar c_k=\eta_{\phi,k}\bar c_k/2$. Taking the $t$ derivative of \Eq{eq:EoM_kappa} and using \Eq{eq:flow_lambda} for $n=1$, we arrive at the flow of the physical point,
\begin{align}
\partial_t \bar\kappa_k = {}& -\frac{\bar{c}_k^2}{\bar{\lambda}_{1,k}^3 + \bar{c}_k^2 \bar{\lambda}_{2,k}} \bigg[ \partial_{\bar\rho} \Big( \partial_t \big|_\rho \bar{U}_k(\bar\rho) \Big) \Big|_{\bar\rho = \bar\kappa_k} \nonumber\\
& + \eta_{\phi,k} \Big( \frac{\bar{\lambda}_{1,k}}{2} + \bar\kappa_k \bar{\lambda}_{2,k} \Big) \bigg] \,.
\label{eq:flow_kappa}
\end{align}
In the chiral limit, \Eq{eq:EoM_kappa} reduces to $\bar\lambda_{1,k}=0$, and \Eq{eq:flow_kappa} simplifies to
\begin{align}
\partial_t\bar\kappa_k=-\eta_{\phi,k}\bar\kappa_k-\frac{1}{\bar\lambda_{2,k}}\,\partial_{\bar\rho}\Big(\partial_t\big|_\rho\bar U_k(\bar\rho)\Big)\Big|_{\bar\rho=\bar\kappa_k}\,.
\label{eq:flow_kappa_c0}
\end{align}
With $\partial_t\bar\kappa_k$ at hand, the flows of the couplings $\bar\lambda_{n,k}$ with $n\geq2$ follow from \Eq{eq:flow_lambda}, while $\bar\lambda_{1,k}$ is fixed by \Eq{eq:EoM_kappa}. Expanding about the physical point guarantees that the anomalous dimension, the kinetic coefficients and the vertices entering their flows are always evaluated at the physical minimum of the potential. We use $N_v=5$ throughout and have checked that our results are converged with respect to $N_v$.

The flow is initialized at the ultraviolet cutoff $k=\Lambda=1$ GeV with
\begin{align}
U_\Lambda(\rho)=\frac{\lambda}{2}\,(\rho-\rho_{0,\Lambda})^2\,.
\label{eq:U_Lambda}
\end{align}
If $\lambda$ and $\rho_{0,\Lambda}$ were held fixed while $N$ is varied, the critical temperature would change considerably with $N$. The origin of this dependence is already visible at the Hartree level: at $\rho=0$, the tadpole contributions of the radial mode and of the $N-1$ Goldstone modes to the flow of the curvature $U_k'(0)$ add up to a total weight $(N+2)\lambda$. Consequently, the criticality condition fixes $\rho_{0,\Lambda}/(N+2)$, whereas $\lambda$ drops out at this order. We therefore rescale the parameters as
\begin{align}
\lambda=\frac{\hat\lambda}{N+2}\,,\qquad
\rho_{0,\Lambda}=(N+2)\,\hat\rho_0\,,\qquad
c=\sqrt{N+2}\;\hat c\,,
\label{eq:N_scaling}
\end{align}
and keep $(\hat\lambda,\hat\rho_0,\hat c)$ fixed when $N$ is varied. The scaling of $c$ follows from the equation of motion, $U'(\rho_0)\,\sigma_0=c$, together with $\sigma_0\propto\sqrt{N+2}$. For $N\to\infty$, \Eq{eq:N_scaling} reduces to the standard large-$N$ scaling \cite{Moshe:2003xn}, while the replacement $N\to N+2$ additionally absorbs the leading $1/N$ correction to the criticality condition discussed above. As a consequence, the critical temperature depends only weakly on $N$, which allows us to compare the scaling functions for different $N$ on a common temperature scale. We emphasize that the flow equations themselves are not modified: the prefactor $N-1$ of the Goldstone contributions refers to the actual number of field components, and the factor $N+2$ enters only through the initial conditions. Since \Eq{eq:N_scaling} amounts to a constant, linear reparametrization of the field and of the potential, it leaves universal quantities, such as critical exponents and universal amplitude ratios, unchanged.

The parameters $(\hat\lambda,\hat\rho_0,\hat c)$ are fixed for $N=2$ by vacuum ($T \ll T_c$) properties. In the chiral limit, $c=0$, we require $f_{\pi,\chi}=87$ MeV; at the physical point, we require $f_\pi=93.5$ MeV and $m_\pi\simeq138$ MeV. These three conditions yield $\hat\lambda=35$, $\hat\rho_0=3.84\times10^3~\mathrm{MeV}^2$, $\hat c=1.76\times10^6~\mathrm{MeV}^3$, which we use without further adjustment for $N=3$ and 4.

The static and dynamic scaling analyses in the following sections require reduced temperatures $\tau=(T-T_c)/T_0$ spanning many orders of magnitude, and hence a very precise determination of $T_c$. To this end, we exploit the fact that at $T=T_c$ the flow is attracted to the Wilson--Fisher fixed point, where all dimensionless renormalized couplings become independent of the RG scale. Since the critical behavior is governed by the effectively three-dimensional theory of the static modes, the dimensionless minimum of the potential is $\bar\rho_{0,k}/(kT)$, which reduces to $\rho_{0,k}/(kT)$ in the LPA.

Slightly below $T_c$, the flow stays in the vicinity of the fixed point down to scales $k\sim\xi^{-1}$, where $\xi$ is the correlation length. For smaller $k$, the flow is driven into the broken phase: $\rho_{0,k}$ approaches its finite physical value, and $\rho_{0,k}/(kT)$ grows as $1/k$. Slightly above $T_c$, in contrast, $\rho_{0,k}$ vanishes at a finite scale $k\sim\xi^{-1}$, and the flow ends up in the symmetric phase. We therefore determine $T_c$ by bisection in $T$ until the plateau extends down to the smallest RG time considered, $t=-15$.

%%%%%%%%%%%%%%%%%%%%%%%%%%%%%
\begin{figure*}[t]
\includegraphics[width=0.45\textwidth]{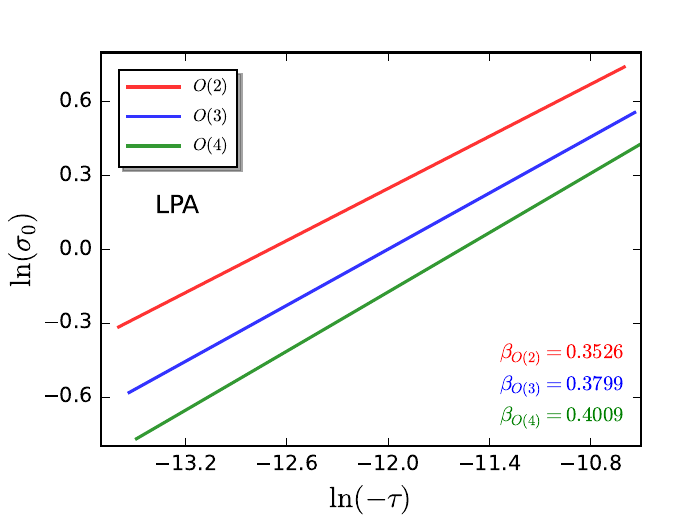}\hspace{0.3cm}
\includegraphics[width=0.45\textwidth]{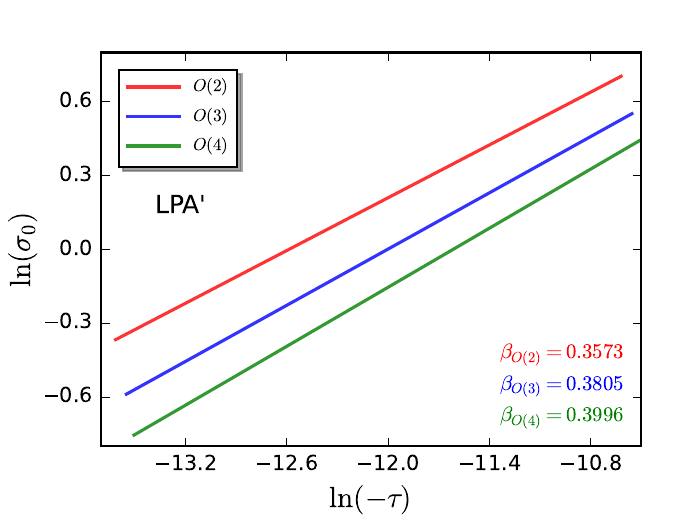}
\caption{Logarithm of the order parameter $\sigma_0$ as a function of $\ln(-\tau)$ in the broken phase at $c=0$ for $N=2$, 3 and 4, obtained in the LPA (left panel) and the LPA$'$ (right panel). The critical exponents $\beta$ given in the legends are extracted from the slopes of linear fits, cf.~\Eq{eq:beta_delta}.}\label{fig:beta}
\end{figure*}
%%%%%%%%%%%%%%%%%%%%%%%%%%%%%

%%%%%%%%%%%%%%%%%%%%%%%%%%%%%
\begin{figure*}[t]
\includegraphics[width=0.45\textwidth]{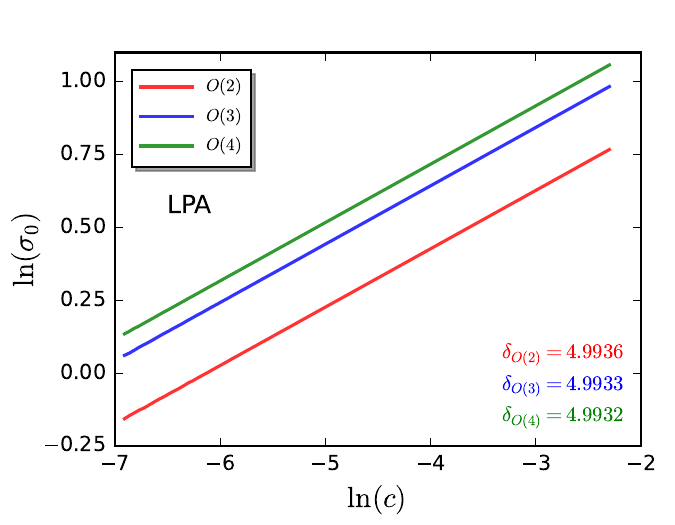}\hspace{0.3cm}
\includegraphics[width=0.45\textwidth]{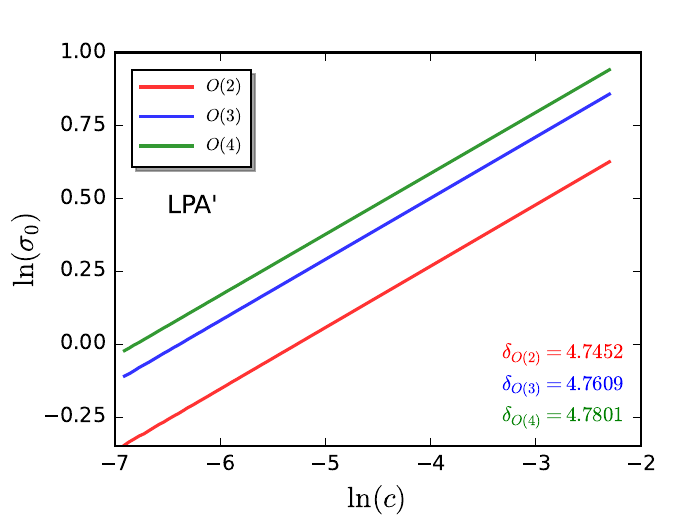}
\caption{Logarithm of the order parameter $\sigma_0$ as a function of the logarithm of the explicit symmetry breaking $c$ at $T=T_c$ for $N=2$, 3 and 4, obtained in the LPA (left panel) and the LPA$'$ (right panel). The critical exponents $\delta$ given in the legends are extracted from the inverse slopes of linear fits, cf.~\Eq{eq:beta_delta}.}\label{fig:delta}
\end{figure*}
%%%%%%%%%%%%%%%%%%%%%%%%%%%%%

The left panel of \Fig{fig:rho0_LPA_k} shows the dimensionless location of the minimum, $\rho_{0,k}/(kT)$, in the LPA for $N=2$, 3 and 4, with the initial conditions tuned to the critical temperature. After a short transient, the flows reach plateaus for $t\lesssim-5$, which persist over about ten units of RG time. The plateau value of $\rho_{0,k}/(kT)$ increases with $N$, reflecting the growing number of fluctuating Goldstone modes. Note, however, that these fixed-point values are not universal and depend on the choice of regulator. In the LPA$'$, we instead monitor the anomalous dimension $\eta_{\phi}$, which, unlike the location of the minimum, is a universal critical exponent. It is determined by the flow of the wave-function renormalization $Z_{\phi,k}$, cf. \Eq{eq:etaphi}. As shown in the right panel of \Fig{fig:rho0_LPA_k}, $\eta_{\phi}$ grows from small values in the UV and saturates for $t\lesssim-6$ at $\eta_\phi\simeq0.0438$, 0.0409 and 0.0373 for $N=2$, 3 and 4, respectively. These values are the LPA$'$ approximation of the anomalous dimension of the corresponding static $O(N)$ universality classes.

%%%%%%%%%%%%%%%%%%%%%%%%%%%%%%%%%%%%%%%%%%%%%%%%%%%
\subsection{Static critical behavior and scaling functions}
\label{sec:static_critical}

It is well established in the theory of critical phenomena that, as a system approaches a continuous phase transition, the correlation length diverges and the critical behavior is dominated by long-wavelength fluctuations \cite{Wilson:1973jj,Pelissetto:2000ek,Zinn-Justin:1999opn}. The details of the microscopic interactions then become irrelevant, and the critical behavior is determined solely by a few global properties, such as the symmetry of the order parameter and the spatial dimension, according to which different systems are grouped into universality classes. Within a given universality class, the singular behavior of observables is characterized by power laws with universal critical exponents, as well as by universal scaling functions. Both have been determined with high precision by a variety of methods, e.g., the conformal bootstrap \cite{Kos:2013tga,Kos:2015mba,Kos:2016ysd}, Monte Carlo simulations \cite{Toussaint:1996qr,Engels:1999wf,Engels:2003nq,Karsch:2023pga}, and the functional renormalization group \cite{Berges:2000ew,Balog:2019rrg,DePolsi:2020pjk,DePolsi:2021cmi,Chen:2021iuo}; see, e.g., Refs.~\cite{El-Showk:2012cjh,Kos:2013tga,Kos:2015mba,Kos:2016ysd} for critical exponents and Refs.~\cite{Engels:2003nq,Karsch:2023pga,Braun:2007td} for scaling functions. 
As discussed in \sec{sec:dynamic_model}, the static critical behavior of Model G is that of the $d$-dimensional $O(N)$ universality class, whereas the mode couplings affect only the dynamic critical behavior discussed in \sec{sec:dynamic_critical}. In our truncation, this is ensured by the approximation introduced in \sec{sec:flow}, such that the static results presented in this section are those of the Euclidean $O(N)$ model in the LPA and the LPA$'$.

According to the scaling hypothesis, the singular part of the free energy density in the vicinity of the critical point has the following scaling form,
\begin{align}
    f_s(\tau, h) = \ell^{-d} f_s\big(\tau\,\ell^{y_t},\, h\,\ell^{y_h}\big) \,, \label{eq:scaling_f}
\end{align}
where $\ell$ is an arbitrary rescaling factor, $d$ the spatial dimension, and $y_t, y_h>0$ the RG eigenvalues associated with the two relevant directions; corrections to scaling from regular terms are neglected here. The scaling variables $\tau$ and $h$ denote the reduced temperature and the reduced external field, respectively,
\begin{align}
    \tau=\frac{T-T_c}{T_0}\,, \qquad h=\frac{c}{H_0}\,, \label{eq:tau_h}
\end{align}
where $T_c$ is the critical temperature at $c=0$, $c$ is the strength of the explicit symmetry breaking, $T_0$ and $H_0$ are non-universal normalization constants to be specified below. Combining \Eq{eq:scaling_f} with the scaling of the two-point correlation function at criticality, $G(r)\sim r^{-(d-2+\eta)}$, one arrives at the well-known scaling relations among the critical exponents \cite{Wilson:1973jj,Pelissetto:2000ek,Zinn-Justin:1999opn},
\begin{align}
y_t &= \frac{1}{\nu} \,, \quad y_h = \frac{\beta\delta}{\nu} \,, \quad \beta = \frac{\nu}{2}(d - 2 + \eta) \,, \quad \gamma = \beta(\delta - 1) \,, \nonumber\\[1ex]
\gamma &= (2 - \eta)\nu \,, \quad \delta = \frac{d + 2 - \eta}{d - 2 + \eta} \,, \quad \nu d = \beta(1 + \delta) \,, \label{eq:scaling_law}
\end{align}
which imply that only two of the exponents are independent, e.g., $\nu$ and $\eta$.

The exponents in \Eq{eq:scaling_law} are defined through the critical behavior of observables. We take the expectation value of the $\sigma$ field, $\sigma_0\equiv\langle\sigma\rangle$, i.e., the component of $\phi_a$ along the direction of the explicit symmetry breaking, as the order parameter, and introduce the dimensionless reduced order parameter $M=\sigma_0/f_\pi$ with $f_\pi=93.5\,\mathrm{MeV}$. The exponents $\beta$ and $\delta$ govern the critical behavior of $M$ along the $\tau$ and $h$ directions, respectively,
\begin{align}
    M \sim (-\tau)^\beta \quad (\tau<0,\ h=0)\,, \quad M \sim h^{1/\delta} \quad (\tau=0)\,, \label{eq:beta_delta}
\end{align}
while $\nu$ describes the divergence of the correlation length $\xi$,
\begin{align}
   \xi \sim \vert\tau\vert^{-\nu} \quad (h=0)\,. \label{eq:gamma_nu}
\end{align}
Along the $h$ direction at $\tau=0$, the correlation length diverges as $\xi\sim h^{-\nu_c}$ with $\nu_c=\nu/(\beta\delta)=1/y_h$, which controls the scaling of dynamical quantities with the explicit breaking $c$ discussed in \sec{sec:dynamic_critical}.

%%%%%%%%%%%%%%%%%%%%%%%%%%%%%%%%%%%%%%%%%
\begin{table*}[t]
\caption{Critical exponents of the three-dimensional $O(N)$ universality classes for $N=2$, 3 and 4, obtained in this work within the LPA and LPA$'$ truncations, in comparison with previous FRG results in the same or comparable truncations and with high-precision calculation results. In this work, $\beta$ and $\delta$ are extracted from the power laws of the order parameter, $\eta$ is the value of the anomalous dimension $\eta_\phi$ obtained from the infrared value of its flow cf. \Fig{fig:rho0_LPA_k}, and $\nu$ follows from the scaling relation $\beta=\nu(d-2+\eta)/2$. QM denotes the quark-meson model. MC and CB denote Monte Carlo simulations and the conformal bootstrap, respectively. Values marked with an asterisk are obtained from scaling relations.}\label{tab:exponents}
\begin{tabular}{lcccc}
\toprule
 & $\beta$ & $\delta$ & $\nu$ & $\eta$\\
\midrule
\multicolumn{5}{l}{LPA}\\
$O(2)$, this work & 0.3526 & 4.9936 & 0.7052$^*$ & 0\\
$O(3)$, this work & 0.3799 & 4.9933 & 0.7598$^*$ & 0\\
$O(4)$, this work & 0.4009 & 4.9932 & 0.8018$^*$ & 0\\
$O(2)$, Ref.~\cite{Litim:2002cf} & 0.3541$^*$ & 5$^*$ & 0.7082 & 0\\ 
$O(3)$, Ref.~\cite{Litim:2002cf} & 0.3806$^*$ & 5$^*$ & 0.7611 & 0\\ 
$O(4)$, Ref.~\cite{Litim:2002cf,Tan:2022ksv} & 0.4022$^*$ & 5$^*$ & 0.8043 & 0\\ 
$O(4)$, Ref.~\cite{Braun:2007td} & 0.4030(30) & 4.973(30) & 0.8053(60) & 0\\ 
$O(4)$ QM, Ref.~\cite{Chen:2021iuo} & 0.3989(41) & 4.975(57) & 0.7878(25) & 0\\ 
\midrule
\multicolumn{5}{l}{LPA$'$}\\
$O(2)$, this work & 0.3573 & 4.7452 & 0.6846$^*$ & 0.0438\\
$O(3)$, this work & 0.3805 & 4.7609 & 0.7311$^*$ & 0.0409\\
$O(4)$, this work & 0.3996 & 4.7801 & 0.7705$^*$ & 0.0373\\
$O(4)$, Ref.~\cite{Tetradis:1993ts} & 0.409 & 4.80$^*$ & 0.791 & 0.034\\ % Tetradis & Wetterich, NPB 422 (1994) 541
$O(4)$, Ref.~\cite{Bohr:2000gp} & 0.40 & 4.79 & 0.78 & 0.037\\ % Bohr, Schaefer, Wambach, IJMPA 16 (2001) 3823
$O(4)$, Ref.~\cite{Tan:2022ksv} & 0.4051$^*$ & 4.7841$^*$ & 0.7811 & 0.0373\\ % Braun et al., PRD 111 (2025) 094010
\midrule
\multicolumn{5}{l}{High-precision results}\\
$O(2)$, MC~\cite{Hasenbusch:2025yrl} & 0.34868(1)$^*$ & 4.7795(1)$^*$ & 0.671718(23) & 0.03816(2)\\ % Hasenbusch, arXiv:2507.19265 (2025)
$O(4)$, CB~\cite{Kos:2015mba} & 0.3877(47)$^*$ & 4.781(18)$^*$ & 0.7472(87) & 0.0378(32)\\ % Kos, Poland, Simmons-Duffin, Vichi, JHEP 11 (2015) 106
$O(4)$, FRG $\mathcal{O}(\partial^4)$~\cite{DePolsi:2020pjk} & 0.387$^*$ & 4.792$^*$ & 0.7478(9) & 0.0360(12)\\ % De Polsi et al., PRE 101 (2020) 042113
\bottomrule
\end{tabular}
\end{table*}
%%%%%%%%%%%%%%%%%%%%%%%%%%%%%%%%%%%%%%%%%

We begin with the critical exponents $\beta$ and $\delta$, which are extracted from the power laws in \Eq{eq:beta_delta}. \Fig{fig:beta} shows $\ln (\sigma_0)$ as a function of $\ln(-\tau)$ in the broken phase at $c=0$, and \Fig{fig:delta} shows $\ln (\sigma_0)$ as a function of $\ln c$ at $T=T_c$, for $N=2$, 3 and 4 obtained in the LPA (left panels) and the LPA$'$ (right panels). In both cases the double-logarithmic plots exhibit a clear linear behavior, and the critical exponents are obtained from linear fits: $\beta$ is given by the slope in \Fig{fig:beta}, and $\delta$ by the inverse slope in \Fig{fig:delta}. The resulting values are listed in the legends of the figures.

In the LPA truncation the anomalous dimension vanishes, and the scaling relation for $\delta$ in \Eq{eq:scaling_law} yields $\delta=(d+2)/(d-2)=5$ in $d=3$. The values $\delta\simeq4.993$ in the left panel of \Fig{fig:delta} deviate from this value by only about $0.1\%$ for all $N$, which demonstrates the numerical accuracy of our computation. Moreover, $\eta=0$ implies $\beta=\nu/2$, and the LPA values of $\beta$ in the left panel of \Fig{fig:beta} agree within $0.5\%$ with $\nu/2=0.3541$, $0.3806$ and $0.4022$ for $N=2$, 3 and 4 obtained from the fixed-point analysis in the LPA \cite{Litim:2002cf,Tan:2022ksv}, as well as with previous FRG results for the $O(4)$ model in the LPA, e.g., $\beta=0.4030(30)$ \cite{Braun:2007td} and $0.3989(41)$ \cite{Chen:2021iuo}.

In the LPA$'$, the running of the wave function renormalization generates a nonvanishing anomalous dimension $\eta_\phi$, which lowers $\delta$ to $4.745$, $4.761$ and $4.780$ for $N=2$, 3 and 4, respectively. As a consistency check, we insert the anomalous dimensions obtained directly from the flow, $\eta_\phi\simeq0.0438$, $0.0409$ and $0.0373$ (see \Fig{fig:rho0_LPA_k}), into the scaling relation $\delta=(d+2-\eta)/(d-2+\eta)$, which yields $\delta\simeq4.748$, $4.764$ and $4.784$, in agreement with the fitted values within $0.1\%$. The correlation length exponent $\nu$ is then determined from the hyperscaling relation $\beta=\nu(d-2+\eta)/2$ in \Eq{eq:scaling_law}, which gives $\nu\simeq0.6846$, $0.7311$ and $0.7705$ for $N=2$, 3 and 4, respectively. Compared with the high-precision results $\beta=0.34868(1)$, $\delta=4.7795(1)$ for $O(2)$ \cite{Hasenbusch:2025yrl},
$\beta=0.3689(3)$, $\delta=4.783(3)$ for $O(3)$ \cite{Campostrini:2002ky}, and $\beta\simeq0.387$, $\delta\simeq4.792$ for $O(4)$ \cite{DePolsi:2020pjk}, our LPA$'$ values of $\delta$ agree within $1\%$, whereas $\beta$ is larger by about $3\%$. These deviations are expected to be reduced at higher orders of the derivative expansion, which converges rapidly for $O(N)$ models \cite{Balog:2019rrg,DePolsi:2020pjk}.

%%%%%%%%%%%%%%%%%%%%%%%%%%%%%
\begin{figure}[t]
\includegraphics[width=0.45\textwidth]{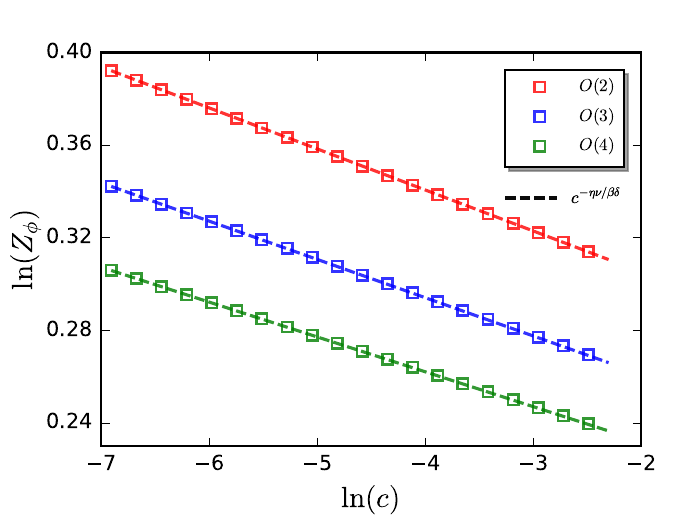}
\caption{Logarithm of the wave function renormalization $Z_\phi\equiv Z_{\phi,k\to0}$ as a function of $\ln c$ at $T=T_c$ for $N=2$, 3 and 4, obtained in the LPA$'$. The dashed lines denote the power law $Z_\phi\propto c^{-\eta\nu/(\beta\delta)}$, cf.~\Eq{eq:Zphi_c}.}\label{fig:Zphi_c}
\end{figure}
%%%%%%%%%%%%%%%%%%%%%%%%%%%%%

%%%%%%%%%%%%%%%%%%%%%%%%%%%%%
\begin{figure*}[t]
\includegraphics[width=0.45\textwidth]{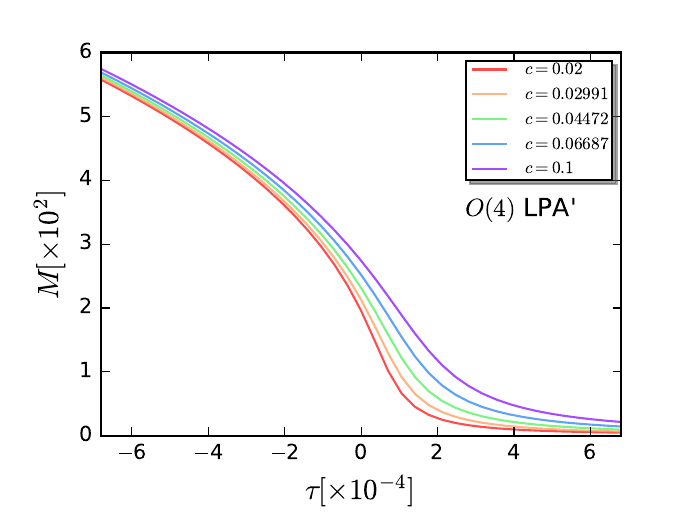}\hspace{0.3cm}
\includegraphics[width=0.45\textwidth]{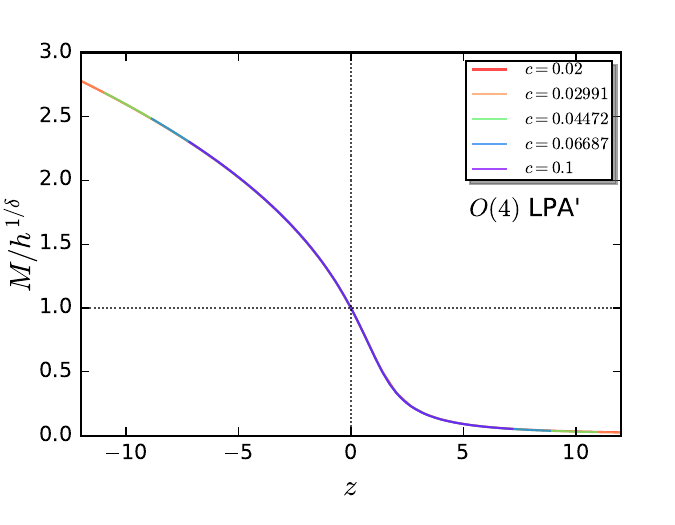}
\caption{Left panel: reduced order parameter $M$ as a function of the reduced temperature $\tau$ for several values of the explicit symmetry breaking $c$ for $N=4$, obtained in the LPA$'$. Right panel: rescaled order parameter $M/h^{1/\delta}$ as a function of the scaling variable $z=\tau/h^{1/(\beta\delta)}$ for the same values of $c$, using the LPA$'$ exponents from Figs.~\ref{fig:beta} and \ref{fig:delta}. The dotted lines indicate the normalization $f_G(0)=1$.}\label{fig:MscaleO4}
\end{figure*}
%%%%%%%%%%%%%%%%%%%%%%%%%%%%%
%%%%%%%%%%%%%%%%%%%%%%%%%%%%%
\begin{figure}[t]
\includegraphics[width=0.45\textwidth]{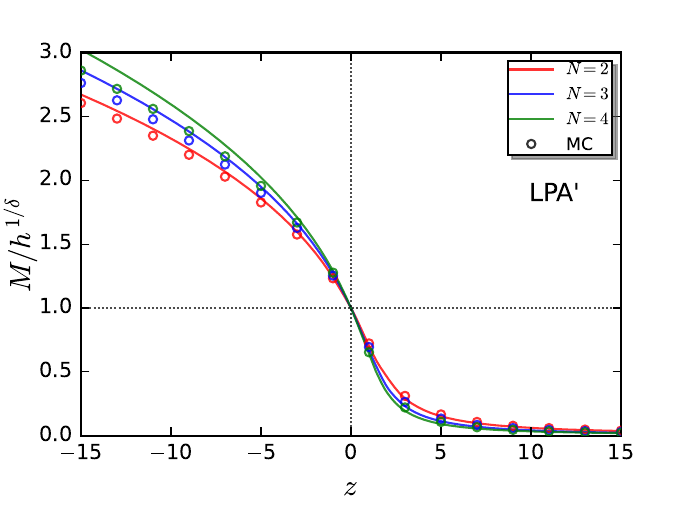}
\caption{Scaling function of the order parameter, $f_G(z)=M/h^{1/\delta}$, as a function of the scaling variable $z$ for $N=2$, 3 and 4, obtained in the LPA$'$ (solid lines). The open circles denote the corresponding Monte Carlo (MC) results, obtained from the parametrizations of the magnetic equation of state of Ref.~\cite{Karsch:2023pga} for $O(2)$, Ref.~\cite{Campostrini:2002ky} for $O(3)$, and Ref.~\cite{Engels:2011km} for $O(4)$.}\label{fig:sigma0_scaling}
\end{figure}
%%%%%%%%%%%%%%%%%%%%%%%%%%%%%

Within the LPA$'$, the wave function renormalization $Z_\phi\equiv Z_{\phi,k\to0}$ also displays critical scaling. This quantity is directly related to the static anomalous dimension $\eta_\phi$. At criticality one expects $\Gamma^{(2)}(p)\propto p^{2-\eta}$ for $p\gg\xi^{-1}$; correspondingly, $Z_{\phi,k}$ scales as $Z_{\phi,k}\sim k^{-\eta}$, which implies $Z_\phi\sim\xi^{\eta}$. At $T=T_c$ the correlation length diverges as $\xi\sim c^{-\nu_c}$, and one thus expects
\begin{align}
    Z_\phi \sim c^{-\eta\nu/(\beta\delta)}\,, \label{eq:Zphi_c}
\end{align}
where $\nu_c=\nu/(\beta\delta)$ has been used. Figure~\ref{fig:Zphi_c} shows $\ln Z_\phi$ as a function of $\ln c$ at $T=T_c$ for $N=2$, 3 and 4. In the whole range of $c$, $\ln Z_\phi$ decreases linearly with $\ln c$, i.e., $Z_\phi$ diverges as the critical point is approached. The slopes of the linear fits agree well with the values $\eta\nu/(\beta\delta)\simeq 0.0177$, $0.0165$ and $0.0150$. This provides a nontrivial consistency check.

The critical exponents obtained in this work are summarized in Table~\ref{tab:exponents}, together with previous FRG results in the same or comparable truncations and high-precision reference values. In the LPA, our results are in good agreement with the fixed-point values of Ref. \cite{Litim:2002cf} as well as with previous computations \cite{Braun:2007td,Tan:2022ksv}. In the LPA$'$, our results for $N=4$ are consistent with previous FRG computations in comparable truncations \cite{Tetradis:1993ts,Bohr:2000gp}.

%%%%%%%%%%%%%%%%%%%%%%%%%%%%%
\begin{figure*}[t]
\includegraphics[width=0.45\textwidth]{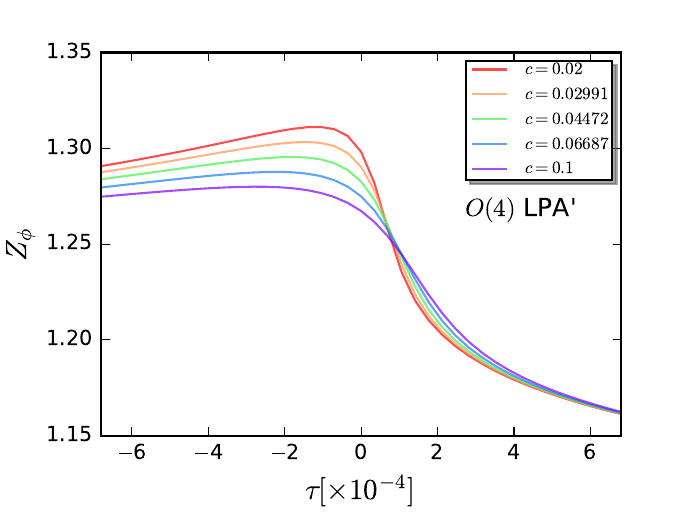}\hspace{0.3cm}
\includegraphics[width=0.45\textwidth]{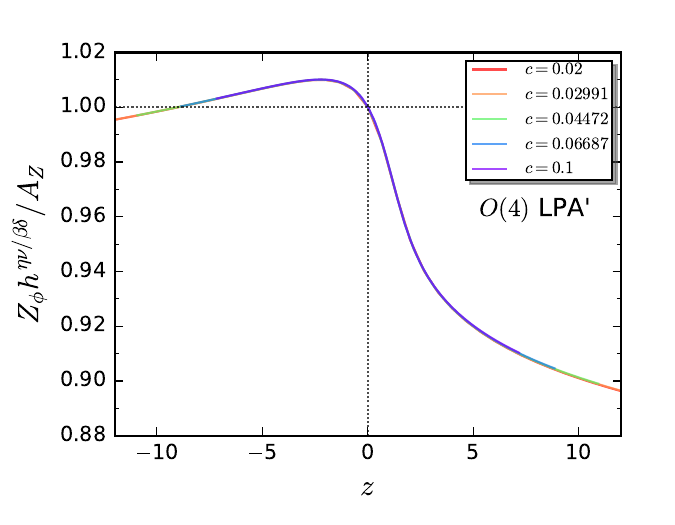}
\caption{Left panel: wave function renormalization $Z_\phi$ as a function of the reduced temperature $\tau$ for several values of $c$ for $N=4$, obtained in the LPA$'$. Right panel: rescaled wave function renormalization $Z_\phi h^{\eta\nu/(\beta\delta)}/A_Z$ as a function of the scaling variable $z$ for the same values of $c$, cf.~\Eq{eq:Zphi_scaling}.}\label{fig:ZphiscaleO4}
\end{figure*}
%%%%%%%%%%%%%%%%%%%%%%%%%%%%%

%%%%%%%%%%%%%%%%%%%%%%%%%%%%%
\begin{figure}[t]
\includegraphics[width=0.45\textwidth]{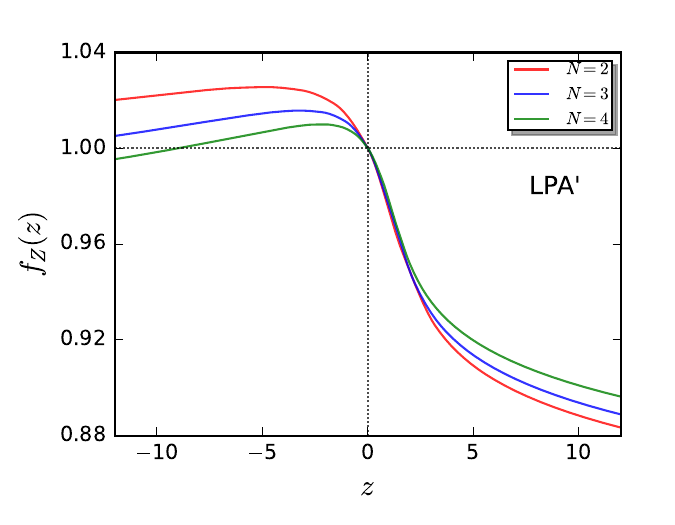}
\caption{Scaling function of the wave function renormalization, $f_Z(z)=Z_\phi h^{\eta\nu/(\beta\delta)}/A_Z$, as a function of the scaling variable $z$ for $N=2$, 3 and 4, obtained in the LPA$'$. The dotted lines indicate the normalization $f_Z(0)=1$.}\label{fig:Zphi_scaling}
\end{figure}
%%%%%%%%%%%%%%%%%%%%%%%%%%%%%

Beyond the critical exponents, we now turn to the universal scaling functions. In the vicinity of the critical point, the scaling form in \Eq{eq:scaling_f} implies that the magnetic equation of state, i.e., the relation among $M$, $\tau$ and $h$, is determined by a single universal function of one scaling variable. Two equivalent parametrizations are commonly used \cite{Braun:2007td,Engels:2011km}. The first one is the Widom--Griffiths form \cite{Widom:1965pus,Griffiths:1967zza}, 
\begin{align}
    y = y(x)\,, \qquad x\equiv\frac{\tau}{M^{1/\beta}}\,, \qquad y\equiv\frac{h}{M^{\delta}}\,, \label{eq:WG}
\end{align}
normalized by $y(0)=1$ and $y(-1)=0$, where $x=-1$ corresponds to the coexistence line. In this form both the scaling function and the scaling variable depend on the order parameter. Alternatively, choosing $\ell=h^{-1/y_h}$ in \Eq{eq:scaling_f}, the singular free energy becomes a function of $h$ and the scaling variable $z$ only. Since $\sigma_0=-\partial f_s/\partial c$, the order parameter then obeys
\begin{align}
    M = h^{1/\delta} f_G(z)\,, \qquad z \equiv \frac{\tau}{h^{1/(\beta\delta)}}\,, \label{eq:EoS}
\end{align}
where $f_G(z)$ is a universal scaling function. The two forms are related through $z=x\,y^{-1/(\beta\delta)}$ and $f_G(z)=y^{-1/\delta}$. In this work we adopt the second form. Its scaling variable $z$ depends only on the external parameters $\tau$ and $h$ and not on the order parameter. Hence derivatives of $f_G(z)$, such as the scaling functions of the susceptibilities, can be taken directly with respect to $z$. This form is also the one commonly used in scaling analyses of lattice QCD \cite{Engels:2011km,HotQCD:2019xnw}. The normalization constants $T_0$ and $H_0$ in \Eq{eq:tau_h} are fixed by requiring $M(\tau=0,h)=h^{1/\delta}$ and $M(\tau<0,h=0)=(-\tau)^\beta$, or equivalently $f_G(0)=1$ and $f_G(z)\to(-z)^\beta$ for $z\to-\infty$.

We now turn to the dependence on the reduced temperature at finite explicit symmetry breaking, focusing first on $N=4$ in the LPA$'$ approximation. The left panel of \Fig{fig:MscaleO4} shows $M$ as a function of $\tau$ for several different values of $c$, equally spaced on a logarithmic scale in the range $0.02\le c\le0.1$. The explicit symmetry breaking turns the second-order phase transition into a smooth crossover, with a finite order parameter in the symmetric phase. With increasing $c$, $M$ increases and the crossover becomes broader. According to the magnetic equation of state \Eq{eq:EoS}, these curves should collapse onto a single universal curve once $M/h^{1/\delta}$ is plotted as a function of the scaling variable $z=\tau/h^{1/(\beta\delta)}$. This is demonstrated in the right panel of \Fig{fig:MscaleO4}. Using the LPA$'$ values of $\beta$ and $\delta$ determined above, the rescaled results for all five values of $c$ fall on top of each other over the whole range $-12\lesssim z\lesssim12$. Such a data collapse is not guaranteed a priori, since contributions from the regular part of the free energy density can become sizable for larger external fields. The collapse shows that these contributions are negligible for the values of $c$ considered here. The resulting curve is the scaling function $f_G(z)$ of the order parameter, which satisfies $f_G(0)=1$ by construction.

The scaling functions $f_G(z)$ for $N=2$, 3 and 4 are compared in \Fig{fig:sigma0_scaling}. Away from $z=0$ they exhibit a pronounced $N$ dependence, which reflects the different critical exponents. In the broken phase, $f_G(z)$ shows the asymptotic behavior as $(-z)^\beta$ for $z\to-\infty$, with subleading corrections in powers of $(-z)^{-\beta\delta/2}$ induced by the Goldstone modes \cite{Engels:2011km}, and hence rises faster for larger $N$. In the symmetric phase, $M\propto h$ for $h\to0$, which implies $f_G(z)\propto z^{-\gamma}$ for $z\to\infty$ \cite{Griffiths:1967zza,Engels:2011km}. Since $\gamma=\beta(\delta-1)\simeq1.34$, $1.43$ and $1.51$ for $N=2$, 3 and 4 in the LPA$'$, $f_G(z)$ decays faster with increasing $N$. As a consequence, the drop of the order parameter across the crossover region becomes steeper as $N$ increases. In \Fig{fig:sigma0_scaling} our results are also compared with Monte Carlo determinations of the magnetic equation of state for the three universality classes \cite{Karsch:2023pga,Campostrini:2002ky,Engels:2011km}. In particular, for increasing $N$ the qualitative ordering is correctly reproduced by LPA$'$. The small quantitative deviations that develop towards the coexistence line can be traced back to the difference in the critical exponent $\beta$, since $f_G(z)\to(-z)^\beta$ for $z\to-\infty$.

A similar analysis applies to the wave function renormalization. The left panel of \Fig{fig:ZphiscaleO4} shows $Z_\phi$ as a function of $\tau$ for $N=4$ and the same values of $c$ as in \Fig{fig:MscaleO4}. In the broken phase, $Z_\phi$ develops a maximum slightly below $T_c$, followed by a rapid decrease across the crossover region. With decreasing $c$, the maximum becomes higher and moves towards $\tau=0$, whereas deep in the symmetric phase the curves merge, since there the correlation length is controlled by $\tau$ rather than by $c$. In the chiral limit $c\to0$, the maximum moves to $\tau=0$ and turns into a divergence at the critical point, $Z_\phi\propto|\tau|^{-\eta\nu}$, in accordance with the divergence $Z_\phi\propto c^{-\eta\nu/(\beta\delta)}$ at $T=T_c$ in \Eq{eq:Zphi_c}. This behavior follows from $Z_\phi\propto\xi^\eta$ together with the scaling form of the correlation length, $\xi=h^{-\nu_c}f_\xi(z)$, which yields
\begin{align}
    Z_\phi = A_Z h^{-\eta\nu/(\beta\delta)} f_Z(z)\,, \label{eq:Zphi_scaling}
\end{align}
where $A_Z$ is a non-universal amplitude, fixed by the behavior at $T=T_c$ in \Eq{eq:Zphi_c}, and the universal scaling function $f_Z(z)$ is normalized as $f_Z(0)=1$. Accordingly, the right panel of \Fig{fig:ZphiscaleO4} shows the rescaled quantity $Z_\phi h^{\eta\nu/(\beta\delta)}/A_Z$ as a function of $z$, and again the results for all values of $c$ collapse onto a single curve. The scaling function $f_Z(z)$ has a maximum at $z\approx-2.2$ and decreases monotonically for larger $z$. For $|z|\to\infty$, i.e., $h\to0$ at fixed $\tau$, one expects $Z_\phi\propto|\tau|^{-\eta\nu}$ and hence $f_Z(z)\propto|z|^{-\eta\nu}$. With $\eta\nu\simeq0.03$, this explains the very slow decrease of $f_Z(z)$ at large positive $z$.

The scaling functions $f_Z(z)$ for $N=2$, 3 and 4 are compared in \Fig{fig:Zphi_scaling}. By construction, all curves coincide at $z=0$. Their qualitative behavior is the same for all $N$: a broad maximum in the broken phase, a rapid decrease in the crossover region $0\lesssim z\lesssim3$, and a slow decay for larger $z$. For $z>0$ the three curves lie close to each other. This is consistent with the asymptotic behavior $f_Z\propto z^{-\eta\nu}$, since $\eta\nu\simeq0.030$, $0.030$ and $0.029$ for $N=2$, 3 and 4 in the LPA$'$ are almost independent of $N$. In the broken phase, the maximum of $f_Z(z)$ becomes more pronounced and moves towards $z=0$ with increasing $N$.

Finally, we note that the scaling functions of $M$ and $Z_\phi$ combine into that of the spin stiffness $\rho_s=Z_\phi\sigma_0^2$. \Eq{eq:EoS} and \Eq{eq:Zphi_scaling} give $\rho_s\propto h^{2/\delta-\eta\nu/(\beta\delta)}f_G^2(z)f_Z(z)=h^{\nu/(\beta\delta)}f_G^2(z)f_Z(z)$, where $2\beta=\nu(1+\eta)$ in $d=3$ has been used. This is in accordance with Josephson's relation $\rho_s\propto\xi^{-(d-2)}$. The spin stiffness determines the critical behavior of the spin-wave velocity $v_s^2=g^2\rho_s/\chi$, which is discussed in \sec{sec:dynamic_critical}.

%%%%%%%%%%%%%%%%%%%%%%%%%%%%%%%%%%%%%%%%%%%%%%%%%%%
\subsection{Dynamic critical behavior and scaling functions}
\label{sec:dynamic_critical}

The dynamic critical behavior of $O(N)$ Model~G is controlled by the behavior of the kinetic coefficients $\Gamma_{\phi,k}$ and $\gamma_{n,k}$ at the fixed points of the FRG flow. The fixed points are conveniently organized in terms of two dimensionless combinations \cite{Roth:2024rbi,Roth:2024hcu}: the effective mode coupling $f\propto g^2T\,k^{d-4}/(\Gamma_\phi\gamma_n)$ at the scale $k$, which measures the strength of the reversible couplings relative to dissipation, and the ratio $w\propto\Gamma_\phi/\gamma_n$ of the relaxation rates of the order parameter and charge densities. In analogy to the static anomalous dimension $\eta_\phi$, their scale dependence is characterized by the dynamic anomalous dimensions $x_{\Gamma_\phi}$ and $x_{\gamma_n}$ defined in \Eq{eq:x_Gamma_phi_n}. In the scaling regime, i.e., deep in the infrared, the wave function renormalization and the kinetic coefficients are expected to behave as $Z_{\phi,k}\sim k^{-\eta_\phi}$, $\Gamma_{\phi,k}\sim k^{-x_{\Gamma_\phi}}$ and $\gamma_{n,k}\sim k^{-x_{\gamma_n}}$, whereas the inverse charge susceptibility $Z_{n,k}$ is not renormalized. Consequently, the relaxation rate of the order parameter and the diffusion rate of the charge densities at momenta $p\sim k$ scale as $\omega_\phi\sim k^{z_\phi}$ and $\omega_n\sim k^{z_n}$, with the dynamic critical exponents given in \Eq{eq:zphizn}.

The fixed-point structure of $O(N)$ Model~G has been established within the $\epsilon$-expansion \cite{Halperin:1976zza,DeDominicis:1977fw,Tauber:1996iaf} and, more recently, within the real-time FRG \cite{Roth:2024rbi,Roth:2024hcu}. Besides the Gaussian fixed point, there is a Model A fixed point with $f^*=0$, at which the order parameter decouples from the conserved charges and its dynamics reduces to the purely relaxational one of Model A. At finite $f^*$, there are two weak-scaling fixed points with $w^*=0$ and $w^*=\infty$, at which the relaxation rates of the two sectors separate: their dynamic critical exponents differ, $z_\phi\neq z_n$. Finally, at the strong-scaling fixed point with $0<w^*<\infty$, both sectors relax on a common time scale and their dynamic critical exponents coincide. In this case, the order parameter and the charge densities share the same dynamic exponent, $z_\phi=z_n=d/2$, and \Eq{eq:zphizn} leads to
\begin{align}
    x_{\Gamma_\phi}+\eta_\phi=x_{\gamma_n}=2-\frac{d}{2}=\frac{1}{2}\,, \label{eq:strong_scaling}
\end{align}
where $d=3$ has been used in the last step. Among these fixed points, only the strong-scaling one is infrared stable \cite{Tauber:1996iaf, Roth:2024hcu}. It therefore governs the critical dynamics of $O(N)$ Model~G, and it is the fixed point on which we focus in this work.

For $N=2$ and 3, the dynamics considered here corresponds to Model E and to the original Model G, which describe easy-plane ferromagnets and isotropic antiferromagnets, respectively \cite{Halperin:1976zza,Hohenberg:1977ym},
whereas $N=4$ is relevant for the chiral phase transition of two-flavor QCD \cite{Rajagopal:1992qz}. For the latter, a dynamic critical exponent compatible with $d/2$ has been obtained in classical-statistical simulations \cite{Florio:2021jlx,Florio:2023kmy}
and within the real-time FRG \cite{Roth:2024rbi,Roth:2024hcu}.
In the following, we first discuss the flows of the dynamic anomalous dimensions and the critical behavior of the kinetic coefficients in the symmetric and in the broken phase, then the dynamic scaling functions, and finally the critical behavior of the pion velocity.

%%%%%%%%%%%%%%%%%%%%%%%%%%%%%
\begin{figure*}[t]
\includegraphics[width=0.45\textwidth]{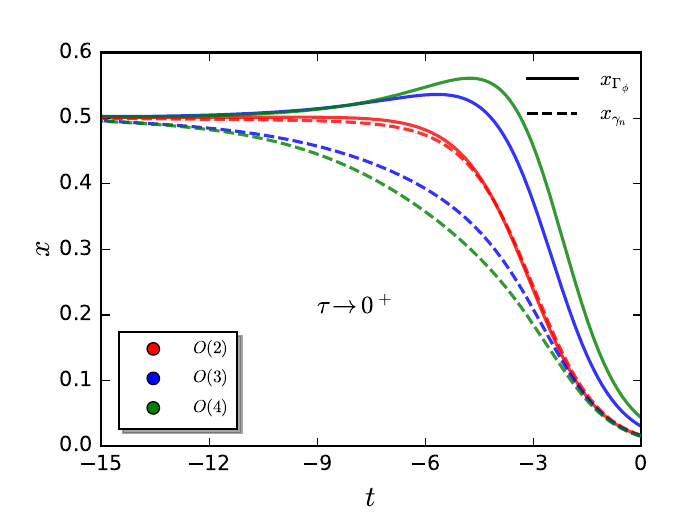}\hspace{0.3cm}
\includegraphics[width=0.45\textwidth]{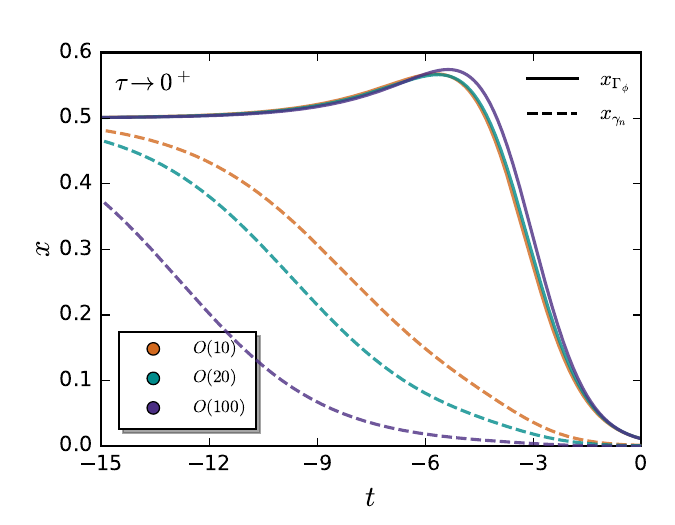}
\caption{Dynamic anomalous dimensions $x_{\Gamma_\phi}$ (solid lines) and $x_{\gamma_n}$ (dashed lines) as functions of the RG time $t=\ln(k/\Lambda)$ in the symmetric phase at $\tau\to0^+$ for $N=2$, 3 and 4 (left panel) and for $N=10$, 20 and 100 (right panel).}\label{fig:xΓϕxγnsymk_LPA}
\end{figure*}
%%%%%%%%%%%%%%%%%%%%%%%%%%%%%

%%%%%%%%%%%%%%%%%%%%%%%%%%%%%
\begin{figure*}[t]
\includegraphics[width=0.45\textwidth]{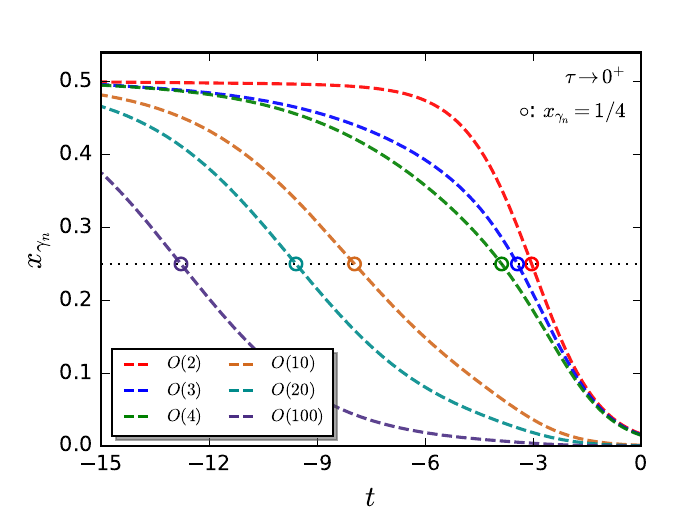}\hspace{0.3cm}
\includegraphics[width=0.45\textwidth]{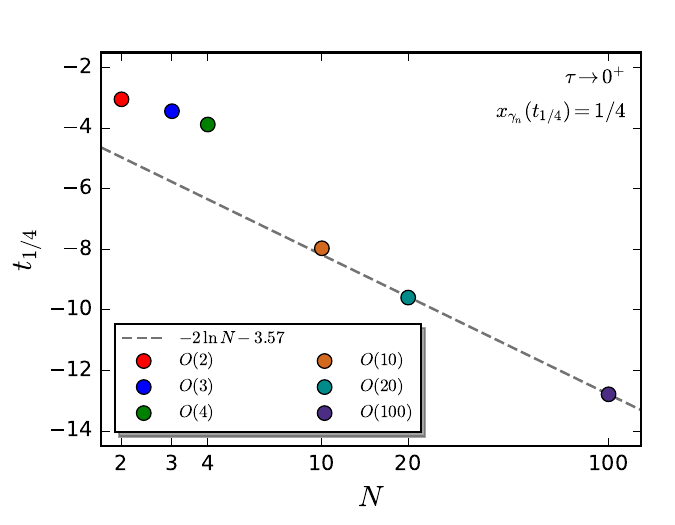}
\caption{Left panel: dynamic anomalous dimension $x_{\gamma_n}$ as a function of the RG time $t$ in the symmetric phase at $\tau\to0^+$ for $N=2$, 3, 4, 10, 20 and 100. The circles mark the RG time $t_{1/4}$ at which $x_{\gamma_n}$ reaches half of its fixed-point value, $x_{\gamma_n}(t_{1/4})=1/4$, indicated by the dotted line. Right panel: $t_{1/4}$ as a function of $N$ on a logarithmic scale. The dashed line denotes $t_{1/4}=-2\ln N-3.57$, i.e., a line with slope $-2$ through the point for $N=100$.} \label{fig:xγnsym_LPA_k_half}
\end{figure*}
%%%%%%%%%%%%%%%%%%%%%%%%%%%%%

In the symmetric phase with $\sigma_0=0$, the order parameter and the charge densities do not mix, and the three-point vertices derived from the effective potential, which are proportional to $\sigma_0$, vanish. The flows of $\Gamma_{\phi,k}$ and $\gamma_{n,k}$ are therefore driven by the mode-coupling vertices alone. The left panel of \Fig{fig:xΓϕxγnsymk_LPA} shows the resulting anomalous dimensions $x_{\Gamma_\phi}$ and $x_{\gamma_n}$ as functions of the RG time $t$ for $N=2$, 3 and 4, as the critical temperature is approached from the symmetric phase, i.e., for $\tau\to0^+$. Since the effective potential is expanded about $\rho_0=0$, the static anomalous dimension vanishes in the present truncation, and $Z_\phi$ remains constant. Starting from small values in the ultraviolet, both anomalous dimensions grow rapidly and approach a plateau in the infrared, with $x_{\Gamma_\phi}\simeq0.5009$, $0.5028$, $0.5014$ and $x_{\gamma_n}\simeq0.4996$, $0.4961$, $0.4952$ for $N=2$, 3 and 4 at $t=-15$. With $\eta_\phi=0$, this is in agreement with the strong scaling relation \Eq{eq:strong_scaling}, i.e., $z_\phi=z_n=3/2$. The approach to the fixed point depends on $N$. For $N=2$, $x_{\Gamma_\phi}$ and $x_{\gamma_n}$ almost coincide along the whole flow. For $N=3$ and 4, in contrast, $x_{\Gamma_\phi}$ exhibits a maximum and approaches its fixed-point value from above, whereas $x_{\gamma_n}$ approaches it from below.

To illustrate the $N$ dependence of the approach to the fixed point, we also consider larger values of $N$, see the right panel of \Fig{fig:xΓϕxγnsymk_LPA} for $N=10$, 20 and 100. The flow of $x_{\Gamma_\phi}$ changes only little with $N$: as for $N=3$ and 4, it exhibits a maximum at intermediate scales and approaches $1/2$ in the infrared. In contrast, the growth of $x_{\gamma_n}$ is shifted to increasingly smaller scales. At $t=-15$, one has $x_{\gamma_n}\simeq0.48$ and $0.47$ for $N=10$ and 20, and only $0.37$ for $N=100$, and $x_{\gamma_n}$ is still increasing. Hence, over a wide range of scales the order parameter already relaxes with $z_\phi\simeq3/2$, whereas the dynamics of the charge densities is still close to normal diffusion, $z_n=2-x_{\gamma_n}\approx2$. For large $N$, strong scaling is therefore not yet realized within the range of RG times considered here. Since the strong-scaling fixed point is infrared stable \cite{Tauber:1996iaf}, $x_{\gamma_n}$ is nevertheless expected to approach $1/2$ at even smaller scales.

This different behavior originates from the tensor structure of the mode-coupling vertices in \Eq{eq:Gamma3}. Each component $\phi_a$ couples to the $N-1$ charge densities $n_{ab}$ with $b\neq a$, such that the contributions to the flow of $\Gamma_{\phi,k}$ grow with $N$. Each charge density $n_{ab}$, in contrast, couples only to the pair $\phi_a$ and $\phi_b$, independently of $N$. With increasing $N$, $\Gamma_{\phi,k}$ therefore grows faster than $\gamma_{n,k}$, which suppresses the effective mode coupling $f\propto g^2Tk^{d-4}/(\Gamma_{\phi,k}\gamma_{n,k})$ driving the flow of $\gamma_{n,k}$, and the growth of $x_{\gamma_n}$ sets in later.

To quantify this shift, we determine the RG time $t_{1/4}$ at which $x_{\gamma_n}$ reaches half of its fixed-point value, $x_{\gamma_n}(t_{1/4})=1/4$, see the left panel of \Fig{fig:xγnsym_LPA_k_half}. With increasing $N$, $t_{1/4}$ moves towards the infrared, from $t_{1/4}\simeq-3.05$ for $N=2$ to $-12.78$ for $N=100$. The right panel shows $t_{1/4}$ as a function of $N$ on a logarithmic scale, together with a line of slope $-2$ through the result for $N=100$, $t_{1/4}=-2\ln N+\mathrm{const}$. For large $N$, the results approach this line: the deviation is small for $N=10$ and negligible for $N=20$. Moreover, the slope between $N=20$ and 100 is $\simeq-1.99$. This indicates that for large $N$ the shift becomes logarithmic, $t_{1/4}\simeq-2\ln N+\mathrm{const}$, i.e., the corresponding scale decreases as $k_{1/4}=\Lambda e^{t_{1/4}}\propto N^{-2}$. The larger deviations for $N\le4$ arise since the shape of $x_{\gamma_n}(t)$ changes between small and large $N$, cf.\ the left panel.

%%%%%%%%%%%%%%%%%%%%%%%%%%%%%
\begin{figure*}[t]
\includegraphics[width=0.45\textwidth]{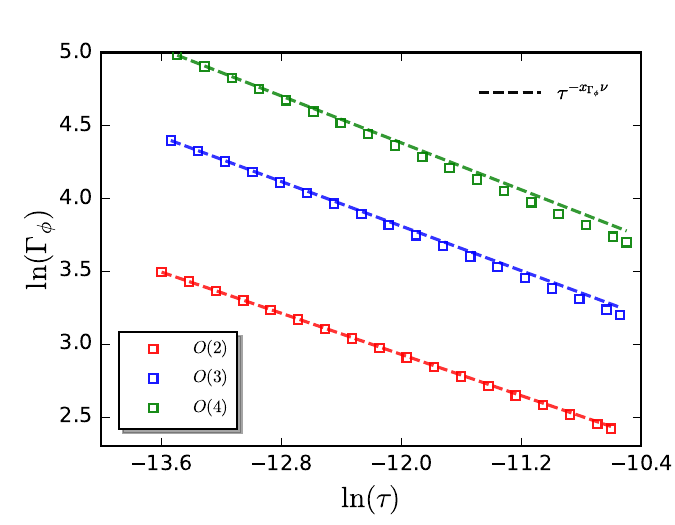}\hspace{0.3cm}
\includegraphics[width=0.45\textwidth]{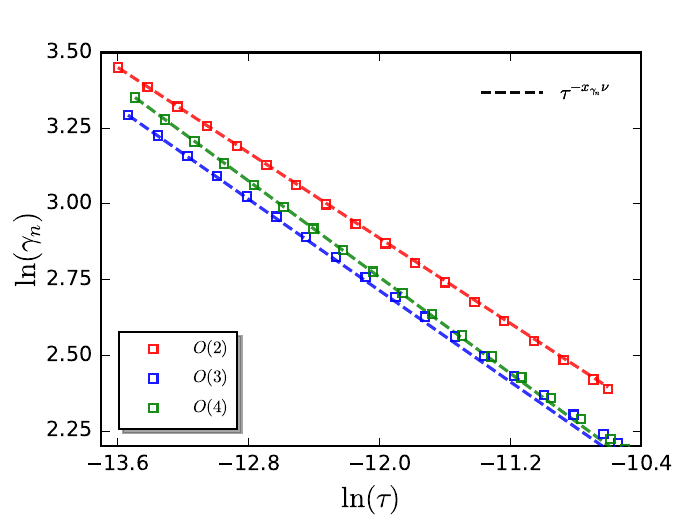}
\caption{Logarithm of the kinetic coefficients $\Gamma_\phi\equiv\Gamma_{\phi,k\to0}$
(left panel) and $\gamma_n\equiv\gamma_{n,k\to0}$ (right panel) as functions of $\ln\tau$ in the symmetric phase at $c=0$ for $N=2$, 3 and 4. The open squares are the numerical results, and the dashed lines denote the power laws in \Eq{eq:Gamma_tau} with the infrared values of $x_{\Gamma_\phi}$ and $x_{\gamma_n}$ from the left panel of \Fig{fig:xΓϕxγnsymk_LPA}.}\label{fig:Γϕγnsym_LPA_T}
\end{figure*}
%%%%%%%%%%%%%%%%%%%%%%%%%%%%%
%%%%%%%%%%%%%%%%%%%%%%%%%%%%%
\begin{figure}[t]
\includegraphics[width=0.45\textwidth]{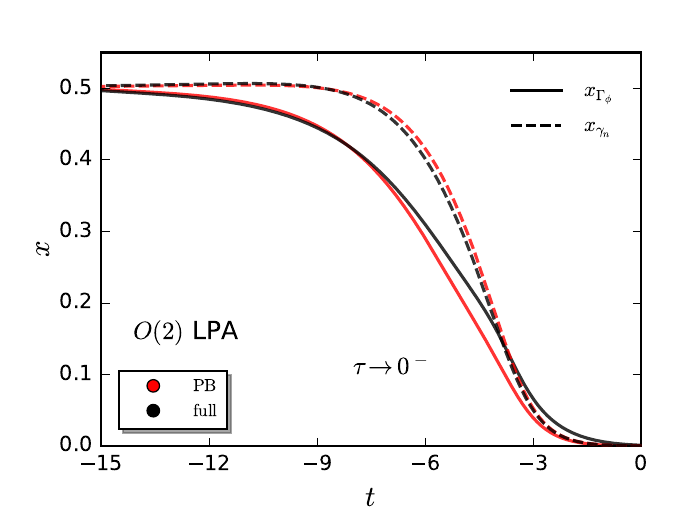}
\caption{Dynamic anomalous dimensions $x_{\Gamma_\phi}$ (solid lines) and $x_{\gamma_n}$ (dashed lines) as functions of the FRG time $t$ in the broken phase at $\tau\to0^-$ in the LPA for $N=2$. The red lines are obtained with only the mode-coupling vertices arising from the Poisson brackets (PB), and the black lines with all vertices (full), including those derived from the effective potential.}\label{fig:xΓϕxγnbreak_LPAfull}
\end{figure}
%%%%%%%%%%%%%%%%%%%%%%%%%%%%%

We now explore the critical behavior of the kinetic coefficients along the temperature direction. Similar to $Z_\phi\sim\xi^{\eta}$ discussed in \sec{sec:static_critical}, the running of the kinetic coefficients stops at $k\sim\xi^{-1}$, and hence $\Gamma_\phi\equiv\Gamma_{\phi,k\to0}$ and $\gamma_n\equiv\gamma_{n,k\to0}$ scale as $\Gamma_\phi\sim\xi^{x_{\Gamma_\phi}}$ and $\gamma_n\sim\xi^{x_{\gamma_n}}$. In the symmetric phase at $c=0$, this implies
\begin{align}
    \Gamma_\phi\sim\tau^{-x_{\Gamma_\phi}\nu}\,,\qquad \gamma_n\sim\tau^{-x_{\gamma_n}\nu}\,, \label{eq:Gamma_tau}
\end{align}
and at $T=T_c$, where the correlation length diverges along the direction of the explicit symmetry breaking as $\xi\sim c^{-\nu_c}$ with $\nu_c=\nu/(\beta\delta)$,
\begin{align}
    \Gamma_\phi\sim c^{-x_{\Gamma_\phi}\nu/(\beta\delta)}\,,\qquad \gamma_n\sim c^{-x_{\gamma_n}\nu/(\beta\delta)}\,. \label{eq:Gamma_c}
\end{align}
Figure~\ref{fig:Γϕγnsym_LPA_T} shows double-logarithmic plots of $\Gamma_\phi$ and $\gamma_n$ as functions of the reduced temperature in the symmetric phase at $c=0$ for $N=2$, 3 and 4. Both kinetic coefficients diverge as $\tau\to0^+$, and their logarithms depend linearly on $\ln\tau$. The dashed lines denote the power laws in \Eq{eq:Gamma_tau} with the infrared values of $x_{\Gamma_\phi}$ and $x_{\gamma_n}$ in \Fig{fig:xΓϕxγnsymk_LPA} and $\nu=2\beta$, which follows from the scaling relations in \Eq{eq:scaling_law} for $\eta_\phi=0$. Linear fits yield the slopes $-0.3584$, $-0.3994$, $-0.4281$ for $\Gamma_\phi$ and $-0.3546$, $-0.3622$, $-0.3882$ for $\gamma_n$, to be compared with $-x_{\Gamma_\phi}\nu\simeq-0.3533$, $-0.3820$, $-0.4021$ and $-x_{\gamma_n}\nu\simeq-0.3523$, $-0.3769$, $-0.3971$, respectively. For $N=2$, the fitted and expected exponents agree within $1.5\%$. For $N=3$ and 4, the fitted exponents of $\Gamma_\phi$ are larger by up to $7\%$, and those of $\gamma_n$ are smaller by up to $4\%$. These deviations reflect corrections to scaling: since $x_{\Gamma_\phi}$ approaches its fixed-point value from above and $x_{\gamma_n}$ from below, see \Fig{fig:xΓϕxγnsymk_LPA}, the effective exponents in the range of $\tau$ considered here are slightly larger and smaller than the asymptotic ones, respectively.

%%%%%%%%%%%%%%%%%%%%%%%%%%%%%
\begin{figure*}[t]
\includegraphics[width=0.45\textwidth]{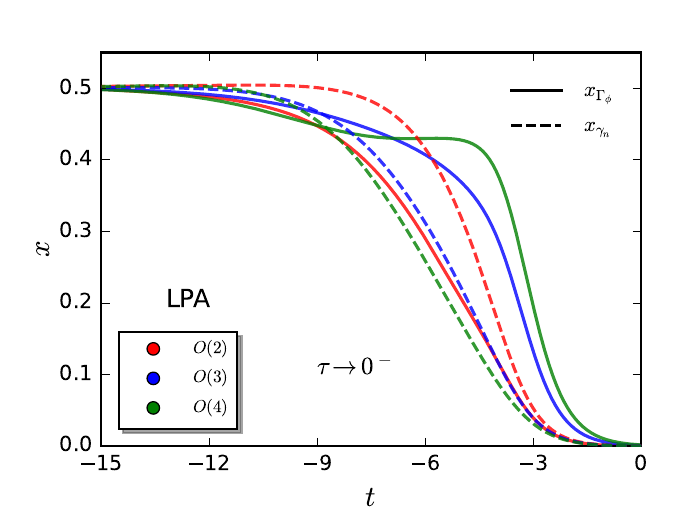}\hspace{0.3cm}
\includegraphics[width=0.45\textwidth]{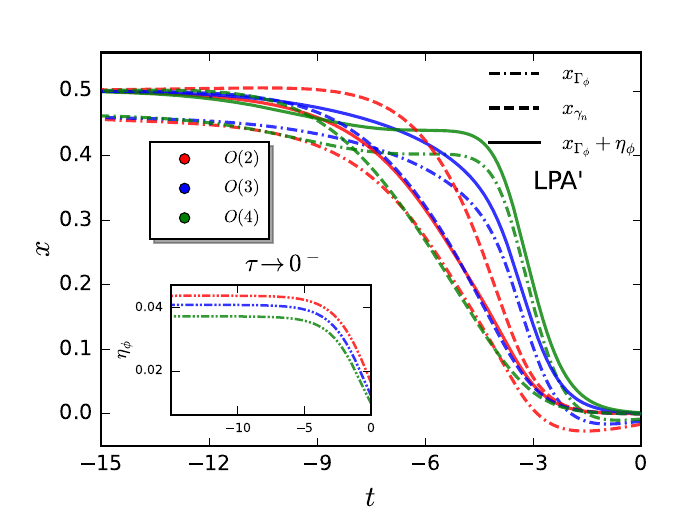}
\caption{Dynamic anomalous dimensions as functions of the RG time $t$ in the broken phase at $\tau\to0^-$ for $N=2$, 3 and 4. Left panel: $x_{\Gamma_\phi}$ (solid lines) and $x_{\gamma_n}$ (dashed lines) obtained in the LPA. Right panel: $x_{\Gamma_\phi}$ (dash-dotted lines), $x_{\gamma_n}$ (dashed lines) and $x_{\Gamma_\phi}+\eta_\phi$ (solid lines) obtained in the LPA$'$; the inset shows the static anomalous dimension $\eta_\phi$. In both truncations only the mode-coupling vertices are taken into account, cf.~\Fig{fig:Gam2-phiqphic-equ}.}\label{fig:xΓϕxγnbreak_LPAN}
\end{figure*}
%%%%%%%%%%%%%%%%%%%%%%%%%%%%%

%%%%%%%%%%%%%%%%%%%%%%%%%%%%%%%%%%%%%%%%%
\begin{table*}[t]
\caption{Infrared values of the dynamic anomalous dimensions $x_{\Gamma_\phi}$ and $x_{\gamma_n}$ at $t=-15$ for $N=2$, 3 and 4, obtained in the symmetric phase at $\tau\to0^+$ and in the broken phase at $\tau\to0^-$ in the LPA and the LPA$'$ approximation. For the broken phase in the LPA$'$, the static anomalous dimension $\eta_\phi$ and the sum $x_{\Gamma_\phi}+\eta_\phi$ are also listed, whereas $\eta_\phi=0$ in the other two cases. The last column shows the exact value of $x_{\Gamma_\phi}+\eta_\phi$ and $x_{\gamma_n}$ implied by strong scaling, \Eq{eq:strong_scaling}. In both phases and both truncations, the results satisfy the strong-scaling relation within numerical accuracy. The shaded rows highlight that $x_{\Gamma_\phi}+\eta_\phi$ and $x_{\gamma_n}$ coincide although $x_{\Gamma_\phi}\neq x_{\gamma_n}$.}\label{tab:x_IR}
\centering
\setlength{\aboverulesep}{0pt}\setlength{\belowrulesep}{0pt}
\renewcommand{\arraystretch}{1.25}
\setlength{\tabcolsep}{5pt}
\begin{tabular}{llccc>{\hspace{2.5em}}c}
\toprule
& & $O(2)$ & $O(3)$ & $O(4)$ & exact\\
\midrule
\multirow{2}{*}{symmetric} & $x_{\Gamma_\phi}$ & 0.5009 & 0.5028 & 0.5014 & \multirow{2}{*}{$\frac{1}{2}$}\\
& $x_{\gamma_n}$ & 0.4996 & 0.4961 & 0.4952 & \\
\midrule
\multirow{2}{*}{broken, LPA} & $x_{\Gamma_\phi}$ & 0.4986 & 0.4986 & 0.4981 & \multirow{2}{*}{$\frac{1}{2}$}\\
& $x_{\gamma_n}$ & 0.5027 & 0.5010 & 0.5024 & \\
\midrule
& $\eta_\phi$ & 0.0438 & 0.0409 & 0.0373 & \\
& $x_{\Gamma_\phi}$ & 0.4563 & 0.4592 & 0.4618 & \\
\rowcolor{gray!25}[\tabcolsep][\tabcolsep]
\cellcolor{white} & $x_{\Gamma_\phi}+\eta_\phi$ & 0.5001 & 0.5001 & 0.4991 & \\
\rowcolor{gray!25}[\tabcolsep][\tabcolsep]
\cellcolor{white}\multirow{-4}{*}{broken, LPA$'$} & $x_{\gamma_n}$ & 0.5022 & 0.4999 & 0.5013 & \multirow{-2}{*}{$\frac{1}{2}$}\\
\bottomrule
\end{tabular}
\end{table*}
%%%%%%%%%%%%%%%%%%%%%%%%%%%%%%%%%%%%%%%%%

Our results in the symmetric phase can thus be regarded as a consistency check of the present approach at $\sigma_0=0$. We now turn to the broken phase, which is the main focus of this work. For $\sigma_0\neq0$, two new features arise. First, the background field mixes the pions $\pi_i$ with the axial-vector charges $n_{0i}$, which gives rise to the off-diagonal propagators discussed in \sec{sec:flow}. Second, the three-point vertices derived from the effective potential no longer vanish. Consequently, the diagrams in the flow of $\Gamma_{\phi,k}$ can be divided into three parts: those involving only the mode-coupling vertices arising from the Poisson brackets, i.e., the first line of the diagrammatic flow equation in \Fig{fig:Gam2-phiqphic-equ}; those involving one mode-coupling vertex and one vertex from the effective potential, i.e., the second line; and those involving only vertices from the effective potential, i.e., the last line. Those diagrams in the last line, which involve only vertices from the effective potential, are of the same type as those that drive the purely relaxational dynamics of Model A. Let us first quantify the contributions of the diagrams involving vertices from the effective potential.

In \Fig{fig:xΓϕxγnbreak_LPAfull} we compare the anomalous dimensions obtained with only the mode-coupling vertices Poisson brackets (PB) and with those obtained from all diagrams (full), for $N=2$ in the LPA at $\tau\to0^-$. The vertices from the effective potential modify the flow of $\Gamma_{\phi,k}$ only at intermediate scales, with the largest difference of about $0.04$ in $x_{\Gamma_\phi}$ around $t\approx-4$. The flow of $\gamma_{n,k}$, shown by the dashed lines, is affected only slightly, since it involves only mode-coupling vertices, and the vertices from the effective potential affect it only indirectly through $\Gamma_{\phi,k}$ in the propagators. In the infrared, the two results agree very well, with $x_{\Gamma_\phi}\simeq0.4986$ ($0.4962$) and $x_{\gamma_n}\simeq0.5027$ ($0.5041$) for PB (full). The flows of the kinetic coefficients are thus dominated by the Poisson brackets. This is expected, since the fixed-point values in \Eq{eq:strong_scaling} follow from the non-renormalization of $g$ together with strong scaling, and hence the vertices from the effective potential can only affect the approach to the fixed point. Moreover, in Model A, where only these vertices are present, the dynamic critical exponent deviates from its mean-field value 2 only by an amount of the order of the static anomalous dimension \cite{Chen:2023tqc}. In the following, we therefore take into account only the mode-coupling vertices in the flows of $\Gamma_{\phi,k}$ and $\gamma_{n,k}$.

%%%%%%%%%%%%%%%%%%%%%%%%%%%%%
\begin{figure*}[t]
\includegraphics[width=0.45\textwidth]{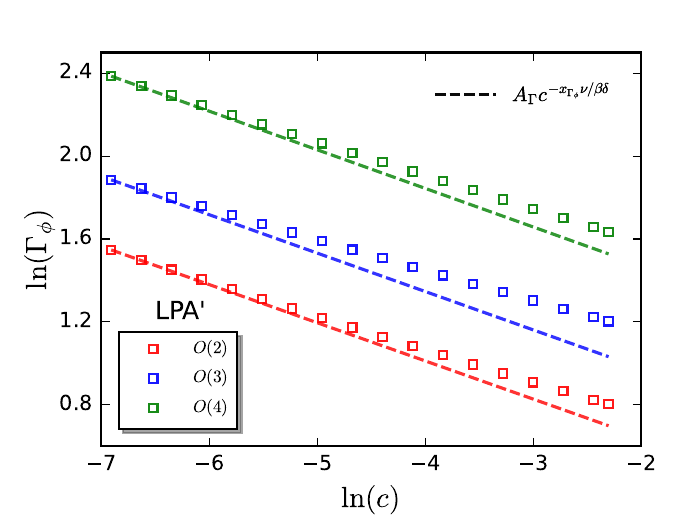}\hspace{0.3cm}
\includegraphics[width=0.45\textwidth]{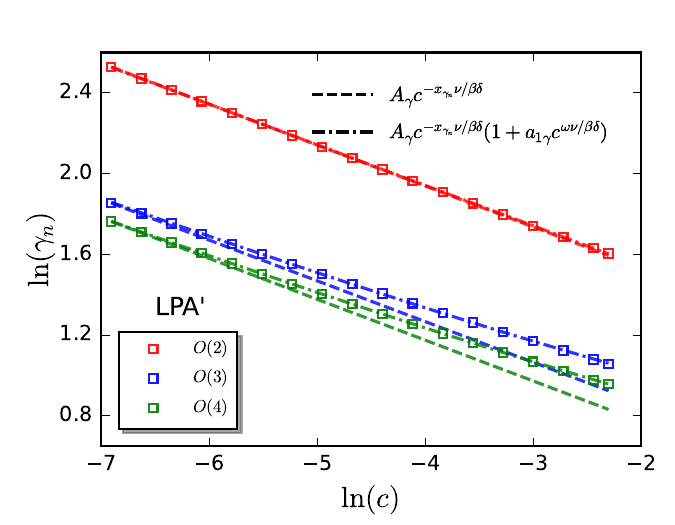}
\caption{Logarithm of the kinetic coefficients $\Gamma_\phi$ (left panel) and $\gamma_n$ (right panel) as functions of $\ln c$ at $T=T_c$ for $N=2$, 3 and 4, obtained in the LPA$'$ (squares). In both panels, the dashed lines denote the leading power laws in \Eq{eq:Gamma_c} with the infrared values of $x_{\Gamma_\phi}$ and $x_{\gamma_n}$ from the right panel of \Fig{fig:xΓϕxγnbreak_LPAN}. For $\Gamma_\phi$, only the leading power law fits are shown, since the correction amplitude $a_{1\Gamma}$ depends strongly on the fit range, cf.~\app{app:corrections}. In the right panel, the dash-dotted lines denote the fits including the leading correction to scaling, cf.~\Eq{eq:Gamma_c_corr}.}\label{fig:Γϕbreak_LPAp_c}
\end{figure*}
%%%%%%%%%%%%%%%%%%%%%%%%%%%%%

Figure~\ref{fig:xΓϕxγnbreak_LPAN} shows the anomalous dimensions as functions of the FRG time $t$ for $N=2$, 3 and 4, as the critical temperature is approached from the broken phase, i.e., for $\tau\to0^-$, obtained in the LPA (left panel) and the LPA$'$ (right panel). In the LPA, both anomalous dimensions approach $1/2$ in the infrared, with $x_{\Gamma_\phi}\simeq0.4986$, $0.4986$, $0.4981$ and $x_{\gamma_n}\simeq0.5027$, $0.5010$, $0.5024$ at $t=-15$, in agreement with \Eq{eq:strong_scaling}. In contrast to the symmetric phase, $x_{\Gamma_\phi}$ approaches its fixed-point value from below and considerably more slowly than $x_{\gamma_n}$. In the LPA$'$, the static anomalous dimension shown in the inset is non-vanishing and reaches $\eta_\phi\simeq0.0438$, $0.0409$ and $0.0373$ in the infrared, cf. right panel of \Fig{fig:rho0_LPA_k}. Accordingly, $x_{\Gamma_\phi}$ is reduced compared with the LPA, with $x_{\Gamma_\phi}\simeq0.4563$, $0.4592$, $0.4618$ at $t=-15$, whereas $x_{\Gamma_\phi}+\eta_\phi\simeq0.5001$, $0.5001$, $0.4991$ and $x_{\gamma_n}\simeq0.5022$, $0.4999$, $0.5013$ agree with $1/2$. This provides a nontrivial check of strong scaling: although $x_{\Gamma_\phi}\neq x_{\gamma_n}$, the order parameter and the charge densities share the same dynamic critical exponent $z_\phi=z_n=3/2$, cf.~\Eq{eq:zphizn}. Furthermore, for $N=3$ and 4, $x_{\Gamma_\phi}$ exhibits a small peak at intermediate RG scales, which is absent for $N=2$. This can be attributed to the vector charges $n_{ij}$ associated with the unbroken generators, which exist only for $N>2$ and contribute to the flow of $\Gamma_{\phi,k}$. In the broken phase, the flows of $\gamma_{n,k}$ in the axial-vector and vector channels can differ in general. Here, $\gamma_{n,k}$ is projected onto the axial-vector channel, and a comparison with the results obtained from the projection onto the vector channel is presented in \app{app:vector_proj}.

The infrared values of the dynamic anomalous dimensions in the symmetric and the broken phase are summarized in Table~\ref{tab:x_IR}. In all cases, $x_{\Gamma_\phi}+\eta_\phi$ and $x_{\gamma_n}$ agree well with the exact value $1/2$, i.e., the order parameter and the charge densities share the same dynamic critical exponent $z_\phi=z_n=3/2$. Hence, the strong scaling relation \Eq{eq:strong_scaling} is satisfied for all $N$, in both phases and in both truncations.

%%%%%%%%%%%%%%%%%%%%%%%%%%%%%
\begin{figure*}[t]
\includegraphics[width=0.45\textwidth]{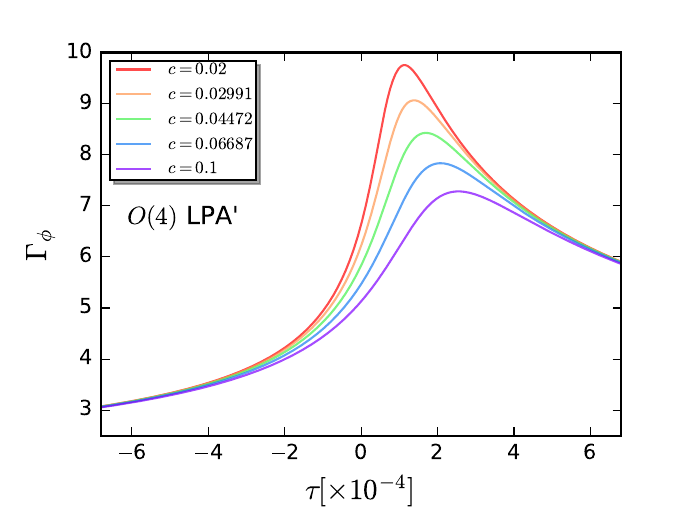}\hspace{0.3cm}
\includegraphics[width=0.45\textwidth]{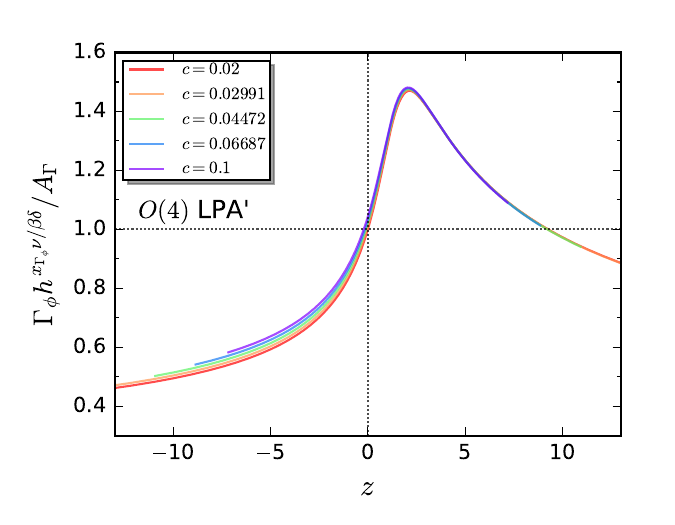}
\caption{Left panel: kinetic coefficient $\Gamma_\phi$ as a function of the reduced temperature $\tau$ for several values of $c$ for $N=4$, obtained in the LPA$'$. Right panel: rescaled kinetic coefficient $\Gamma_\phi h^{x_{\Gamma_\phi}\nu/(\beta\delta)}/A_\Gamma$ as a function of the scaling variable $z$ for the same values of $c$, cf.~\Eq{eq:dyn_scaling}.}\label{fig:Γϕ_O4_LPAp_t}
\end{figure*}
%%%%%%%%%%%%%%%%%%%%%%%%%%%%%
%%%%%%%%%%%%%%%%%%%%%%%%%%%%%
\begin{figure}[t]
\includegraphics[width=0.45\textwidth]{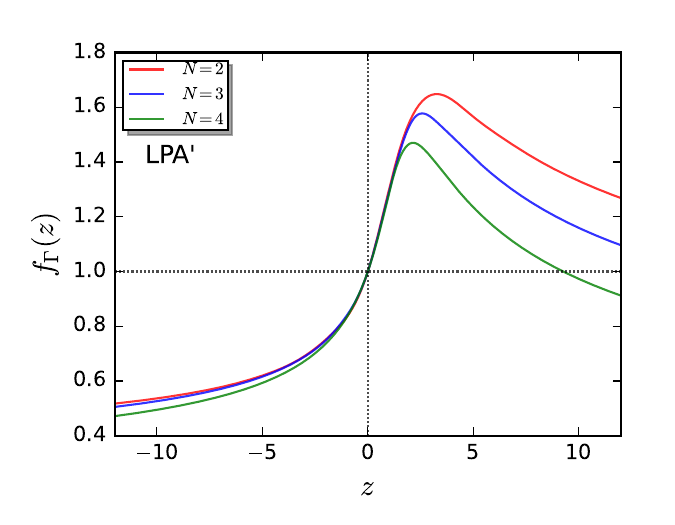}
\caption{Scaling function of the kinetic coefficient $\Gamma_\phi$, $f_\Gamma(z)=\Gamma_\phi h^{x_{\Gamma_\phi}\nu/(\beta\delta)}/A_\Gamma$, as a function of the scaling variable $z$ for $N=2$, 3 and 4, obtained in the LPA$'$. The dotted lines indicate the normalization $f_\Gamma(0)=1$.} \label{fig:Γϕres_LPAp_z}
\end{figure}
%%%%%%%%%%%%%%%%%%%%%%%%%%%%%

%%%%%%%%%%%%%%%%%%%%%%%%%%%%%
\begin{figure*}[t]
\includegraphics[width=0.45\textwidth]{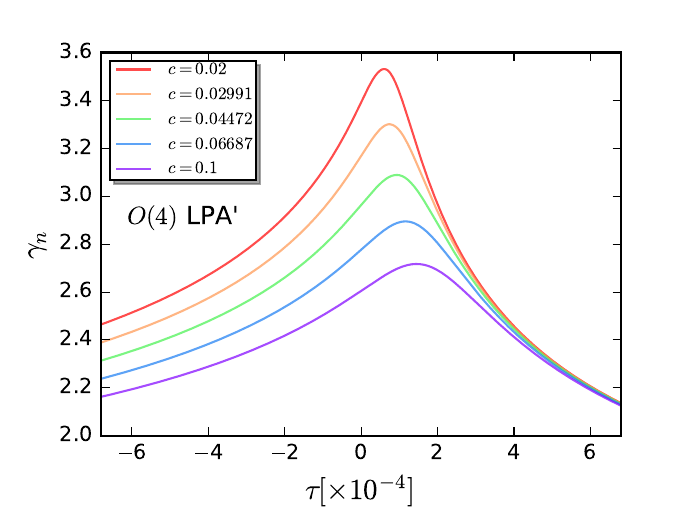}\hspace{0.3cm}
\includegraphics[width=0.45\textwidth]{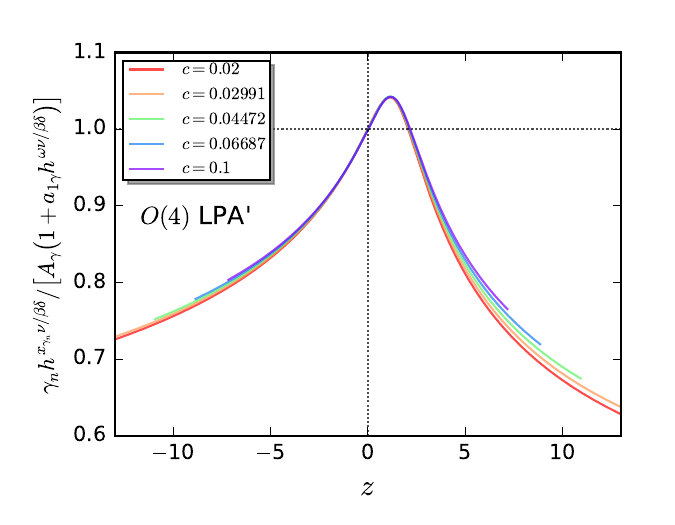}
\caption{Left panel: kinetic coefficient $\gamma_n$ as a function of the reduced temperature $\tau$ for several values of $c$ for $N=4$, obtained in the LPA$'$. Right panel: rescaled kinetic coefficient $\gamma_n h^{x_{\gamma_n}\nu/(\beta\delta)}/[A_\gamma(1+a_{1\gamma}h^{\omega\nu/(\beta\delta)})]$ as a function of the scaling variable $z$ for the same values of $c$, where the leading correction to scaling with exponent $\omega$ is taken into account, cf.~\Eq{eq:fgamma_corr}.}\label{fig:γn_O4_LPAp_t}
\end{figure*}
%%%%%%%%%%%%%%%%%%%%%%%%%%%%%
%%%%%%%%%%%%%%%%%%%%%%%%%%%%%
\begin{figure}[t]
\includegraphics[width=0.45\textwidth]{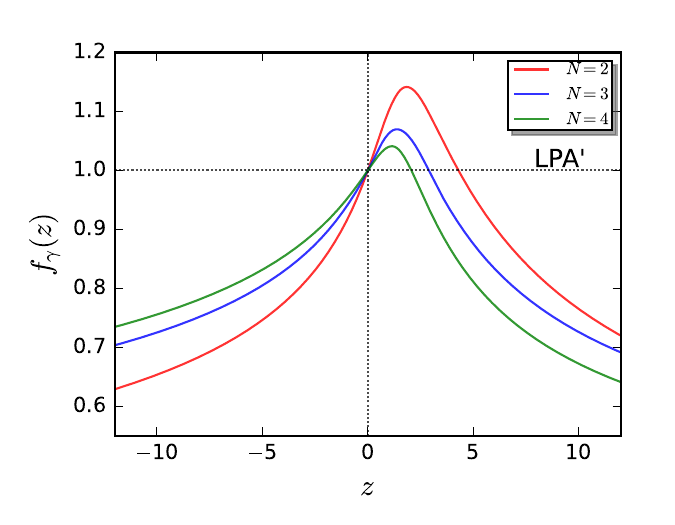}
\caption{Scaling function of the kinetic coefficient $\gamma_n$, $f_\gamma(z)=\gamma_n h^{x_{\gamma_n}\nu/(\beta\delta)}/\big(A_\gamma\big(1+a_{1\gamma}\,h^{\omega\nu/(\beta\delta)}\big)\big)$, as a function of the scaling variable $z$ for $N=2$, 3 and 4, obtained in the LPA$'$. The dotted lines indicate the normalization $f_\gamma(0)=1$.} \label{fig:γnres_LPAp_z}
\end{figure}
%%%%%%%%%%%%%%%%%%%%%%%%%%%%%

We now consider the critical behavior of the kinetic coefficients as functions of the explicit symmetry breaking at $T=T_c$, given by \Eq{eq:Gamma_c}. With \Eq{eq:strong_scaling} and the scaling relations in \Eq{eq:scaling_law}, the corresponding exponents read
\begin{align}
    x_{\Gamma_\phi}\frac{\nu}{\beta\delta}=\frac{4-d-2\eta}{d+2-\eta}\,,\qquad x_{\gamma_n}\frac{\nu}{\beta\delta}=\frac{4-d}{d+2-\eta}\,, \label{eq:c_exponents}
\end{align}
which both reduce to $1/5$ in the LPA, independently of $N$. In the LPA$'$, where $\eta_\phi\neq0$, one obtains $x_{\Gamma_\phi}\nu/(\beta\delta)\simeq0.184$, $0.185$, $0.186$ and $x_{\gamma_n}\nu/(\beta\delta)\simeq0.202$ for $N=2$, 3 and 4. \Fig{fig:Γϕbreak_LPAp_c} shows $\ln\Gamma_\phi$ and $\ln\gamma_n$ as functions of $\ln c$ at $T=T_c$ for $N=2$, 3 and 4 in the LPA$'$, i.e., in the same truncation as the dynamic scaling functions discussed below. Both kinetic coefficients increase as $c$ decreases. The dashed lines denote the leading power laws in \Eq{eq:Gamma_c}, evaluated with the infrared values of $x_{\Gamma_\phi}$ and $x_{\gamma_n}$ from the right panel of
\Fig{fig:xΓϕxγnbreak_LPAN}. Except for $\gamma_n$ at $N=2$, the data deviate from the leading power laws with increasing $c$, i.e., the effective exponents are smaller in magnitude than the asymptotic values. This behavior can be understood from the flows of the dynamic anomalous dimensions in the right panel of \Fig{fig:xΓϕxγnbreak_LPAN}. Apart from $x_{\gamma_n}$ for $N=2$, the anomalous dimensions do not exhibit a sufficiently flat plateau in the infrared, but still increase slowly towards their fixed-point values. Since a finite explicit symmetry breaking cuts off the running of the kinetic coefficients at $k\sim\xi^{-1}$, deviations from the asymptotic scaling behavior set in quickly, and the effective values of the anomalous dimensions are smaller than their fixed-point values.

The slow approach to the fixed point manifests itself in corrections to scaling. Including the leading correction to scaling with the correction-to-scaling exponent $\omega$, which we determine from the eigenvalue of the stability matrix at the fixed point associated with the leading irrelevant direction, the kinetic coefficients read
\begin{align}
    \Gamma_\phi&=A_\Gamma\,c^{-x_{\Gamma_\phi}\nu/(\beta\delta)}\big(1+a_{1\Gamma}\,c^{\omega\nu/(\beta\delta)}\big)\,,\nonumber\\
    \gamma_n&=A_\gamma\,c^{-x_{\gamma_n}\nu/(\beta\delta)}\big(1+a_{1\gamma}\,c^{\omega\nu/(\beta\delta)}\big)\,, \label{eq:Gamma_c_corr}
\end{align}
with non-universal amplitudes $A_{\Gamma,\gamma}$ and $a_{1\Gamma,\gamma}$. The dash-dotted lines in the right panel of \Fig{fig:Γϕbreak_LPAp_c} show fits of the second formula in \Eq{eq:Gamma_c_corr} to the data, in which the exponents $x_{\gamma_n}$ and $\omega$ are fixed and only the amplitudes are adjusted. As shown in the right panel of \Fig{fig:Γϕbreak_LPAp_c}, in the range of $c$ considered here $\gamma_n$ at $T=T_c$ is affected by the leading correction to scaling. (In the special case of $N=2$, already the leading power law agrees with the data.) Including the leading correction to scaling is, however, justified only if the correction amplitudes determined at $T=T_c$ are stable under variations of the fit range. In \app{app:corrections}, we show that the rescaling of $\gamma_n$ with the leading scaling form alone does not remove the $c$ dependence, and that $a_{1\gamma}$ is stable. Since all exponents are fixed, this provides a nontrivial check that the critical behavior of the kinetic coefficients is consistent with the asymptotic exponents in \Eq{eq:c_exponents}, and that the deviations at finite $c$ are accounted for by the leading correction to scaling. In contrast, we find that the coefficient $a_{1\Gamma}$ depends strongly on the fit range, cf.~\app{app:corrections}. Hence in the range of $c$ considered here, the corrections to the scaling of $\Gamma_\phi$ are not well described by \Eq{eq:Gamma_c_corr}, which indicates that further (sub-leading) corrections and/or regular terms are not negligible. As a consequence, we retain only the leading-order form of $\Gamma_{\phi}$ in \Eq{eq:Gamma_c_corr}. A summary of the resulting amplitudes and the values of $\omega$ are provided in Table~\ref{tab:amplitudes_fits}.

%%%%%%%%%%%%%%%%%%%%%%%%%%%%%%%%%%%%%%%%%
\begin{table}[t]
\caption{Amplitudes obtained from next-to-leading-order fits of the kinetic coefficients $\Gamma_\phi$ and $\gamma_n$ as functions of the symmetry breaking term $c$ at the critical point, according to \Eq{eq:Gamma_c_corr}. The leading amplitudes $A_\Gamma$ and $A_\gamma$ multiply the pure power-law behavior, while $a_{1\Gamma}$ and $a_{1\gamma}$ are the amplitudes of the leading correction-to-scaling term, governed by the subleading exponent $\omega$, the second eigenvalue of the stability matrix. Results are shown for $N=2$, 3 and 4.}\label{tab:amplitudes_fits}
\centering
\setlength{\aboverulesep}{0pt}\setlength{\belowrulesep}{0pt}
\renewcommand{\arraystretch}{1.25}
\setlength{\tabcolsep}{5pt}
\begin{tabular}{lcc|cc|c}
\toprule
 & $A_\Gamma$ & $a_{1\Gamma}$ & $A_\gamma$ & $a_{1\gamma}$ & $\omega$\\
\midrule
$O(2)$ & 1.2667 & $-$ %0.3040
& 3.0721 & 0.0272 & 0.7223\\
$O(3)$ & 1.7415 & $-$ %0.5217
& 1.5168 & 0.3926 & 0.7408\\
$O(4)$ & 2.9156 & $-$ %0.3141
& 1.3820 & 0.3754 & 0.7651\\
\bottomrule
\end{tabular}
\end{table}
%%%%%%%%%%%%%%%%%%%%%%%%%%%%%%%%%%%%%%%%%

Analogous to the static quantities discussed in \sec{sec:static_critical}, the kinetic coefficients obey scaling forms in the whole vicinity of the critical point, including the crossover region at finite explicit symmetry breaking. Combining $\Gamma_\phi\sim\xi^{x_{\Gamma_\phi}}$ and $\gamma_n\sim\xi^{x_{\gamma_n}}$ with the scaling form of the correlation length, $\xi=h^{-\nu_c}f_\xi(z)$, one obtains
\begin{align}
    \Gamma_\phi\propto h^{-x_{\Gamma_\phi}\nu/(\beta\delta)}f_\Gamma(z)\,,\quad \gamma_n\propto h^{-x_{\gamma_n}\nu/(\beta\delta)}f_\gamma(z)\,, \label{eq:dyn_scaling}
\end{align}
with dynamic scaling functions $f_\Gamma(z)$ and $f_\gamma(z)$ that are universal up to non-universal normalizations. The results below are obtained in the LPA$'$, and the rescaling is performed with $x_{\Gamma_\phi}$ and $x_{\gamma_n}$ from the right panel of \Fig{fig:xΓϕxγnbreak_LPAN} and the static exponents from Table~\ref{tab:exponents}.

The left panel of \Fig{fig:Γϕ_O4_LPAp_t} shows $\Gamma_\phi$ as a function of the reduced temperature $\tau$ for $N=4$ and the same five values of $c$ as in \sec{sec:static_critical}. It exhibits a pronounced maximum at $\tau>0$ close to $T_c$. With decreasing $c$, the maximum becomes higher and moves towards $\tau=0$, which reflects the divergence of $\Gamma_\phi$ at $T_c$ in the chiral limit. Far away from $T_c$, in contrast, the curves for different $c$ merge on both sides. The right panel shows the rescaled quantity $\Gamma_\phi h^{x_{\Gamma_\phi}\nu/(\beta\delta)}/A_\Gamma$ as a function of scaling variable $z$. The results for all values of $c$ collapse onto a single curve, i.e., the scaling function $f_\Gamma(z)$, which has a maximum at $z\approx2.1$. The collapse is excellent in the symmetric phase, whereas small deviations remain in the broken phase, which decrease with decreasing $c$. They have the same origin as the deviations at $T=T_c$ in \Fig{fig:Γϕbreak_LPAp_c}, namely the slow approach of $x_{\Gamma_\phi}$ to its fixed-point value in the broken phase.

The scaling functions $f_\Gamma(z)$ for $N=2$, 3 and 4 are compared in \Fig{fig:Γϕres_LPAp_z} with normalization condition $f_\Gamma(0)=1$. Their qualitative behavior is the same for all $N$: $f_\Gamma(z)$ increases monotonically in the broken phase, has a maximum in the symmetric phase, and decreases for large $z$ towards the asymptotic behavior $f_\Gamma(z)\propto z^{-x_{\Gamma_\phi}\nu}$, which follows from \Eq{eq:Gamma_tau}.

%%%%%%%%%%%%%%%%%%%%%%%%%%%%%
\begin{figure*}[t]
\includegraphics[width=0.45\textwidth]{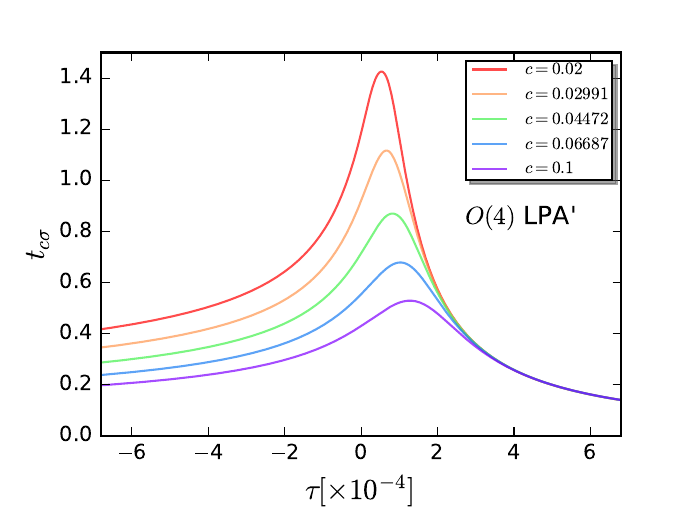}\hspace{0.3cm}
\includegraphics[width=0.45\textwidth]{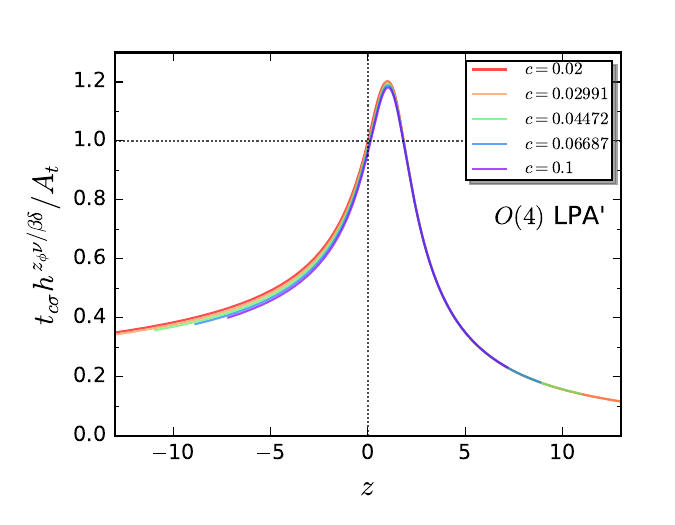}
\caption{Left panel: relaxation time $t_{c\sigma}$ of the $\sigma$ mode as a function of the reduced temperature $\tau$ for several values of $c$ for $N=4$, obtained in the LPA$'$. Right panel: rescaled relaxation time $t_{c\sigma}h^{z_\phi\nu/(\beta\delta)}/A_t$ as a function of the scaling variable $z$ for the same values of $c$, cf.~\Eq{eq:tc_scaling}. The non-universal amplitude $A_t$ is fixed by normalizing the scaling function to unity at $z=0$, as indicated by the dotted lines.}\label{fig:tcσ_O4_LPAp_t}
\end{figure*}
%%%%%%%%%%%%%%%%%%%%%%%%%%%%%
%%%%%%%%%%%%%%%%%%%%%%%%%%%%%
\begin{figure}[t]
\includegraphics[width=0.45\textwidth]{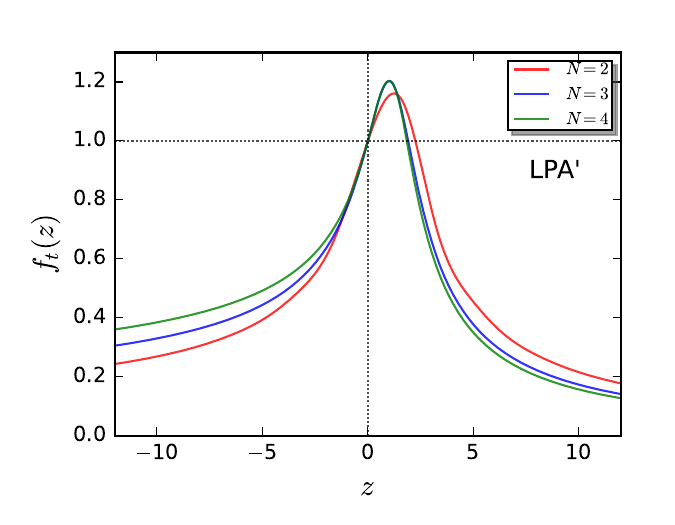}
\caption{Scaling function of the relaxation time of the $\sigma$ mode, $f_t(z)=t_{c\sigma}h^{z_\phi\nu/(\beta\delta)}/A_t$, as a function of the scaling variable $z$ for $N=2$, 3 and 4, obtained in the LPA$'$. The dotted lines indicate the normalization $f_t(0)=1$.} \label{fig:tcσres_LPAp_z}
\end{figure}
%%%%%%%%%%%%%%%%%%%%%%%%%%%%%

The corresponding results for $\gamma_n$ are shown in \Fig{fig:γn_O4_LPAp_t}. Similar to $\Gamma_\phi$, $\gamma_n$ exhibits a maximum close to $T_c$, which is located closer to $\tau=0$ than that of $\Gamma_\phi$. In contrast to $\Gamma_\phi$, however, the curves for different $c$ merge only in the symmetric phase, whereas in the broken phase $\gamma_n$ depends on $c$ over the whole range of $\tau$ displayed. To include the leading corrections in \Eq{eq:Gamma_c_corr} to the re-scaling of $\gamma_{n}$, we define
\begin{align}
f_\gamma(z)=\frac{\gamma_n\,h^{x_{\gamma_n}\nu/(\beta\delta)}}{A_\gamma\big(1+a_{1\gamma}\,h^{\omega\nu/(\beta\delta)}\big)}\,, \label{eq:fgamma_corr}
\end{align}
with the amplitudes $A_\gamma$ and $a_{1\gamma}$ determined at $T=T_c$. For $h\to0$, \Eq{eq:fgamma_corr} reduces to \Eq{eq:dyn_scaling} up to the normalization, which is chosen such that $f_\gamma(0)=1$. With this rescaling, the curves for all values of $c$ in the right panel collapse onto a single curve, with a maximum at $z\approx1.2$. The collapse is excellent in the broken phase and around the maximum, while small deviations remain on the symmetric side for $z\gtrsim3$, which increase with $c$. The scaling functions $f_\gamma(z)$ for $N=2$, 3 and 4 are compared in \Fig{fig:γnres_LPAp_z}. Owing to the normalization $f_\gamma(0)=1$, their shapes can be compared directly. With increasing $N$, the maximum becomes less pronounced and moves towards $z=0$, from $z\approx1.9$ for $N=2$ to $1.4$ and $1.2$ for $N=3$ and 4, respectively.

%%%%%%%%%%%%%%%%%%%%%%%%%%%%%
\begin{figure*}[t]
\includegraphics[width=0.45\textwidth]{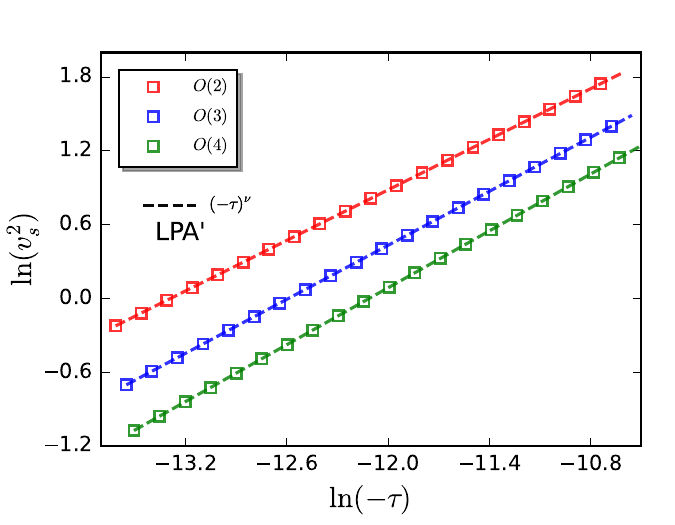}\hspace{0.3cm}
\includegraphics[width=0.45\textwidth]{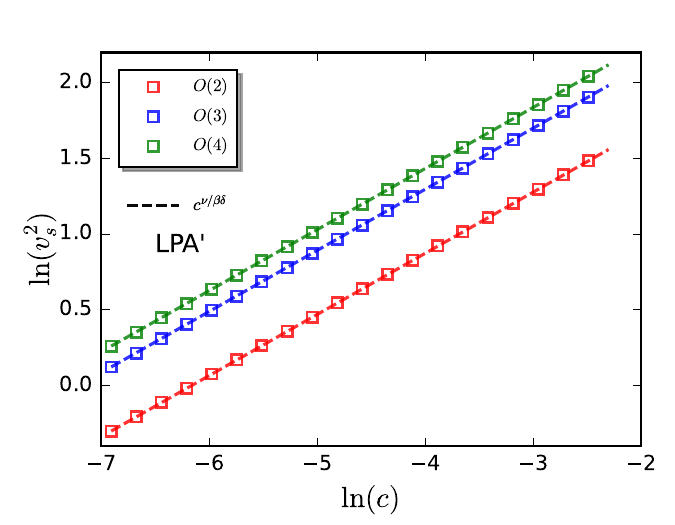}
\caption{Logarithm of the squared pion velocity $v_s^2$ as a function of $\ln(-\tau)$ in the broken phase at $c=0$ (left panel) and as a function of $\ln c$ at $\tau=0$ (right panel) for $N=2$, 3 and 4, obtained in the LPA$'$. The dashed lines denote the power laws in \Eq{eq:vs_scaling}.}\label{fig:velocity}
\end{figure*}
%%%%%%%%%%%%%%%%%%%%%%%%%%%%%

Finally, we consider the relaxation time of the $\sigma$ mode, i.e., the inverse relaxation rate of the order parameter, $t_{c\sigma}=1/(\Gamma_\phi Z_\phi\bar{m}_\sigma^2)$. Here $Z_\phi\bar{m}_\sigma^2$, with the $\sigma$ mass $\bar{m}_\sigma$ defined in \Eq{eq:masses}, is the curvature of the effective potential in the $\sigma$ direction, which equals the inverse longitudinal susceptibility $\chi_L^{-1}$. Since $\sigma$ does not mix with the charge densities at the level of the two-point functions, the $\sigma$ mode is purely relaxational. Moreover, its mass vanishes at the critical point, i.e., $\sigma$ is a critical mode. In the symmetric phase and at $T=T_c$, the correlation length is proportional to the inverse $\sigma$ mass, $\xi\sim\bar{m}_\sigma^{-1}$. Together with $\Gamma_\phi\sim\xi^{x_{\Gamma_\phi}}$ and $Z_\phi\sim\xi^{\eta}$, the relaxation time thus scales as $t_{c\sigma}\sim\xi^{z_\phi}$, and one obtains
\begin{align}
    t_{c\sigma}\propto h^{-z_\phi\nu/(\beta\delta)}f_t(z)\,, \label{eq:tc_scaling}
\end{align}
with $z_\phi=3/2$ according to \Eq{eq:strong_scaling}. At $T=T_c$, the relaxation time diverges as $t_{c\sigma}\sim h^{-z_\phi\nu/(\beta\delta)}$ with $z_\phi\nu/(\beta\delta)=d/(d+2-\eta)\approx0.60$, whereas the purely relaxational dynamics of Model A, with a dynamic critical exponent close to 2, would give $t_{c\sigma}\sim c^{-0.8}$. The mode couplings thus weaken the critical slowing down of the order parameter in Model G.

The left panel of \Fig{fig:tcσ_O4_LPAp_t} shows $t_{c\sigma}$ as a function of $\tau$ for $N=4$ in the LPA$'$. The critical slowing down manifests itself in a sharp maximum close to $T_c$, which grows with decreasing $c$. In the symmetric phase the curves for different $c$ merge, whereas in the broken phase $t_{c\sigma}$ keeps growing with decreasing $c$ at fixed $\tau$. The latter is a consequence of the Goldstone modes, which lead to a divergence of the longitudinal susceptibility in the broken phase, $\chi_L\sim c^{-1/2}$ in $d=3$. The rescaled relaxation time in the right panel collapses onto a single curve with a sharp maximum at $z\approx1.0$. As for $\Gamma_\phi$, the collapse is excellent in the symmetric phase, while small deviations remain in the broken phase.

The scaling functions $f_t(z)$ for $N=2$, 3 and 4 are compared in \Fig{fig:tcσres_LPAp_z}. For all $N$, $f_t(z)$ exhibits a pronounced maximum at small positive $z$, and on the symmetric side it decreases more rapidly with increasing $N$. In the broken phase, $f_t(z)$ decreases only slowly with decreasing $z$, which reflects the growth of the longitudinal susceptibility discussed above.

We now turn to the propagation and damping of the pions, i.e., the pseudo-Goldstone modes, in Model G. A previous study of Model A revealed a novel damping relation of the pions, which is governed by critical fluctuations \cite{Tan:2024fuq}. Since Model A is purely relaxational, the pions are overdamped there. The situation is more complicated in Model G: in the broken phase, the mixing between the pions and the axial-vector charges turns the overdamped Goldstone modes into propagating spin waves. This can be seen from the Langevin equations linearized around the background $\sigma_0$,
\begin{align}
    \partial_t\pi_i&=-\Gamma_\phi Z_\phi\big(-\nabla^2+\bar{m}_\pi^2\big)\pi_i+g\sigma_0Z_n\,n_{0i}+\theta_i\,,\nonumber\\[-0.3ex]
    \partial_t n_{0i}&=\gamma_nZ_n\nabla^2n_{0i}-g\sigma_0Z_\phi\big(-\nabla^2+\bar{m}_\pi^2\big)\pi_i+\nabla\cdot\boldsymbol\zeta_{0i}\,,
\label{eq:linear_Langevin}
\end{align}
Solving the linearized equations yields the dispersion relation
\begin{align}
    \omega_\pm(\boldsymbol p)=&-\tfrac{i}{2}\big[D_\pi(\boldsymbol p^2+\bar{m}_\pi^2)+D_n\boldsymbol p^2\big]\nonumber\\
&\pm\tfrac12\sqrt{4v_s^2(\boldsymbol p^2+\bar{m}_\pi^2)-\big[D_\pi(\boldsymbol p^2+\bar{m}_\pi^2)-D_n\boldsymbol p^2\big]^2}\,, \label{eq:dispersion_relation}
\end{align}
where $D_\pi=\Gamma_\phi Z_\phi$ and $D_n=\gamma_nZ_n$ are the diffusion coefficients of the pions and the axial-vector charges, respectively, $\bar{m}_\pi$ denotes the pion screening mass, and
\begin{align}
    v_s^2=Z_n g^2\rho_s\,,\qquad \rho_s=Z_\phi\sigma_0^2\,, \label{eq:vs}
\end{align}
is the squared pion velocity with the spin stiffness $\rho_s$ introduced in \sec{sec:static_critical}. The same dispersion relation follows from the poles of the corresponding retarded propagators. The real part of \Eq{eq:dispersion_relation} describes the propagation of the pions, and the imaginary part their damping, which is governed by the kinetic coefficients.

Since $g$ and $Z_n$ are not renormalized, the critical behavior of the pion velocity is entirely determined by that of the spin stiffness, which obeys Josephson's relation $\rho_s\sim\xi^{-(d-2)}$. This implies
\begin{align}
    v_s^2\sim(-\tau)^{(d-2)\nu}\quad(c=0)\,,\qquad v_s^2\sim c^{(d-2)\nu/(\beta\delta)}\quad(\tau=0)\,, \label{eq:vs_scaling}
\end{align}
i.e., $v_s^2\sim(-\tau)^{\nu}$ and $v_s^2\sim c^{\nu/(\beta\delta)}$ in $d=3$. Note that $v_s\sim\xi^{-(d-2)/2}$ is consistent with dynamic scaling: the frequency of spin waves with momenta $p\sim\xi^{-1}$, $\omega\sim v_s\,\xi^{-1}\sim\xi^{-d/2}$, scales with the same dynamic critical exponent $d/2$ as the relaxation of the order parameter and the diffusion of the charge densities. Figure~\ref{fig:velocity} shows $\ln v_s^2$ as a function of $\ln(-\tau)$ in the broken phase at $c=0$ (left panel) and as a function of $\ln c$ at $\tau=0$ (right panel) for $N=2$, 3 and 4, obtained in the LPA$'$. In both cases, the double-logarithmic plots exhibit a linear behavior over the whole range. The slopes of linear fits, $0.6848$, $0.7315$, $0.7709$ (left) and $0.4038$, $0.4036$, $0.4034$ (right), agree with the exponents $\nu$ and $\nu/(\beta\delta)$ obtained in \sec{sec:static_critical}, and the numerical results are well described by the power laws in \Eq{eq:vs_scaling}, shown as dashed lines. Since $v_s^2$ is determined by static quantities alone, this agreement provides a consistency check of the static results. It is also in accordance with the predictions of Refs.~\cite{Son:2001ff,Son:2002ci}.

According to \Eq{eq:dispersion_relation}, the dispersion relation of the pions in the broken phase has both a real and an imaginary part as long as the argument of the square root is positive, i.e., the pions are propagating, damped modes. Near the critical point, the dispersion relation can be expressed in terms of the ratio $R$ introduced in Ref.~\cite{Tan:2024fuq}, whose value determines whether the pions propagate. In the symmetric phase, where the mixing with the axial-vector charges vanishes, the pions are overdamped. We defer such a more detailed investigation of the propagation and damping of the pions in the whole $(c,T)$ phase diagram to future work.
%%%%%%%%%%%%%%%%%%%%%%%%%%%%%%%%%%%%%%%%%%%%%%%%%%%%%%%%%%%%%%%%%%%%%%%%%%%%%%%%%%%%%%%%%%%%%%%%%%%%%%%%%%%%%%%%%%%%%%%
\section{Summary and outlook}
\label{sec:summary}
In this work we have employed the real-time FRG to study the critical dynamics of $O(N)$ Model G, in which an $N$-component non-conserved order parameter is coupled reversibly to the $N(N-1)/2$ conserved charge densities. For $N=4$, Model G is expected to describe the dynamics of the chiral phase transition in two-flavor QCD \cite{Rajagopal:1992qz}. Previous studies of Model G within the real-time FRG approach were restricted to the symmetric phase in the chiral limit \cite{Roth:2024rbi,Roth:2024hcu}. Here we have investigated not only the symmetric phase, but also the broken phase and the crossover region at finite explicit symmetry breaking $c$, for $N=2$, 3 and 4 in both the LPA and the LPA$'$ truncations. In the broken phase, the reversible mode couplings mix the pions with the axial-vector charges with a strength proportional to $g\sigma_0$, which gives rise to off-diagonal propagators and to additional contributions to the flows of the kinetic coefficients. Moreover, the three-point vertices derived from the effective potential, which are proportional to $\sigma_0$, no longer vanish and contribute to the flow of $\Gamma_{\phi,k}$.

In the static sector, we assume that the flow of the effective potential is that of the $d$-dimensional Euclidean $O(N)$ model, i.e.,~independent of the kinetic coefficients $\Gamma_{\phi,k}$, $\gamma_{n,k}$ and the reversible mode coupling $g$. (In the symmetry-preserving approach of Refs.~\cite{Roth:2024rbi,Roth:2024hcu}, this would be a consequence of the exact symmetry of thermal equilibrium.) The resulting static critical exponents $\beta$, $\delta$ and $\eta_\phi$ are consistent with previous FRG results in the same or comparable truncations. In the crossover region at finite $c$, we have furthermore extracted the universal scaling functions $f_G(z)$ and $f_Z(z)$ of the magnetic equation of state and of the wave function renormalization, respectively, by rescaling the order parameter and $Z_\phi$ according to their scaling forms.

In the dynamic sector, we assume that the reversible mode coupling $g$ is not renormalized. (In the symmetry-preserving approach of Refs.~\cite{Roth:2024rbi,Roth:2024hcu}, this would be a consequence of an extended temporal gauge symmetry which is related to the Poisson-bracket structure of the ideal part in the equations of motion.) Together with strong scaling, this fixes the dynamic anomalous dimensions exactly, $x_{\Gamma_\phi}+\eta_\phi=x_{\gamma_n}=2-d/2$, such that the order parameter and the charge densities relax with the same dynamic critical exponent $z_\phi=z_n=d/2$. Our numerical results confirm this relation in all cases considered. For $N=2$, 3 and 4, the infrared values of $x_{\Gamma_\phi}+\eta_\phi$ and $x_{\gamma_n}$ agree with $1/2$ within $1\%$ in the symmetric phase, where the flows of the kinetic coefficients are driven by the mode couplings alone, and in the broken phase, where the mixing between pions and axial-vector charges contributes in addition, in both LPA and LPA$'$ approximation. In particular, although $x_{\Gamma_\phi}$ and $x_{\gamma_n}$ differ from each other in the LPA$'$, the order parameter and the charge densities still share the same dynamic critical exponent $z_\phi=z_n=3/2$. For $N=2$ in the LPA we have furthermore shown that the vertex derived from the effective potential, which drives the purely relaxational dynamics of Model A, modifies the flow of $\Gamma_{\phi,k}$ only at intermediate scales and leaves its infrared behavior essentially unchanged. The critical dynamics in the broken phase is thus dominated by the Poisson bracket mode couplings, which justifies restricting the flows to the mode-coupling vertices. In the symmetric phase, we have furthermore studied how the approach to the strong-scaling fixed point depends on $N$, for $N$ up to 100. While the flow of $x_{\Gamma_\phi}$ changes only little with $N$, the growth of $x_{\gamma_n}$ is shifted to increasingly smaller scales, so that over a wide range of scales the order parameter already relaxes with $z_\phi\simeq3/2$, whereas the charge densities still diffuse almost normally. For large $N$, the scale at which $x_{\gamma_n}$ reaches half of its fixed-point value decreases as $N^{-2}$, and strong scaling sets in only far in the infrared.

The kinetic coefficients diverge at the critical point as $\Gamma_\phi\sim\xi^{x_{\Gamma_\phi}}$ and $\gamma_n\sim\xi^{x_{\gamma_n}}$. In the symmetric phase in the chiral limit, the corresponding power laws in the reduced temperature describe our results up to corrections to scaling of several percent. At $T=T_c$, strong scaling implies $\Gamma_\phi\sim c^{-x_{\Gamma_\phi}\nu/(\beta\delta)}$ and $\gamma_n\sim c^{-x_{\gamma_n}\nu/(\beta\delta)}$, with exponents that reduce to the $N$-independent value $1/5$ in the LPA, whereas $0.184 \lesssim x_{\Gamma_\phi}\nu/(\beta\delta) \lesssim 0.186$ and $x_{\gamma_n}\nu/(\beta\delta)\simeq0.202$ for $2 \leq N \leq 4$ in the LPA$'$, in which we have studied this behavior. Except for $\gamma_n$ at $N=2$, our results deviate from these leading power laws with increasing $c$, since in the broken phase the dynamic anomalous dimensions approach their fixed-point values from below and only slowly. These deviations are accounted for by the leading correction to scaling, governed by the exponent $\omega$ obtained from the stability matrix at the fixed point: fits in which all exponents are fixed and only the amplitudes are adjusted describe our results over the whole range of $c$. In the whole vicinity of the critical point, including the crossover region, the kinetic coefficients obey dynamic scaling forms, and we have determined the scaling functions $f_\Gamma(z)$ and $f_\gamma(z)$ for $N=2$, 3 and 4 in the LPA$'$. Both exhibit a maximum on the symmetric side close to $T_c$, which for $f_\gamma(z)$ becomes less pronounced and moves towards $z=0$ with increasing $N$. For $\Gamma_\phi$, the leading scaling form already yields an excellent data collapse in the symmetric phase, with small residual deviations in the broken phase, which have the same origin as the deviations from the leading power law at $T=T_c$. For $\gamma_n$, we have included the leading correction to scaling in the rescaling, with the amplitudes determined at $T=T_c$. The collapse is then excellent in the broken phase and around the maximum, and small deviations remain only on the symmetric side at larger $z$. We have also computed the relaxation time $t_{c\sigma}$ of the $\sigma$ mode, which does not mix with the charge densities and is therefore purely relaxational. Its scaling function $f_t(z)$ exhibits a pronounced maximum at small positive $z$, and at $T=T_c$ the relaxation time diverges as $t_{c\sigma}\sim c^{-z_\phi\nu/(\beta\delta)}$ with $z_\phi\nu/(\beta\delta)=d/(d+2-\eta)\approx0.60$, compared with $\approx0.8$ for the purely relaxational dynamics of Model A. The reversible mode couplings thus weaken the critical slowing down of the order parameter.

Finally, we have investigated the propagation and damping of the pions, i.e., of the (pseudo-)Goldstone modes. In the purely relaxational Model A, the pion dispersion relation is purely imaginary. The pions are thus overdamped, and their damping rate obeys a scaling relation governed by critical fluctuations \cite{Tan:2024fuq}. In Model G, in contrast, the reversible coupling to the axial-vector charges in the broken phase turns the overdamped Goldstone modes into propagating spin waves. Their dispersion relation, obtained from the linearized Langevin equations, is determined by the spin-wave velocity $v_s$, which controls the propagation, and by the diffusivities $D_\pi=\Gamma_\phi Z_\phi$ and $D_n=\gamma_nZ_n$, which control the damping. Since $v_s^2=Z_ng^2\rho_s$ and neither $g$ nor $Z_n$ is renormalized, the critical behavior of $v_s$ follows entirely from that of the spin stiffness $\rho_s=Z_\phi\sigma_0^2$. We have confirmed numerically that $v_s^2\sim(-\tau)^{\nu}$ at $c=0$ and $v_s^2\sim c^{\nu/(\beta\delta)}$ at $T=T_c$, i.e., $v_s\sim\xi^{-(d-2)/2}$, in agreement with the predictions of Refs. \cite{Son:2001ff,Son:2002ci}. Near the critical point, whether the pions propagate depends on the ratio $R$ introduced in Ref. \cite{Tan:2024fuq}, whereas in the symmetric phase, where the mixing with the axial-vector charges vanishes, the pions remain overdamped.

The present study can be extended in several directions. Within our truncation, the kinetic coefficients are scale-dependent constants extracted from the two-point functions at vanishing external frequency and momentum. This suffices to determine the dynamic critical exponents and the critical behavior of $\Gamma_\phi$ and $\gamma_n$, but not the full frequency and momentum dependence of the dynamic correlation functions. A natural next step is therefore to include the momentum and frequency dependence of the kinetic coefficients, $\Gamma_{\phi,k}(\omega,\boldsymbol p)$ and $\gamma_{n,k}(\omega,\boldsymbol p)$. Such an extension would give access to the spectral functions of the order parameter and of the charge densities in the broken phase and in the crossover region. There, the mixing between pions and axial-vector charges produces spectral peaks whose positions and widths are set by the pion velocity, the screening mass and the diffusivities. It would also allow us to follow the pion dispersion relation from the hydrodynamic regime $p\xi\ll1$, described by the effective theory of Son and Stephanov \cite{Son:2001ff,Son:2002ci}, into the critical regime $p\xi\gtrsim1$. Moreover, as long as the static flow is decoupled from the dynamics, as in the present approximation, the static sector can be improved in the same way as in the Euclidean case by going to higher orders of the derivative expansion. This is expected to bring the static critical exponents closer to the high-precision values \cite{Balog:2019rrg,DePolsi:2020pjk}.

Our results also provide a starting point for connecting the universal critical dynamics of $O(4)$ Model G with the phenomenology of soft pions in relativistic heavy-ion collisions, where measured pion spectra show an excess at transverse momenta $p_T\lesssim0.5$\,GeV over state-of-the-art hydrodynamic calculations \cite{Devetak:2019lsk,Lu:2024shm}. It has been suggested that this excess originates from the critical dynamics near the $O(4)$ chiral transition. Two mechanisms have been proposed: the modified dispersion relation of soft pions in the crossover region \cite{Grossi:2021gqi,Florio:2023kmy}, and a non-equilibrium enhancement of long-wavelength Goldstone modes when the system is quenched into the broken phase \cite{Florio:2025zqv,Florio:2025lvu}. In both scenarios, the essential input is given by the pion velocity and screening mass, the diffusivities $D_\pi$ and $D_n$, and the relaxation time of the order parameter. These are precisely the quantities whose critical behavior, including the scaling functions at finite explicit symmetry breaking, we have studied here within the present framework. In a forthcoming work, we plan to study pion propagation and damping across the entire phase diagram in detail. In particular, we expect the ratio $R$ to interpolate between the overdamped regime in the symmetric phase and the regime of propagating Goldstone modes deep in the broken phase. In addition, since the FRG flow is not restricted to the critical scaling regime, the same framework can be applied at physical quark masses, where the extent of the $O(4)$ scaling region is still under debate \cite{Braun:2023qak}. Such studies may help to establish soft pions as a probe of the chiral phase transition in heavy-ion collisions.
%%%%%%%%%%%%%%%%%%%%%%%%%%%%%%%%%%%%%%%%%%%%%%%%%%%%%%%%%%%

\begin{acknowledgments}
We thank Wei-jie Fu, Jonas Hirsch, Wei-jia Li, Ugo Mire, Patrick Niekamp, Jan M. Pawlowski, S\"oren Schlichting, Yang-yang Tan, and Yunxin Ye for insightful discussions. Yong-rui Chen especially thanks Wei-jie Fu, Wei-jia Li, and Yang-yang Tan for their collaboration on related earlier work, and Wei-jie Fu and Wei-jia Li for stimulating discussions during the CEP-EFT workshop 2026 in Wuhan. This work was supported by the Deutsche Forschungsgemeinschaft (DFG, German Research Foundation) through the CRC-TR~211 `Strong-interaction matter under extreme conditions' -- project number 315477589 -- TRR 211. Y.R. Chen is supported by Alexander v. Humboldt Foundation through Humboldt Research Fellowship for postdocs.
\end{acknowledgments}

\section*{Data Availability}
The data that support the findings of this article are not publicly available. The data are available from the authors upon reasonable request.

\section*{Use of AI tools}
Claude Opus 5 and Claude Opus 5.5 (Anthropic) were used to assist with language editing and  polishing the manuscript and with writing the scripts used to plot the numerical data. The authors directed and revised all AI-assisted text and code, verified the figures against the underlying numerical results, and take full responsibility for the content of this article.
%%%%%%%%%%%%%%%%%%%%%%%%%%%%%%%%%%%%%%%%%%%%%%%%%%%%%%%%%%%%%%%%%%%%%%%%%%%%%%%%%%%%%%%%%%%%%%%%%%%%%%%%%%%%%%%%%%%%%%%%%

\appendix

%%%%%%%%%%%%%%%%%%%%%%%%%%%%%%%%%%%%%%%%%%%%%%%%%%%%%%%%%%%%%%%%%%%%%%%%%%%%%%%%%%%%%%%%%%%%%%%%%%%%%%%%%%%%%%%%%%%%%%%
\section{Propagators, vertices and projectors}
\label{app:Prop}

In this appendix we collect the two-point functions, the three-point vertices and the projection operators that enter the flow equations of the effective potential and of the kinetic coefficients, and present the diagrams of the flow equations of the two-point functions with explicitly specified propagator types. The two-point functions and vertices follow from functional derivatives of the effective action in \Eq{eq:action} with respect to the physical fields $\Phi=(\phi,n)$ and the response fields $\tilde\Phi=(\tilde\phi,\tilde n)$, taken on a constant background $\phi_a$ with $\rho=\frac{1}{2}\phi_a\phi_a$ and evaluated at the solution of the EoM, $\phi_a=\sigma_0\,\delta_{a0}$ and $n_{ab}=\tilde\phi_a=\tilde n_{ab}=0$. Derivatives with respect to the antisymmetric fields $n_{ab}$ and $\tilde n_{ab}$ are taken with respect to their independent components with $a<b$, i.e., $\delta n_{ab}/\delta n_{cd}=\delta_{ac}\delta_{bd}-\delta_{ad}\delta_{bc}$. The $\delta$-function of frequency and momentum conservation is suppressed throughout.

Since the form of the effective action in \Eq{eq:action} contains at least one response field, the two-point functions with two physical fields vanish, $\Gamma^{(2)}_{\Phi\Phi,k}=0$. The retarded two-point functions, $\Gamma^{(2)}_{\tilde\Phi_i\Phi_j,k}(p)\equiv\delta^2\Gamma_k/\delta\tilde\Phi_i(-p)\,\delta\Phi_j(p)$ with $p=(\omega,\boldsymbol p)$, read
\begin{widetext}
\begin{align}
  \Gamma^{(2)}_{\tilde\phi_a\phi_b,k}(\omega,\boldsymbol p)&=\Big(i\omega-\Gamma_{\phi,k}\big[Z_{\phi,k}\boldsymbol p^2+U_k'(\rho)\big]\Big)\delta_{ab}-\Gamma_{\phi,k}U_k''(\rho)\,\phi_a\phi_b\,,\nonumber\\[1ex]
  \Gamma^{(2)}_{\tilde\phi_a n_{bc},k}(\omega,\boldsymbol p)&=g\,Z_{n,k}\big(\delta_{ac}\phi_b-\delta_{ab}\phi_c\big)\,,\nonumber\\[1ex]
  \Gamma^{(2)}_{\tilde n_{ab}\phi_c,k}(\omega,\boldsymbol p)&=g\big[Z_{\phi,k}\boldsymbol p^2+U_k'(\rho)\big]\big(\delta_{ac}\phi_b-\delta_{bc}\phi_a\big)\,,\nonumber\\[1ex]
  \Gamma^{(2)}_{\tilde n_{ab}n_{cd},k}(\omega,\boldsymbol p)&=\big(i\omega-Z_{n,k}\gamma_{n,k}\boldsymbol p^2\big)\big(\delta_{ac}\delta_{bd}-\delta_{ad}\delta_{bc}\big)\,.\label{eq:Gamm2qc}
\end{align}
\end{widetext}
The advanced two-point functions follow from complex conjugation, $\Gamma^{(2)}_{\Phi_j\tilde\Phi_i,k}(\omega,\boldsymbol p)=\big[\Gamma^{(2)}_{\tilde\Phi_i\Phi_j,k}(\omega,\boldsymbol p)\big]^*$. The Keldysh components, i.e., the second derivatives with respect to two response fields, stem from the noise terms in \Eq{eq:action},
\begin{align}
  \Gamma^{(2)}_{\tilde\phi_a\tilde\phi_b,k}(\omega,\boldsymbol p)&=2iT\,\Gamma_{\phi,k}\,\delta_{ab}\,,\nonumber\\[1ex]
  \Gamma^{(2)}_{\tilde\phi_a\tilde n_{bc},k}(\omega,\boldsymbol p)&=\Gamma^{(2)}_{\tilde n_{bc}\tilde\phi_a,k}(\omega,\boldsymbol p)=0\,,\nonumber\\
  \Gamma^{(2)}_{\tilde n_{ab}\tilde n_{cd},k}(\omega,\boldsymbol p)&=2iT\,\gamma_{n,k}\,\boldsymbol p^2\big(\delta_{ac}\delta_{bd}-\delta_{ad}\delta_{bc}\big)\,.\nonumber\\[1ex]
  \label{eq:Gamm2qq}
\end{align}
They are diagonal in the $(\phi,n)$ field space, i.e., the noises of the order parameter and of the charge densities are uncorrelated. Moreover, they are independent of the background field, and their coefficients are tied to the kinetic coefficients by the FDR. Since all other terms in \Eq{eq:action} are linear in the response fields, there are no vertices with more than one response field.

The diagonal elements of \Eq{eq:Gamm2qc} describe the relaxation of the order parameter and the diffusion of the charge densities. The off-diagonal elements in \Eq{eq:Gamm2qc} stem from the Poisson brackets in \Eq{eq:action} and are proportional to the background field. $\Gamma^{(2)}_{\tilde\phi n,k}$ contains the inverse static susceptibility $Z_{n,k}$ of the charge densities, and $\Gamma^{(2)}_{\tilde n\phi,k}$ the inverse static propagator $Z_{\phi,k}\boldsymbol p^2+U'_k$ of the transverse fluctuations of the order parameter. The term $\propto U'_k$ in the latter originates from the explicit symmetry breaking $-c\sigma$ in $F_k$, which we have expressed through the EoM, $U'_k(\rho)\,\sigma_0=c$. It is absent in the chiral limit and reflects that the axial-vector charges are only partially conserved for $c\neq0$. At the solution of the EoM, the only non-vanishing off-diagonal elements are
\begin{align}
  \Gamma^{(2)}_{\tilde\phi_i n_{0j},k}&=g\,Z_{n,k}\,\sigma_0\,\delta_{ij}\,,\nonumber\\[1ex]
  \Gamma^{(2)}_{\tilde n_{0i}\phi_j,k}&=-g\,\sigma_0\,Z_{\phi,k}\big(\boldsymbol p^2+\bar m^2_{\pi,k}\big)\delta_{ij}\,,\label{eq:Gamm2mix}
\end{align}
with $i,j=1,\dots,N-1$. Hence the pions $\pi_i$ mix only with the axial-vector charges $n_{0i}$, with a strength proportional to $g\sigma_0$, whereas the $\sigma$ mode and the vector charges $n_{ij}$ remain unmixed. The zeros of the determinant of \Eq{eq:Gamm2qc} in the $(\pi_i,n_{0i})$ subspace reproduce the dispersion relation in \Eq{eq:dispersion_relation}. In the symmetric phase, $\sigma_0=0$, the off-diagonal elements vanish, $\Gamma^{(2)}_k$ is diagonal in the $(\phi,n)$ field space, and the order parameter and the charge densities relax and diffuse independently of each other. 

In the symmetry-preserving formulation of the real-time FRG for models with reversible mode couplings, developed in Refs.~\cite{Roth:2024rbi,Roth:2024hcu}, the regulator is introduced at the level of the free energy, $F_k\to F_k+\Delta F_k$, with
\begin{align}
\Delta F_k=\frac12\int_{\bm p}\phi_a(-\bm{p})\,r_k(\boldsymbol p^2)\,\phi_a(\bm p)\,,    
\end{align}
with $\int_{\bm{p}} = \int d^d p/(2\pi)^d$. No regulator is introduced for the charge densities. Since $F_k$ enters the Langevin equations through $\delta F_k/\delta\phi_a$ both in the dissipative term of the order parameter and in the reversible term of the charge densities, the regulator enters the corresponding two-point functions in \Eq{eq:Gamm2qc} and (\ref{eq:Gamm2mix}): $r_k(\bm p^2)$ is added to the inverse static propagator $Z_{\phi,k}\bm p^2+U_k'$ both in $\Gamma^{(2)}_{\tilde\phi\phi,k}$ and in the mixing element $\Gamma^{(2)}_{\tilde n_{0i}\phi_j,k}$, whereas the charge sector and the noise terms in \Eq{eq:Gamm2qq} remain unaltered. These insertions would correspond to the regulator matrix $R_k$ in \Eq{eq:prop}.

%%%%%%%%%%%%%%%%%%%%%%%%%%%%%
\begin{figure}[t]
\includegraphics[width=0.48\textwidth]{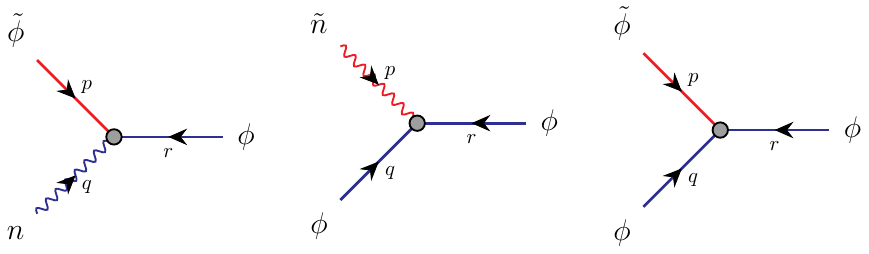}
\caption{Diagrammatic representation of the three-point vertices in \Eq{eq:Gamma3}. As in \Fig{fig:propagators}, straight and wavy lines denote the order parameter and the charge densities, and blue and red lines the physical and the response fields, respectively. All momenta are incoming. The first two vertices stem from the reversible mode couplings, the last one from the effective potential.}\label{fig:model_g_vertices}
\end{figure}
%%%%%%%%%%%%%%%%%%%%%%%%%%%%%

With this choice, the regularized two-point functions describe the linear Langevin dynamics of the fluctuations about the background, driven by the regularized free energy $F_k+\Delta F_k$. Since the noise terms are not affected by the regulator and remain tied to the same kinetic coefficients, the FDR is preserved at the level of the two-point functions, and the stationary distribution of this dynamics remains a Boltzmann distribution. This can be verified explicitly from the frequency integrals of the Keldysh propagators, which yield the equal-time correlation functions. Inverting $\Gamma^{(2)}_k+R_k$ in the $(\pi_i,n_{0i})$ subspace, one finds that the mixed Keldysh propagator is odd in frequency, so that the equal-time correlation between the pions and the axial-vector charges vanishes, whereas the pion and axial-vector-charge correlation functions are given by the temperature times the corresponding regularized static susceptibilities, independently of $\Gamma_{\phi,k}$, $\gamma_{n,k}$ and $g$.

The price for introducing the regulator at the level of the free energy is that, owing to the field-dependent Poisson bracket $\{n_{ab},\phi_c\}$, $\Delta F_k$ enters the reversible term of the charge densities in \Eq{eq:action} as $g\,\tilde n_{ab}\,\phi_b\,\delta\Delta F_k/\delta\phi_a$, which is cubic in the fields. Evaluating $\phi_b$ at the background yields the regulator in the mixing element discussed above, whereas the cubic remainder constitutes a field-dependent regulator and gives rise to an additional three-point vertex,
\begin{align}
  \Delta\Gamma^{(3)}_{\tilde n_{ab}\phi_c\phi_d,k}(p,q,r)
  &=g\,\big[r_k(\bm r^2)-r_k(\bm q^2)\big]\nonumber\\
  &\quad\times\big(\delta_{ad}\delta_{bc}-\delta_{ac}\delta_{bd}\big)\,.
  \label{eq:DeltaGamma3}
\end{align}
with the incoming momenta $p$, $q$ and $r$ of the $\tilde n_{ab}$, $\phi_c$ and $\phi_d$ legs. In contrast, $\Delta F_k$ enters the dissipative term of the order parameter only linearly and does not enter the reversible term of the order parameter, so that the vertices with a response field $\tilde\phi$, and hence the flow of the effective potential, \Eq{eq:flowU}, are not affected. The correction (\ref{eq:DeltaGamma3}) does, however, contribute to the flows of the kinetic coefficients: it modifies the mode-coupling vertex and generates additional diagrams in which $\tilde\partial_t$ acts on the regulator inside this vertex. Moreover, for a regulator cubic in the fields, the flow equation (\ref{eq:wetterichequ}) is no longer one-loop exact but acquires an additional two-loop term. These contributions are beyond the present truncation. We therefore keep the regulator only to second order in the fluctuations, that is, only in the two-point functions as described above, and neglect its contributions to the three-point vertices. The explicit expressions for the three-point vertices, which thus contain no regulator contributions, are given in the following.

%%%%%%%%%%%%%%%%%%%%%%%%%%%%%
\begin{figure*}[t]
\includegraphics[width=\textwidth]{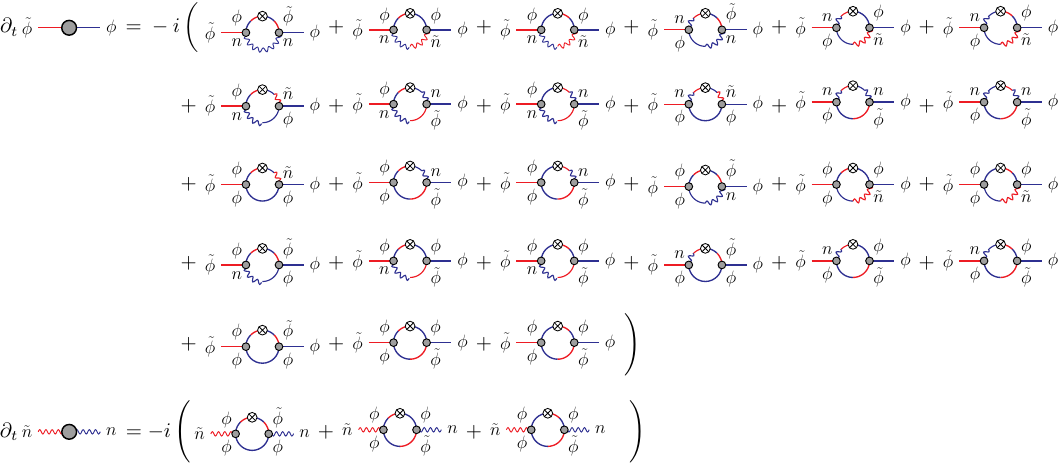}
\caption{Diagrammatic representation of the flow equations for the two-point functions $\Gamma^{(2)}_{\tilde\phi\phi,k}$ and $\Gamma^{(2)}_{\tilde n n,k}$ with explicitly specified propagator types. Crossed circles denote the insertion of $\partial_t R_k$ and gray dots the three-point vertices in \Fig{fig:model_g_vertices}. Each group of three consecutive diagrams corresponds to one diagram with summed propagators in \Fig{fig:Gam2-phiqphic-equ}. In the flow of $\Gamma^{(2)}_{\tilde\phi\phi,k}$, both vertices of the diagrams in the first two lines come from the reversible mode couplings. The diagrams in the third and fourth lines contain one mode-coupling vertex and one vertex from the effective potential. Both vertices of the three diagrams in the last line come from the effective potential, as in Model A. In the symmetric phase ($\sigma_0=0$), only the first three diagrams in the first line, with one $\phi$ line and one $n$ line in the loop, contribute. All other diagrams arise only in the broken phase. The three diagrams for $\Gamma^{(2)}_{\tilde n n,k}$ contain only $\phi$ propagators and are present in both phases.}\label{fig:Gam2-phiqphic-full}
\end{figure*}
%%%%%%%%%%%%%%%%%%%%%%%%%%%%%

Three types of three-point vertices enter the flow equations, see \Fig{fig:model_g_vertices}. With the incoming momenta $p$, $q$ and $r$, $p+q+r=0$, they read
\begin{widetext}
\begin{align}
  \Gamma^{(3)}_{\tilde\phi_a n_{bc}\phi_d,k}(p,q,r)&=g\,Z_{n,k}\big(\delta_{ac}\delta_{bd}-\delta_{ab}\delta_{cd}\big)\,,\nonumber\\[1ex]
  \Gamma^{(3)}_{\tilde n_{ab}\phi_c\phi_d,k}(p,q,r)&=g\,Z_{\phi,k}\big(\boldsymbol r^2-\boldsymbol q^2\big)\big(\delta_{ad}\delta_{bc}-\delta_{ac}\delta_{bd}\big)\,,\nonumber\\[1ex]
  \Gamma^{(3)}_{\tilde\phi_a\phi_b\phi_c,k}(p,q,r)&=-\Gamma_{\phi,k}\Big[U_k''(\rho)\big(\delta_{ab}\phi_c+\delta_{bc}\phi_a+\delta_{ca}\phi_b\big)+U_k^{(3)}(\rho)\,\phi_a\phi_b\phi_c\Big]\,.\label{eq:Gamma3}
\end{align}
\end{widetext}
The first two vertices originate from the Poisson bracket $\{\phi_a,n_{bc}\}$ in the equations of motion of the order parameter and of the charge densities, respectively, i.e., from the reversible mode couplings. They are proportional to the coupling $g$ and independent of the background field, and thus contribute in both phases. The third vertex describes the self-interaction of the order parameter derived from the effective potential. It is proportional to the background field and hence contributes only in the broken phase.

We do not take into account the Poisson bracket between the charge densities, $\{n_{ab},n_{cd}\}$, since the resulting mode coupling among the charge densities is RG irrelevant. Hence there are no vertices among the charge densities, and an external charge leg couples only to the order parameter.

Moreover, four-point vertices do not contribute to the flows in the present truncation. Since $Z_{\phi,k}$ and $Z_{n,k}$ are field independent and the $O(N)$-invariant potential drops out of the reversible term in the equation of motion of the charge densities, the mode-coupling terms in \Eq{eq:action} are at most cubic in the fields. Four-point vertices thus arise only from the effective potential and do not depend on frequency and momentum. They enter the flows of the two-point functions only via tadpole diagrams, which are independent of the external frequency and momentum and therefore drop out of the projections in \Eq{eq:dtkinetic}. For this reason, the four-point vertices are not considered here.

With the propagators and the three-point vertices above, the second functional derivatives of the flow equation \Eq{eq:wetterichequ} yield the flow equations of the two-point functions, whose diagrammatic representation with explicitly specified propagator types is shown in \Fig{fig:Gam2-phiqphic-full}. Since each vertex contains exactly one response field, the vertex with the external response field has two physical internal legs, whereas the vertex with the external physical field has one physical and one response internal leg. Together with the vanishing $\tilde\Phi\tilde\Phi$ component of the propagator, this leaves three assignments of propagator types in each loop. Each group of three consecutive diagrams in \Fig{fig:Gam2-phiqphic-full} therefore corresponds to one diagram with summed propagators in \Fig{fig:Gam2-phiqphic-equ}. Since the regulator also enters the mixing element $\Gamma^{(2)}_{\tilde n_{0i}\phi_j,k}$, $\tilde\partial_t$ in the flow equations acts not only on the regulator in $\Gamma^{(2)}_{\tilde\phi\phi,k}$ but also on that in the mixing element. In the broken phase, the latter generates additional diagrams in the flows of the two-point functions, in which the insertion of $\partial_t R_k$ joins an $n$ line and a $\phi$ line. These diagrams go beyond those shown in \Fig{fig:Gam2-phiqphic-full}, where the crossed circles denote only the insertion into the $\tilde\phi\phi$ component, cf. \Eq{eq:regulator}, and we neglect them in the present calculation. The reason is that the regulator in $\Gamma^{(2)}_{\tilde\phi\phi,k}$ carries the kinetic coefficient $\Gamma_{\phi,k}$, which diverges at the critical point, whereas the regulator in the mixing element is proportional to $g\sigma_0$, which remains finite. The insertion into the $\tilde\phi\phi$ component is therefore expected to dominate near the critical point, where the present approximation can be regarded as an effective and reasonable treatment. Note that these additional diagrams vanish in the symmetric phase, where the order parameter and the charge densities do not mix, and the flow of the effective potential is not affected by this approximation, since it involves only the frequency integral of the Keldysh propagator.

%%%%%%%%%%%%%%%%%%%%%%%%%%%%%
\begin{figure*}[t]
\includegraphics[width=0.45\textwidth]{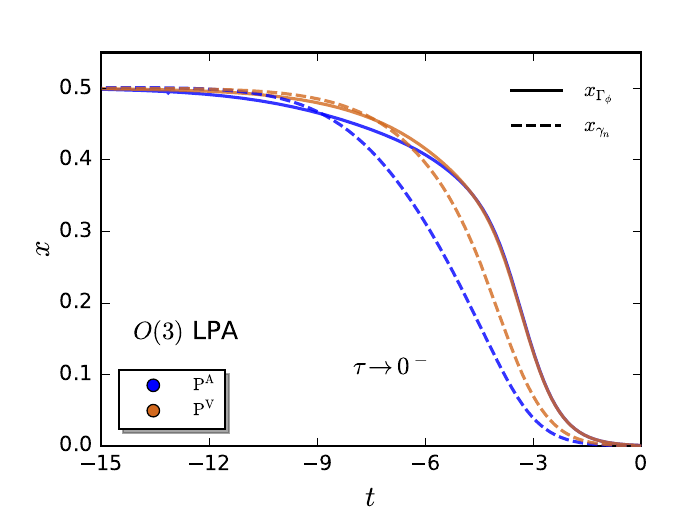}\hspace{0.3cm}
\includegraphics[width=0.45\textwidth]{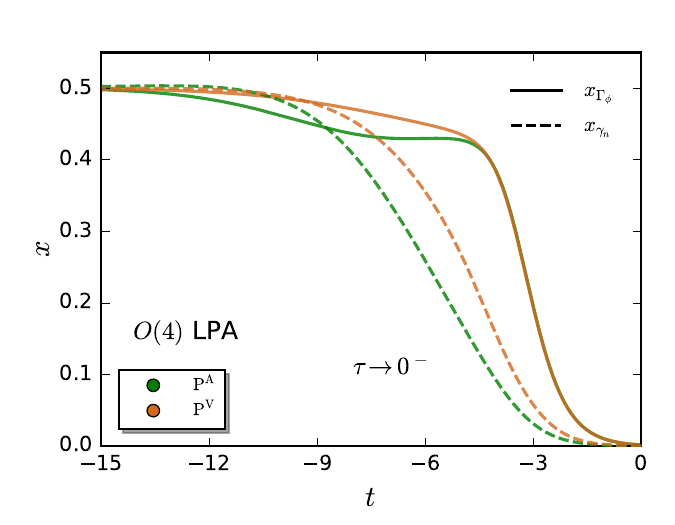}
\caption{Dynamic anomalous dimensions $x_{\Gamma_\phi}$ (solid lines) and $x_{\gamma_n}$ (dashed lines) as functions of the RG time $t$ in the broken phase at $\tau\to0^-$ for the $N=3$ (left panel) and $N=4$ (right panel) case, obtained in the LPA with only the mode-coupling vertices taken into account. The kinetic coefficient $\gamma_{n,k}$ is extracted either from the axial-vector charges with $P^A$, as in the main text (blue and green lines), or from the vector charges with $P^V$ (orange lines), cf. \Eq{eq:PAPV}.}\label{fig:xΓϕxγnbreakO3_LPA_PV}
\end{figure*}
%%%%%%%%%%%%%%%%%%%%%%%%%%%%%

The kinetic coefficients are extracted from the two-point functions by means of projection operators in field space. With respect to the background field, the order parameter decomposes into a longitudinal and a transverse part,
\begin{align}
P^L_{ab}=\frac{\phi_a\phi_b}{2\rho}\,,\quad
P^T_{ab}=\delta_{ab}-\frac{\phi_a\phi_b}{2\rho}\,, \label{eq:PLPT}   
\end{align}
which project onto the $\sigma$ mode and $N-1$ pions, respectively. Correspondingly, the charge densities decompose into an axial-vector and a vector part,
\begin{align}
&P^A_{[ab][cd]}=\frac{1}{2\rho}\big(\phi_b\phi_d\,\delta_{ac}+\phi_a\phi_c\,\delta_{bd}-\phi_a\phi_d\,\delta_{bc}-\phi_b\phi_c\,\delta_{ad}\big)\,,\nonumber\\[1ex]
&P^V_{[ab][cd]}=\delta_{ac}\delta_{bd}-\delta_{ad}\delta_{bc}-\,P^A_{[ab][cd]}\,, \label{eq:PAPV}
\end{align}
where $[ab]$ denotes an antisymmetric pair of indices. At the solution of the EoM, $P_A$ projects onto the $N-1$ axial-vector charges $n_{0i}$ and $P_V$ onto the $(N-1)(N-2)/2$ vector charges $n_{ij}$, $i,j=1,\dots,N-1$. In \Eq{eq:dtkinetic}, the projectors are contracted with the field indices of the two-point functions, i.e., $\sum_{a,b}P^T_{ab}\,\Gamma^{(2)}_{\tilde\phi_a\phi_b,k}$ and $\sum_{a<b}\sum_{c<d}P^A_{[ab][cd]}\,\Gamma^{(2)}_{\tilde n_{ab}n_{cd},k}$. Since $\mathrm{tr}\,P^T=\mathrm{tr}\,P^A=N-1$, the factor $1/(N-1)$ in \Eq{eq:dtkinetic} normalizes these traces. In the symmetric phase all channels are degenerate and the projection is immaterial. In the broken phase, the projections in \Eq{eq:dtkinetic} define $\Gamma_{\phi,k}$ and $\gamma_{n,k}$ as the kinetic coefficients of the pions and of the axial-vector charges, respectively. A comparison with the projection of $\gamma_{n,k}$ onto the vector charges is presented in \app{app:vector_proj}.

%%%%%%%%%%%%%%%%%%%%%%%%%%%%%%%%%%%%%%%%%%%%%%%%%%%%%%%%%%%%%%%%%%%%%%%%%%%%%%%%%%%%%%%%%%%%%%%%%%%%%%%%%%%%%%%%%%%%%%%
\section{Projection of $\gamma_{n,k}$ onto the vector charges}
\label{app:vector_proj}

In the broken phase, the flow of $\Gamma^{(2)}_{\tilde nn,k}$ is not $O(N)$ symmetric, and the kinetic coefficients of the axial-vector and of the vector charges differ in general. In the main text, $\gamma_{n,k}$ is obtained from the projection onto the axial-vector charges, which mix with the pions. Here we compare these results with those obtained from the projection onto the vector charges, i.e., from the second line of \Eq{eq:dtkinetic} with $P^A$ replaced by $P^V$ and the normalization $1/(N-1)$ replaced by $2/[(N-1)(N-2)]$, the inverse of $\mathrm{tr}\,P^V$.

For $N=2$, the only charge density $n_{01}$ is an axial-vector charge and $P^V$ vanishes identically. The kinetic coefficient of the charge density is then unique, and the question of the projection does not arise. Vector charges exist only for $N\geqslant3$: one, $n_{12}$, for $N=3$, and three, $n_{12}$, $n_{13}$ and $n_{23}$, for $N=4$. Since our truncation contains a single kinetic coefficient $\gamma_{n,k}$ for all charge densities, the projection affects not only $\gamma_{n,k}$ itself but, through the charge propagators in the loops, also the flow of $\Gamma_{\phi,k}$.

Figure~\ref{fig:xΓϕxγnbreakO3_LPA_PV} compares the dynamic anomalous dimensions obtained with the two projections in the broken phase at $\tau\to0^-$ for $N=3$ and 4 in the LPA, where, as in \Fig{fig:xΓϕxγnbreak_LPAN}, only the mode-coupling vertices are taken into account. In the infrared, both projections lead to the same results. With the vector projection we obtain $x_{\Gamma_\phi}\simeq0.4993$ and 0.4991, and $x_{\gamma_n}\simeq0.5001$ and 0.5003 at $t=-15$ for $N=3$ and 4, respectively, compared with $x_{\Gamma_\phi}\simeq0.4986$ and $0.4981$, and $x_{\gamma_n}\simeq0.5010$ and $0.5024$ with the axial-vector projection. Hence the strong-scaling relation in \Eq{eq:strong_scaling}, and with it $z=3/2$, is satisfied independently of the projection.

At intermediate scales, in contrast, the two projections differ. The anomalous dimension $x_{\gamma_n}$ obtained from the vector channel starts to grow earlier, i.e., at larger $k$, than that from the axial-vector channel, and the two curves are shifted against each other by about one unit of RG time. This can be traced back to the field content of the loops in the flow of $\Gamma^{(2)}_{\tilde nn,k}$. According to the tensor structure of the vertex $\Gamma^{(3)}_{\tilde n\phi\phi,k}$ in \Eq{eq:Gamma3}, the axial-vector charges $n_{0i}$ couple to $\sigma$ and $\pi_i$, whereas the vector charges $n_{ij}$ couple to $\pi_i$ and $\pi_j$. Since the $\sigma$ mode is massive in the broken phase, while the pions are massless in the chiral limit, the loop contributions to the axial-vector channel are suppressed compared with those to the vector channel.

The impact on $x_{\Gamma_\phi}$ is weaker, as $\gamma_{n,k}$ enters its flow only through the charge propagators. For $N=3$, the two projections yield values of $x_{\Gamma_\phi}$ that differ only slightly along the whole flow. For $N=4$, $x_{\Gamma_\phi}$ obtained with the axial-vector projection exhibits a plateau at $x_{\Gamma_\phi}\simeq0.43$ for $-7\lesssim t\lesssim-5$, cf.~also the left panel of \Fig{fig:xΓϕxγnbreak_LPAN}, which is absent for the vector projection, where $x_{\Gamma_\phi}$ increases monotonically towards its fixed-point value. The larger effect for $N=4$ reflects the growing weight of the vector charges in the flow of the pion kinetic coefficient: according to the tensor structure of $\Gamma^{(3)}_{\tilde\phi n\phi,k}$ in \Eq{eq:Gamma3}, the pion $\pi_i$ couples to the pair of $\sigma$ and $n_{0i}$, as well as to the $N-2$ pairs of $\pi_j$ and $n_{ij}$ with $j\neq i$. This supports the attribution of the behavior of $x_{\Gamma_\phi}$ at intermediate scales to the vector charges in the main text.

In summary, the choice of the projection of $\gamma_{n,k}$ affects only the approach to the fixed point, whereas the infrared values of the dynamic anomalous dimensions, and hence the dynamic critical exponent, are independent of it. A truncation that distinguishes the kinetic coefficients of the axial-vector and of the vector charges in the broken phase is left for future work.
%%%%%%%%%%%%%%%%%%%%%%%%%%%%%%%%%%%%%%%%%%%%%%%%%%%%%%%%%%%%%%%%%%%%%%%%%%%%%%%%%%%%%%%%%%%%%%%%%%%%%%%%%%%%%%%%%%%%%%%
\section{Corrections to scaling of the kinetic coefficients}
\label{app:corrections}
%%%%%%%%%%%%%%%%%%%%%%%%%%%%%
\begin{figure}[t]
\includegraphics[width=0.45\textwidth]{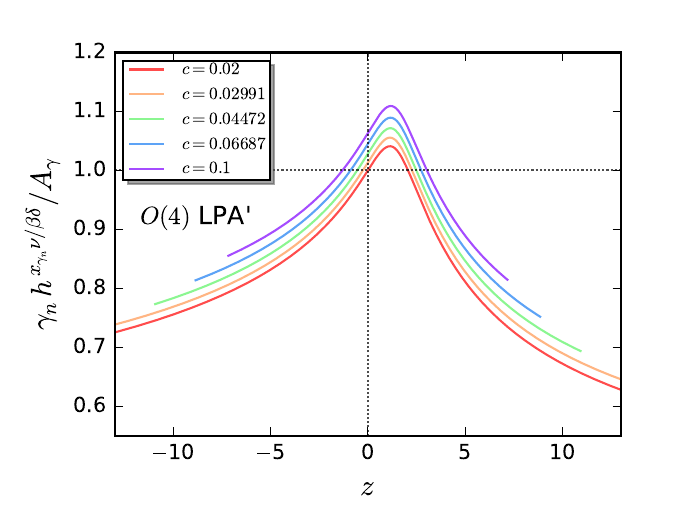}
\caption{Kinetic coefficient $\gamma_n$ rescaled with the leading scaling form only, $\gamma_n h^{x_{\gamma_n}\nu/(\beta\delta)}/A_\gamma$, as a function of the scaling variable $z$ for $N=4$ in the LPA$'$ and the same values of $c$ as in \Fig{fig:γn_O4_LPAp_t}. In contrast to the right panel of \Fig{fig:γn_O4_LPAp_t}, the leading correction to scaling is not taken into account, cf.~\Eq{eq:fgamma_corr}. The constant $A_\gamma$ is chosen such that the result for $c=0.02$ equals one at $z=0$, as indicated by the dotted lines.}\label{fig:γnresLO_O4_LPAp_z}
\end{figure}
%%%%%%%%%%%%%%%%%%%%%%%%%%%%%

%%%%%%%%%%%%%%%%%%%%%%%%%%%%%
\begin{figure}[t]
\includegraphics[width=0.45\textwidth]{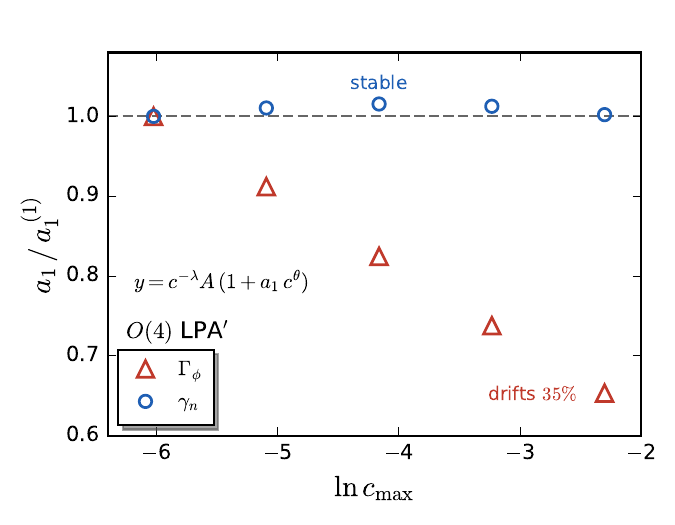}
\caption{Correction amplitudes $a_{1\Gamma}$ of $\Gamma_\phi$ (triangles) and $a_{1\gamma}$ of $\gamma_n$ (circles) as functions of the upper bound $c_{\max}$ of the fit range, obtained from fits of \Eq{eq:Gamma_c_corr} to the results at $T=T_c$ with $c\leq c_{\max}$ for $N=4$ in the LPA$'$. The fit function $y=c^{-\lambda}A\,(1+a_1c^{\theta})$ given in the figure stands for \Eq{eq:Gamma_c_corr} with $y=\Gamma_\phi$ or $\gamma_n$, $\lambda=x_{\Gamma_\phi}\nu/(\beta\delta)$ or $x_{\gamma_n}\nu/(\beta\delta)$, and $\theta=\omega\nu/(\beta\delta)$. In all fits the exponents are fixed and only $A$ and $a_1$ are adjusted. The amplitudes are normalized to their values $a_1^{(1)}$ for the smallest $c_{\max}$, and the dashed line indicates an amplitude that does not depend on the fit range.}\label{fig:a1amp_O4_LPAp}
\end{figure}
%%%%%%%%%%%%%%%%%%%%%%%%%%%%%

In the main text, the scaling function $f_\Gamma(z)$ of $\Gamma_\phi$ is obtained with the leading scaling form in \Eq{eq:dyn_scaling}, whereas the leading correction to scaling is included in the scaling function $f_\gamma(z)$ of $\gamma_n$. In general, the leading scaling behavior holds only very close to the critical point, and at the level of accuracy of numerical results, corrections to scaling can usually not be neglected \cite{Braun:2023qak}. Within the critical region, the results are then described by the scaling form including the leading correction, with universal exponents and a fixed set of non-universal amplitudes. The fitted amplitudes should thus be stable, within the numerical accuracy, under variations of the fit window, which provides a test of the robustness of the fits \cite{Braun:2023qak}. In \Eq{eq:fgamma_corr}, both the normalization $A_\gamma$ and the correction amplitude $a_{1\gamma}$ are taken from the fits of \Eq{eq:Gamma_c_corr} at $T=T_c$. Including the correction in this way is necessary if it is sizable in the range of $c$ considered, and it is justified only if these amplitudes are stable in this sense. In the following, we examine both points for $N=4$ in the LPA$'$.

Figure~\ref{fig:γnresLO_O4_LPAp_z} shows $\gamma_n$ rescaled with the leading scaling form only. The curves for different values of $c$ have the same shape, with a maximum at $z\approx1.15$, but they do not collapse onto a single curve. Instead, the rescaled values increase monotonically with $c$. Hence the leading scaling form does not remove the $c$ dependence completely. Since this residual $c$ dependence becomes weaker with decreasing $c$, it reflects a correction to scaling, which vanishes for $h\to0$. At $z=0$, it is precisely the deviation from the leading power law at $T=T_c$ in the right panel of \Fig{fig:Γϕbreak_LPAp_c}. Including the correction factor with the amplitudes determined at $T=T_c$, cf.~\Eq{eq:fgamma_corr}, considerably improves the collapse, as shown in the right panel of \Fig{fig:γn_O4_LPAp_t}. The curves then coincide in the broken phase and around the maximum, and small deviations remain only on the symmetric side for $z\gtrsim3$.

For $\Gamma_\phi$, we have tried to include the correction in the rescaling in the same way. This, however, does not improve the collapse, but spoils it in the symmetric phase, where the leading scaling form alone already yields an excellent collapse, cf.~\Fig{fig:Γϕ_O4_LPAp_t}. The reason becomes apparent from the stability of the correction amplitudes with respect to the fit range, which is shown in \Fig{fig:a1amp_O4_LPAp}. There we fit \Eq{eq:Gamma_c_corr} to the results at $T=T_c$ for $c\leq c_{\max}$ and gradually increase the upper bound $c_{\max}$. If the deviations from the leading power law are dominated by the leading correction to scaling, the amplitudes are properties of the system and do not depend on the fit range. For $\gamma_n$ this is the case: $a_{1\gamma}$ changes by less than 2\% when $c_{\max}$ is increased by a factor of about 40. For $\Gamma_\phi$, in contrast, $a_{1\Gamma}$ decreases monotonically with increasing $c_{\max}$, by about 35\% over the same range.

Hence in the range of $c$ considered here, the deviations of $\Gamma_\phi$ from its leading scaling behavior are not described by a single correction term with the exponent $\omega$, and further corrections are not negligible. Moreover, the corrections to scaling of $\Gamma_\phi$ are not uniform in $z$: they are small in the symmetric phase, where the leading scaling form already yields an excellent collapse, but noticeable at $T=T_c$ and on the broken side. The amplitude $a_{1\Gamma}$ is then an effective parameter that depends on the fit range, and including the leading correction to scaling for $\Gamma_\phi$ is not stable in this range of $c$. We therefore use the leading scaling form for $\Gamma_\phi$, whereas for $\gamma_n$, whose correction amplitude is stable, the leading correction is included in the rescaling, \Eq{eq:fgamma_corr}.

%%%%%%%%%%%%%%%%%%%%%%%%%%%%%%%%%%%%%%%%%%%%%%%%%%%%%%%%%%%%%%%%%%%%%%%%%%%%%%%%%%%%%%%%%%%%%%%%%%%%%%%%%%%%%%%%%%%%%%%
\section{Numerical implementation}
\label{app:numerical_imp}
The tensor contractions in the derivation of the flow equations were performed with \texttt{FormTracer} \cite{Cyrol:2016zqb} in \texttt{Mathematica} \cite{Mathematica}. The numerical code is written in \texttt{Julia} \cite{Bezanson:2017julia}. The flow equations are solved with the \texttt{CVODE\_BDF} solver of \texttt{SUNDIALS} \cite{Hindmarsh:2005sundials,Gardner:2022sundials} within \texttt{DifferentialEquations.jl} \cite{Rackauckas:2017diffeq}, and the numerical integrations are performed with \texttt{QuadGK.jl} \cite{QuadGK} and \texttt{HCubature.jl} \cite{HCubature}. The figures of the numerical results were produced with the \texttt{Python} library \texttt{Matplotlib} \cite{Hunter:2007}, and the diagrammatic representations of the propagators, vertices and flow equations in Figs.~\ref{fig:propagators}--\ref{fig:Gam2-phiqphic-equ},  \ref{fig:model_g_vertices} and \ref{fig:Gam2-phiqphic-full} were drawn with \texttt{TikZ-Feynman} \cite{Ellis:2016jkw}.

%%%%%%%%%%%%%%%%%%%%%%%%%%%%%%%%%%%%%%%%%%%%%%%%%%%%%%%%%%%%%%%%
%%%%%%%%%%%%%%%%%%%%%%%%%%%%%%%%%%%%%%%%%%%%%%%%%%%%%%%%%%%%%%%%
% The \nocite command causes all entries in a bibliography to be
% printed out whether or not they are actually referenced in the
% text. This is appropriate for the sample file to show the different
% styles of references, but authors most likely will not want to use
% it.  \nocite{*}
	
%\bibliography{refspec}% Produces the bibliography via BibTeX.
\bibliography{ref-lib}% Produces the bibliography via BibTeX.

\end{document}